\documentclass[a4paper,11pt]{article}
\pdfoutput=1

\usepackage{jheppub}
\usepackage[utf8]{inputenc}
\usepackage[T1]{fontenc}
\usepackage[english]{babel}
\usepackage{lmodern}
\usepackage{mathtools,bm,mathrsfs}
\usepackage{comment}
\usepackage{booktabs,microtype,enumitem,slashed}
\usepackage{tikz}
\usetikzlibrary{arrows.meta,positioning}
\usepackage[nameinlink,capitalize]{cleveref}

\numberwithin{equation}{section}
\allowdisplaybreaks[2]
\newcommand{\Mink}{\mathbb{M}^{1,3}}
\newcommand{\AdS}{\mathrm{AdS}}
\newcommand{\WCFT}{\mathrm{WCFT}}

\newcommand{\vev}[1]{\left\langle #1\right\rangle}
\providecommand{\sech}{\operatorname{sech}}

\title{Warped Celestial Holography}

\author[a,b]{Dmitry S. Ageev}
\author[c]{and Anna S. Bernakevich}

\affiliation[a]{Steklov Mathematical Institute, Russian Academy of Sciences,\\
Gubkin str. 8, 119991 Moscow, Russia}

\affiliation[b]{Institute for Theoretical and Mathematical Physics,
Lomonosov Moscow State University, 119991 Moscow, Russia}

\affiliation[c]{Moscow Institute of Physics and Technology,
Institutskii per. 9, 141702 Dolgoprudny, Russia}

\emailAdd{ageev@mi-ras.ru}
\emailAdd{bernakevich.as@phystech.edu}

\abstract{
Celestial holography reformulates flat-space scattering in a basis 
adapted to the conformal action of the Lorentz group.  We develop 
a warped celestial representation of massive scalar states in 
four-dimensional Minkowski spacetime by retaining one chiral 
primary coordinate while diagonalizing the opposite Cartan generator in close analogy with the 
Virasoro--$U(1)$ organization of WCFTs.
We formulate the scalar boundary value problem on hyperbolic 
slices with fixed-charge Dirichlet sources and extend it to 
geometries with chiral boundary data of the 
Comp\`ere--Song--Strominger type. The associated 
warped conformal-primary wavefunctions are obtained independently 
through boundary reconstruction and a one-sided Cartan transform 
of ordinary celestial wavefunctions. We adapt the Arefeva--Faddeev--Slavnov scattering formalism 
to warped celestial boundary data and compute the leading 
near-threshold three- and four-point decay amplitudes.
We further establish a correspondence between warped celestial 
holography and the $H_3^+$ Wess--Zumino--Witten minisuperspace, 
relating physical wavefunctions, boundary reflection operators, 
and near-threshold scattering amplitudes to established structures 
of noncompact WZW representation theory. This correspondence provides a new framework for computing 
and organizing massive celestial amplitudes using WZW 
minisuperspace correlation functions and noncompact recoupling theory.
}


\begin{document}
\maketitle
\flushbottom

\section{Introduction}
\label{sec:introduction}

Celestial holography recasts the flat-space $S$-matrix in the
language of correlation functions on the celestial sphere. The
essential step is a change of basis adapted to the conformal action
of the Lorentz group: the energy Mellin transform for massless
particles replaces the energy label by a boost-adapted
conformal weight, while the massive transform is governed by
harmonic analysis on the hyperbolic mass shell
\cite{PasterskiShaoStrominger2017,PasterskiShao2017}.
Together with the relation between asymptotic symmetries, soft
theorems and infrared physics
\cite{StromingerBMS2014},
this change of representation suggests a reformulation of
scattering theory in which symmetry, rather than the choice of
external momenta, determines the organization of its observables
\cite{Pasterski2021,Donnay2024}.

The conformal-primary basis, however, is not the only natural
polarization of the Lorentz representation. Alternative organizations
of massless celestial data include discrete bases and light-ray
transforms \cite{FreidelPranzettiRaclariu2024,HuEtAl2022}. In this work
we ask
what can be gained by retaining the primary coordinate of one
chiral sector while diagonalizing the Cartan generator of the
other. This mixed coordinate--charge representation exhibits the
complexified global warped algebra
$\mathfrak{sl}(2,\mathbb C)\oplus\mathbb C P_0$.
On the real mass shell, its regular spectral coefficients instead
diagonalize the commuting axial boost and rotation, making their
selection rules and the hyperbolic reflection operator explicit.
Remarkably, the resulting physical modes are precisely the
Cartan harmonics of the $H_3^+$ Wess--Zumino--Witten (WZW)
minisuperspace, up to normalization. The question is then whether
its established invariant tensors can be used to calculate
four-dimensional scattering coefficients. We refer to this
representation-theoretic approach as \emph{warped celestial
holography}.

Warped conformal field theories (WCFTs) motivate the chiral
organization of boundary data. Their Virasoro--$U(1)$ symmetry
structure and correlation functions have been studied in
\cite{HofmanStrominger2011,DetournayHartmanHofman2012,
HofmanRollier2015,SongXu2018}.
In three-dimensional gravity, the contrast between the
Brown--Henneaux algebra \cite{BrownHenneaux1986} and the
asymptotic symmetries of warped geometries and alternative
boundary conditions \cite{AnninosEtAl2009,CompereDetournay2009,
CompereSongStrominger2013} illustrates the role of the boundary
polarization. Here the local Minkowski scalar dynamics are
unchanged, and only the complexified global warped covariance
of the analytic kernels is established; no local WCFT current
algebra is assumed.

The massive sector is particularly suited to this construction.
The hyperbolic space $H_3^+=SL(2,\mathbb C)/SU(2)$ is both the
positive-energy unit mass shell and the spatial geometry of Milne
leaves. This dual role underlies holographic reduction
\cite{deBoerSolodukhin2003,BallEtAl2019} and recent relations between celestial
correlators and AdS Witten diagrams
\cite{IacobacciSleightTaronna2023,SleightTaronna2024,
IacobacciSleightTaronna2024,CasaliMeltonStrominger2022}.
Related contact integrals also occur in celestial leaf amplitudes
\cite{MeltonSharmaStrominger2024}, although our physical overlaps
arise from a common-velocity limit on the massive momentum hyperboloid.
Hyperbolic geometry also enters massive asymptotic symmetries
and the description of resolved timelike infinity
\cite{Campiglia2015,CampigliaLaddha2015,FigueroaOFarrillEtAl2022,
HaveEtAl2024}. Developments in spinning conformal-primary
wavefunctions, Poincar\'e constraints and celestial partial waves
\cite{LawZlotnikovMassive2020,IacobacciMuck2020,
LawZlotnikovPoincare2020,LawZlotnikovPartial2020}
further motivate the use of symmetry-adapted harmonic bases.

The continuous representations, reflection coefficients and
invariant correlation functions of the $H_3^+$ WZW model are
well understood \cite{TeschnerMini,TeschnerStructure,
TeschnerFactorization2000,RibaultMini}. Recent celestial--WZW and
worldsheet proposals \cite{OgawaEtAl2024,Mol2026,BanerjeeGuptaMisra2026}
provide an additional motivation. Our aim is complementary:
we relate the known minisuperspace harmonic data to a massive
scalar boundary reconstruction and to physically normalized
flat-space interaction tensors. It is the combination of these
structures, rather than the identification of the common
hyperbolic geometry alone, that is the subject of this work.
The broader program of organizing flat-space interactions through
algebraic invariants includes celestial OPE associativity constraints
\cite{RenEtAl2022} and chiral higher-spin theories
\cite{PonomarevSkvortsov2017,PonomarevTraces2022,PonomarevHolography2023}.
These developments concern different dynamical systems; the chiral
organization considered here is a change of representation of
massive scalar states, not a self-dual truncation of the bulk theory.

We begin with a fixed-charge Dirichlet problem on the hyperbolic
cylinder and its local generalization to CSS-compatible metric
representatives, motivated by bulk reconstruction in
$\AdS_3/\WCFT_2$ \cite{LinChen2019}. Radial holographic
renormalization \cite{deHaroSkenderisSolodukhin2001,Skenderis2002,
Papadimitriou2010} gives the exact source--response multiplier
and the warped-covariant two-point kernels. Related flat-space
renormalization programs include gravitational reconstruction
\cite{CaldeiraCosta2012} and the scalar Hamilton--Jacobi treatment
of Ref.~\cite{AmmonCaponeSieling2026}; here we resolve the
fixed-charge angular boundary problem on individual hyperbolic leaves.
The two boundary prescriptions coincide on their common unprojected cylinder
member; their charged contours and global boundary conditions
need not coincide.

We then construct the massive warped conformal-primary
wavefunctions (WCPWs) from a twisted delta source, axis-regular
radial coefficients and a Minkowski-frequency prescription.
An independent one-sided Cartan transform of ordinary celestial
wavefunctions reproduces the same analytic germ. The physical
principal-series coefficients, obtained before continuation of
the sum, constitute a delta-normalized complete Cartan basis.
Their normalization and reflection structure follow from
hyperbolic conformal harmonic analysis \cite{Helgason2000,Ruhl1970,KarateevEtAl2019}
and the global Klein--Gordon product.

Using the Arefeva--Faddeev--Slavnov (AFS) coherent-state
prescription \cite{ArefevaSlavnovFaddeev1974,KimKrausMontenMyers2023},
we formulate an exact single-vertex scattering functional on
physical wave packets and derive the leading near-threshold
cubic and quartic decay coefficients. For comparison, fully massive
three-point coefficients in the ordinary celestial basis have been
studied in Ref.~\cite{LiuMa2025}. Our common-velocity
limits reduce to overlaps of regular hyperbolic harmonics.
The WZW Cartan-basis dictionary fixes their normalization
relative to established minisuperspace invariant tensors,
and the quartic overlap is reconstructed by an intermediate
principal-series decomposition into trilinear coefficients.
Separately, the homogeneous hyperbolic contact diagrams
\cite{FreedmanEtAl1999,Symanzik1972,Penedones2011} give a tempered three-point
right-Cartan charge distribution and a regulated four-point
cross-ratio integral. The ordered three-point sectors are
expressed through known noncompact chiral trilinear invariants.
These analytic contact transforms are auxiliary: their global
identification with the physical scattering coefficients remains
open. The correspondence concerns minisuperspace representation
theory, not the complete quantum WZW model.

The paper is organized as follows. Section~2 introduces the
geometry and warped representation; Section~3 derives the
boundary responses. Section~4 constructs and normalizes the
massive wavefunctions. Section~5 formulates physical scattering
and evaluates the near-threshold and auxiliary analytic contact
coefficients. Section~6 develops the WZW dictionary and its
application to interaction tensors. Section~7 concludes and
outlines further directions. Technical derivations are collected
in the appendices.

\section{Warped celestial holography: geometry and motivation}
\label{sec:warped-geometry}

The starting point of our construction is a mixed representation of 
the Lorentz group in which one chiral celestial coordinate is retained, 
while the Cartan generator of the opposite sector is diagonalized. 
The geometry underlying this representation becomes particularly 
transparent in a cylindrical conformal frame of the celestial sphere. 
In this section, we introduce the corresponding hyperbolic slicing of 
Minkowski spacetime, establish its relation to warped conformal 
symmetry, and discuss the boundary prescriptions that provide the 
basis for our subsequent construction.

\subsection{Hyperbolic slicing and the celestial cylinder}
\label{subsec:warped-milne-cylinder}

Let us begin with the hyperbolic foliation of four-dimensional 
Minkowski spacetime. Inside the future timelike cone, a spacetime 
point can be parametrized as $X^\mu=T Y^\mu$, where $T>0$ and 
$Y^\mu Y_\mu=-1$, with $Y^0>0$. The coordinates $Y^\mu$ thus 
parametrize the unit hyperbolic space $H^3$. Choosing cylindrical 
coordinates on the hyperboloid, the Minkowski metric takes the 
Milne form
\begin{equation}
 ds_4^2=-dT^2+T^2ds_{H^3}^2,
 \qquad
 ds_{H^3}^2=d\rho^2+\cosh^2\!\rho\,d\tau^2
                   +\sinh^2\!\rho\,d\phi^2.
 \label{eq:warped-cyl-geometry}
\end{equation}
Here $\rho\geq0$, $\tau\in\mathbb R$, and $\phi\sim\phi+2\pi$.
The corresponding embedding coordinates are
\begin{equation}
 Y^\mu=(\cosh\rho\cosh\tau,\ \sinh\rho\cos\phi,\
 \sinh\rho\sin\phi,\ \cosh\rho\sinh\tau).
 \label{eq:warped-cylinder-embedding}
\end{equation}
Throughout this work, $T$ denotes the physical Milne time, 
whereas $\tau$ is a spatial coordinate on the hyperbolic leaves.

The asymptotic region $\rho\to\infty$ defines a cylindrical 
conformal frame of the hyperbolic boundary, with representative
\begin{equation}
 g_{(0)}=d\tau^2+d\phi^2.
 \label{eq:warped-cylinder-boundary-metric}
\end{equation}
Its relation to the usual spherical description of the celestial 
boundary follows from the identification $\cos\theta=\tanh\tau$, 
under which the round metric on the unit sphere becomes
\begin{equation}
 ds_{S^2}^2=d\theta^2+\sin^2\theta\,d\phi^2
 =\sech^2\!\tau\,(d\tau^2+d\phi^2).
 \label{eq:warped-cylinder-sphere}
\end{equation}
The flat cylinder is therefore conformally equivalent to the 
celestial sphere with its north and south poles removed, the two 
punctures corresponding to $\tau\to\pm\infty$.

\begin{figure}[t]
    \centering
    \includegraphics[width=0.7\textwidth]{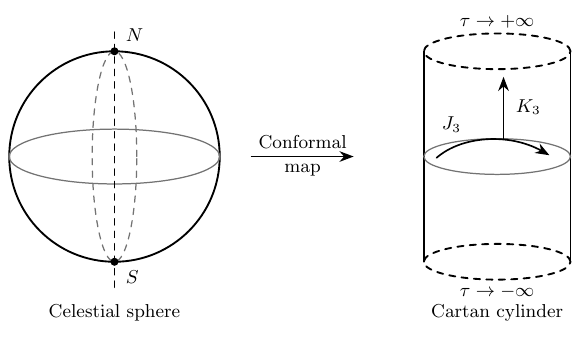}
    \caption{
    The celestial sphere with two antipodal points removed is 
    conformally equivalent to the Cartan cylinder. The axial 
    Lorentz boost and the corresponding rotation generate 
    translations along the noncompact coordinate $\tau$ and 
    the periodic coordinate $\phi$, respectively.
    }
    \label{fig:celestial-cartan-cylinder}
\end{figure}

The advantage of this conformal frame is that it makes the action 
of a distinguished pair of commuting Lorentz generators manifest. 
An axial boost acts by translations along the noncompact direction 
$\tau$, while a rotation about the same axis acts by translations 
along the periodic direction $\phi$. The two punctures are precisely 
the fixed points of the axial boost. As illustrated in 
Fig.~\ref{fig:celestial-cartan-cylinder}, the cylindrical frame 
is naturally adapted to the Cartan subgroup of the Lorentz group 
and, consequently, to a spectral decomposition with respect to 
its generators.

Hyperbolic geometry plays an equally important role in the 
description of massive particles. Indeed, a future-directed 
on-shell momentum can be written as $P^\mu=M\widehat p^\mu$, 
where $M>0$, $\widehat p^\mu\widehat p_\mu=-1$, and 
$\widehat p^0>0$. The positive-energy mass shell, after rescaling 
by the particle mass, is thus another copy of $H^3$. 

This common geometry provides a natural link between the boundary 
reconstruction problem on Milne leaves and the harmonic analysis 
underlying the massive celestial transform. In particular, the 
same hyperbolic harmonics can be used to organize both the scalar 
boundary data and the massive asymptotic states. Their interpretation 
in four-dimensional scattering, however, additionally requires 
a choice of Minkowski-frequency branch and the normalization of 
the asymptotic states.

To make contact with a chiral description of the celestial boundary, 
we introduce the complex cylinder coordinates
\begin{equation}
 u=\phi-i\tau,\qquad v=-\phi-i\tau,
 \qquad (u,v)\sim(u+2\pi,v-2\pi).
 \label{eq:warped-uv}
\end{equation}
In these coordinates, the boundary metric takes the form 
$g_{(0)}=-du\,dv$, with the symmetric product understood. 
On the Euclidean real section, the coordinates satisfy 
$v=-u^*$. Their treatment as independent variables therefore 
amounts to a complexification of the celestial geometry.

This complexification allows us to retain the conformal 
transformation properties associated with $u$ while passing 
to a charge representation in the $v$ sector. The resulting 
analytic kernels and their restriction to the physical real 
section will play distinct roles in what follows.

\subsection{Warped conformal symmetry and primary data}
\label{subsec:warped-symmetry}

In the complexified description of ordinary two-dimensional 
conformal symmetry, the two chiral coordinates transform 
independently. Warped conformal symmetry provides an alternative 
organization in which arbitrary reparametrizations of one 
coordinate are accompanied by coordinate-dependent translations 
of the other,
\begin{equation}
 u\longmapsto f(u),\qquad
 v\longmapsto v+g(u).
 \label{eq:warped-coordinate-transformation}
\end{equation}
The corresponding infinite-dimensional symmetry algebra consists 
of a Virasoro algebra and a $\mathfrak u(1)$ current algebra
\cite{HofmanStrominger2011,DetournayHartmanHofman2012,
HofmanRollier2015,SongXu2018}.

For our purposes, the relevant structure is the complexified global 
warped algebra
$\mathfrak{sl}(2,\mathbb C)_L\oplus\mathbb C P_0$, 
embedded in the complexified Lorentz algebra. It is obtained by 
retaining the full global conformal algebra of the left sector 
and restricting the right sector to its Cartan generator. 
Its intersection with the physical real Lorentz algebra is 
the two-dimensional real Cartan algebra associated with 
$SO(1,1)_0\times SO(2)$, whose geometric action is manifest 
in the cylindrical frame introduced above.

The natural representation labels in this description are a 
chiral conformal weight $h$ and a right-Cartan charge $q$. 
In our cylinder conventions, the generator of right translations 
is
\begin{equation}
 P_0=i\partial_v
    =-\frac{i}{2}\partial_\phi-\frac12\partial_\tau.
 \label{eq:warped-right-generator}
\end{equation}
Its action on a physical cylinder harmonic 
$e^{-ik\tau+im\phi}$, with $k\in\mathbb R$ and $m\in\mathbb Z$, 
gives the eigenvalue $q=(m+ik)/2$. The charge thus combines 
the spectral labels of the axial rotation and boost into a 
single complex parameter. In particular, on the Euclidean 
real section, $P_0$ is not an independent Hermitian generator: 
with respect to the standard cylinder inner product, it satisfies 
$P_0^\dagger=-L_0$, where $L_0=i\partial_u$. The charge $q$ 
should therefore be understood as a complexified Lorentz 
representation label, rather than as the eigenvalue of a 
Hermitian compact-current generator.

For a fixed value of $q$, the dependence on the right coordinate 
is entirely determined by the factor $e^{-iqv}$, leaving the 
nontrivial conformal dependence in the $u$ sector. Under a 
chiral reparametrization $u'=f(u)$, the remaining primary 
transforms with weight $h$ according to
\begin{equation}
 \mathcal O_h'(f(u))=[f'(u)]^{-h}\mathcal O_h(u),
 \label{eq:warped-primary-law}
\end{equation}
where the charge dependence is understood separately.
The infinitesimal form of this transformation law will determine 
the intertwining conditions defining the warped conformal-primary 
wavefunctions.

An immediate consequence of the global warped symmetry is the 
characteristic form of the two-point function. For two primaries 
of equal conformal weight and opposite charges, the global Ward 
identities fix the noncontact coordinate dependence on an ordered 
cylinder interval to be
\begin{equation}
 \vev{\mathcal O_{h,q}(u,v)\mathcal O_{h,-q}(u_0,v_0)}
 \propto
 \frac{e^{-iq(v-v_0)}}{[2\sin((u-u_0)/2)]^{2h}}.
 \label{eq:warped-expected-two-point}
\end{equation}
The two factors reflect the underlying representation structure: 
the chiral conformal symmetry determines the power-law dependence 
on $u-u_0$, while the right translation symmetry determines the 
exponential dependence on $v-v_0$. The overall normalization, 
the relative phases between different ordering domains, and 
possible contact terms remain sensitive to the boundary 
prescription.

In Section~\ref{sec:boundary-conditions}, we will recover this 
structure directly from the renormalized scalar boundary response, 
thereby establishing its compatibility with global warped-primary 
covariance.

It is important, nevertheless, to distinguish this representation-
theoretic realization from the emergence of a full local warped 
conformal symmetry. The distinction can be illustrated geometrically 
by considering a family of leading boundary metrics of the form
\begin{equation}
 \gamma^{(0)}=-du\,dv+b(u)\,du^2.
 \label{eq:warped-schematic-boundary-data}
\end{equation}
Under an infinitesimal warped transformation generated by
$Y=\epsilon(u)\partial_u+\sigma(u)\partial_v$, accompanied by 
the appropriate radial Weyl compensator, the function $b(u)$ 
transforms as
\begin{equation}
 \delta b=\epsilon b'+\epsilon' b-\sigma'.
 \label{eq:warped-schematic-transformation}
\end{equation}
The space of metrics of the form 
\eqref{eq:warped-schematic-boundary-data} is therefore preserved 
by warped transformations, although an individual metric 
representative generally is not. In particular, a nonconstant 
$\sigma(u)$ generates a nontrivial boundary metric component 
even when the initial configuration has $b=0$.

This observation motivates the consideration of boundary conditions 
that allow such chiral metric data to vary. Establishing these 
transformations as genuine canonical symmetries would, however, 
require a gravitational variational principle and a construction 
of the associated boundary charges. Our analysis instead focuses 
on the probe scalar sector, where the global warped algebra 
emerges as a natural representation structure without assuming 
an underlying local WCFT or its central extensions.

\subsection{Why consider a warped celestial description?}
\label{subsec:warped-motivation}

The motivation for introducing a warped celestial description is 
twofold. From a representation-theoretic perspective, the mixed 
coordinate--charge basis retains the manifest conformal covariance 
of one chiral sector while resolving the Cartan quantum numbers 
of the other. On the physical spectrum, the corresponding harmonic 
coefficients diagonalize the commuting axial boost and rotation, 
making their associated selection rules explicit. More importantly, 
this representation provides direct access to the harmonic analysis 
and invariant tensors of the massive momentum hyperboloid. As we 
will demonstrate below, these structures establish a useful connection 
with the minisuperspace sector of the $H_3^+$ Wess--Zumino--Witten 
model and offer an alternative framework for organizing and 
calculating massive celestial amplitudes.

A complementary motivation comes from the study of gravitational 
boundary conditions. The relation between boundary structures on 
hyperbolic slices and flat-space holography has been explored in 
Refs.~\cite{deBoerSolodukhin2003,BallEtAl2019}. In three-dimensional 
gravity, the Comp\`ere--Song--Strominger (CSS) boundary conditions 
provide a particularly instructive example in which the choice of 
boundary data leads to a Virasoro--$U(1)$ symmetry structure, 
rather than the conventional pair of asymptotic Virasoro algebras
\cite{CompereSongStrominger2013}. This suggests exploring analogous 
chiral boundary geometries on the hyperbolic leaves of 
four-dimensional Minkowski spacetime.

The hyperbolic foliation is particularly well suited to this 
purpose. A Milne cone over a three-dimensional space of constant 
sectional curvature $-1$ is locally flat. Consequently, locally 
hyperbolic CSS-compatible metric representatives with 
$T$-independent leaf data can be incorporated into the Milne 
construction while preserving the local flatness of the 
four-dimensional geometry. The global structure of the resulting 
spacetime, its reality conditions, and the admissible gravitational 
boundary phase space must be specified independently.

These considerations suggest two complementary realizations of 
the warped celestial description. In the first, the Minkowski 
background remains unchanged, and the chiral structure is introduced 
directly through a restriction on the scalar boundary data. 
In the second, the chiral structure is encoded geometrically in 
a family of CSS-compatible hyperbolic metrics. The latter can 
locally be related to the standard hyperbolic metric by a coordinate 
transformation, although their global properties and boundary data 
may differ.

In both realizations, the essential ingredient is the organization 
of the boundary data rather than a modification of the underlying 
four-dimensional scalar dynamics. We will use these two 
prescriptions to explore how warped conformal structures emerge 
from scalar propagation in flat spacetime.

\subsection{Boundary conditions, responses, and scattering observables}
\label{subsec:warped-program}

We first consider the scalar boundary-value problem on the 
undeformed Minkowski background. Near the conformal boundary of 
a hyperbolic leaf, a scalar solution is characterized by two 
independent asymptotic coefficients, denoted by $J$ and $A$. 
In the Dirichlet polarization, $J$ is identified with the prescribed 
source, while $A$ encodes the response determined by the bulk 
equation and interior regularity.

The warped organization of the boundary data is implemented by 
restricting the source to an eigenspace of the right-Cartan 
generator,
\begin{equation}
 (P_0-q)J=0,\qquad
 J(u,v)=e^{-iqv}j(u).
 \label{eq:warped-intro-fixed-charge}
\end{equation}
The angular identification \eqref{eq:warped-uv} requires $j(u)$ 
to be a quasiperiodic section on the cylinder. The fixed-charge 
condition thus isolates the chiral dependence of the source 
without modifying either the bulk geometry or the 
Klein--Gordon equation.

For generic nonresonant spectral parameters and away from 
zeros of the source coefficient, regularity at the hyperbolic 
axis determines the response uniquely for each admissible 
harmonic. The resulting source--response map is the central 
object of the boundary reconstruction problem. In 
Section~\ref{sec:boundary-conditions}, we determine this map 
explicitly and employ holographic renormalization to obtain 
the corresponding warped-covariant two-point functions. 
Regularity of the individual harmonics is thereby established 
independently of the global analytic properties of their 
resummed generating kernel.

The second prescription incorporates the chiral structure into 
the geometry of the hyperbolic leaves through CSS-compatible 
metric data. The scalar Dirichlet polarization is imposed 
independently of this geometric choice. Although the two 
prescriptions differ in their treatment of the boundary data, 
they share the same radial asymptotic exponents and admit a 
common realization on the hyperbolic cylinder. This relation 
provides a natural starting point for comparing their 
renormalized boundary responses.

The connection with four-dimensional scattering requires an 
additional step. While the hyperbolic boundary-value problem 
determines the spatial structure of the scalar solutions, 
physical asymptotic states also require a definite 
Minkowski-frequency prescription and a consistent normalization. 
In Section~\ref{sec:wcpw-main}, we supply these ingredients by 
constructing the warped conformal-primary wavefunctions and 
identifying their regular spectral coefficients with a complete 
Klein--Gordon-normalized Cartan basis.

The resulting basis allows us to formulate scattering directly 
in terms of warped spectral data. In 
Section~\ref{sec:warped-amplitudes}, we employ the 
Arefeva--Faddeev--Slavnov prescription to construct the 
corresponding scattering functional and evaluate its leading 
interaction coefficients near massive decay thresholds. 
Throughout this construction, the analytic kernels that make 
warped-primary covariance manifest are distinguished from the 
regular spectral modes that describe physical asymptotic states.

\section{Boundary conditions and renormalized two-point functions}
\label{sec:boundary-conditions}

We now develop the boundary-value problem underlying the warped 
celestial description. Our aim is to determine how prescribed 
chiral boundary data are encoded in regular bulk solutions and 
to extract the corresponding boundary correlation functions.

We consider two complementary prescriptions: a restriction of 
the scalar Dirichlet data on the undeformed hyperbolic cylinder 
and a geometric realization based on locally hyperbolic 
CSS-compatible metrics. In both cases, the essential object is 
the map between the asymptotic source and response coefficients. 
Once this map is determined, radial holographic renormalization 
in the Hamilton--Jacobi formulation yields a finite quadratic 
functional from which the boundary two-point functions follow.

\subsection{The common scalar boundary-value problem}
\label{subsec:boundary-common}

Consider a scalar field $\Phi$ of mass $M>0$ propagating in 
four-dimensional Minkowski spacetime, with action
\begin{equation}
 S_4[\Phi]=-
 \frac12\int d^4X\sqrt{|G|}\,
 \left(G^{\mu\nu}\partial_\mu\Phi\partial_\nu\Phi
       +M^2\Phi^2\right).
 \label{eq:boundary-four-action}
\end{equation}
The hyperbolic foliation introduced in 
\eqref{eq:warped-cyl-geometry} provides a natural separation 
between the evolution in Milne time and the spatial dependence 
on the hyperbolic leaves. In these coordinates, the 
Klein--Gordon equation takes the form
\begin{equation}
 \left[
 -\partial_T^2-\frac3T\partial_T
 +\frac1{T^2}\Box_{H^3}-M^2
 \right]\Phi=0.
 \label{eq:boundary-four-kg}
\end{equation}
Expanding the field in eigenfunctions of the hyperbolic 
Laplacian, we write an individual separated mode as
\begin{equation}
 \Phi(T,Y)=f_\nu(T)\varphi_\nu(Y),
 \qquad
 \Box_{H^3}\varphi_\nu=(\nu^2-1)\varphi_\nu,
 \label{eq:boundary-spectral-separation}
\end{equation}
where the temporal factor satisfies
\begin{equation}
 f_\nu''+\frac3T f_\nu'
 +\left(M^2+\frac{1-\nu^2}{T^2}\right)f_\nu=0.
 \label{eq:boundary-temporal-equation}
\end{equation}

The spectral parameter $\nu$ characterizes the hyperbolic 
representation and is independent of the physical mass $M$. 
The continuous physical spectrum corresponds to the 
principal-series values $\nu=ip$, with $p>0$. Anticipating 
the conformal interpretation of the boundary data, we introduce 
the weights
\begin{equation}
 \Delta=1+\nu,
 \qquad
 h=\frac{\Delta}{2}=\frac{1+\nu}{2}.
 \label{eq:boundary-weight}
\end{equation}
While the temporal equation determines the frequency structure 
of the four-dimensional wavefunctions, the hyperbolic eigenvalue 
equation governs their boundary behavior. In this section, we 
focus on the latter, leaving the choice of Minkowski-frequency 
branch and the normalization of physical states to 
Section~\ref{sec:wcpw-main}.

To formulate the boundary-value problem, it is convenient to 
introduce the defining function
\begin{equation}
 \varepsilon=2e^{-\rho},
 \qquad \rho\longrightarrow\infty,
 \label{eq:boundary-defining-function}
\end{equation}
so that the conformal boundary of the hyperbolic leaf is located 
at $\varepsilon=0$. For generic noninteger $\nu$, the hyperbolic 
eigenvalue equation admits two independent asymptotic branches, 
and the scalar solution can be expanded as
\begin{equation}
 \begin{aligned}
 \varphi_\nu(\varepsilon,u,v)
 ={}&
 \varepsilon^{1-\nu}
 \left[J_\nu(u,v)+O(\varepsilon^2)\right]+
 \varepsilon^{1+\nu}
 \left[A_\nu(u,v)+O(\varepsilon^2)\right].
 \end{aligned}
 \label{eq:boundary-asymptotic-expansion}
\end{equation}
The higher-order coefficients within each branch are determined 
locally by the hyperbolic equation, leaving $J_\nu$ and $A_\nu$ 
as the two independent asymptotic data.

In the Dirichlet polarization, we identify $J_\nu$ with the 
prescribed boundary source and $A_\nu$ with the corresponding 
response. For admissible sources and generic spectral parameters, 
the interior regularity prescription relates these two 
coefficients, defining a generally nonlocal functional 
$A_\nu[J_\nu]$. Determining this functional is the central task 
of the scalar boundary reconstruction problem.

The source--response distinction is most transparent in the 
spectral domain $0<\operatorname{Re}\nu<1$, where the source 
branch dominates as $\varepsilon\to0$. On the physical principal 
series, however, the two radial powers become
$\varepsilon^{1-ip}$ and $\varepsilon^{1+ip}$ and therefore 
have the same absolute radial scaling. The distinction between 
source and response is then inherited from the Dirichlet 
polarization through analytic continuation, rather than from 
the relative magnitude of the two branches. Resonant values 
of $\nu$, at which logarithmic terms appear in the asymptotic 
expansion, require a separate treatment.

This asymptotic structure provides the common starting point 
for the two boundary prescriptions considered below. Both 
employ the same scalar Dirichlet polarization and radial 
exponents. Their difference lies in how the warped structure 
is introduced: either through a fixed-charge restriction on 
the scalar source or through the choice of a CSS-compatible 
hyperbolic metric representative. We first analyze the scalar 
construction on the undeformed cylinder and subsequently 
extend it to the geometric setting.

\subsection{Fixed-charge Dirichlet sources on the cylinder}
\label{subsec:boundary-scalar-prescription}

We begin with the simplest realization of the warped celestial 
description, in which the geometry remains that of undeformed 
Minkowski spacetime. The chiral structure is introduced entirely 
through the choice of scalar boundary data on the hyperbolic 
cylinder \eqref{eq:warped-cyl-geometry}. This construction is 
motivated by the warped bulk reconstruction developed in 
Ref.~\cite{LinChen2019}.

Recall the complex cylinder coordinates
\begin{equation}
 u=\phi-i\tau,\qquad v=-\phi-i\tau,
 \qquad
 (u,v)\sim(u+2\pi,v-2\pi).
 \label{eq:boundary-cylinder-coordinates}
\end{equation}
To pass to a mixed coordinate--charge representation, we 
restrict the Dirichlet source to an eigenspace of the right-Cartan 
generator $P_0=i\partial_v$,
\begin{equation}
 (P_0-q)J_\nu=0,
 \qquad
 J_\nu(u,v)=e^{-iqv}j_\nu(u).
 \label{eq:boundary-fixed-charge-condition}
\end{equation}
The dependence on the right coordinate is thus fixed by the 
charge $q$, while the remaining boundary data are encoded in 
the chiral function $j_\nu(u)$. The condition 
\eqref{eq:boundary-fixed-charge-condition} selects a particular 
sector of Dirichlet sources without changing the underlying 
scalar boundary-value problem.

Single-valuedness of the full source under the angular 
identification requires $j_\nu(u)$ to satisfy a twisted 
periodicity condition. The corresponding Fourier expansion is
\begin{equation}
 \begin{aligned}
 j_\nu(u+2\pi)&=e^{-2\pi iq}j_\nu(u),\\
 j_\nu(u)&=\sum_{m\in\mathbb Z}
 j_{\nu,m}e^{-i(q-m)u}.
 \end{aligned}
 \label{eq:boundary-quasiperiodic-source}
\end{equation}
We initially work with finite linear combinations of these 
harmonics. More general sources can subsequently be constructed 
through convergent Fourier expansions or an appropriate 
distributional continuation.

The relation between this chiral expansion and the physical 
Cartan spectrum becomes transparent upon returning to the real 
cylinder coordinates. An individual harmonic takes the form
\begin{equation}
 e^{-iqv-i(q-m)u}
 =e^{-(2q-m)\tau+im\phi}.
 \label{eq:boundary-charge-harmonic}
\end{equation}
Comparing this expression with the ordinary cylinder harmonics 
$e^{-ik\tau+im\phi}$, we obtain
\begin{equation}
 \omega=2q-m=ik,
 \qquad
 q=\frac{m+ik}{2},
 \qquad k\in\mathbb R.
 \label{eq:boundary-physical-charge}
\end{equation}
The complex charge $q$ therefore combines the spectral labels 
of the axial boost and rotation. For a fixed value of $q$, the 
physical reality conditions select $m=2\operatorname{Re}q$ and 
$k=2\operatorname{Im}q$, provided that $m\in\mathbb Z$. 
Consequently, the full chiral Fourier tower at fixed $q$ belongs 
to the analytically continued representation. The complete 
physical basis is recovered by allowing the spectral labels 
$(p,k,m)$ to vary over their respective principal-series and 
Cartan spectra.

We now determine the bulk response associated with the 
prescribed boundary data. It is convenient to first solve the 
radial problem for the ordinary cylinder harmonics and then 
continue the resulting expressions to the fixed-charge sector. 
Substituting a separated mode 
$e^{-ik\tau+im\phi}R_{\nu;k,m}(\rho)$ into the hyperbolic 
eigenvalue equation \eqref{eq:boundary-spectral-separation}, 
we obtain
\begin{equation}
 \begin{aligned}
 R''+(\tanh\rho+\coth\rho)R'
 +\bigl[
 &-k^2\operatorname{sech}^2\rho
 -m^2\operatorname{csch}^2\rho-(\nu^2-1)
 \bigr]R=0.
 \end{aligned}
 \label{eq:boundary-cylinder-radial-equation}
\end{equation}

The interior boundary condition is imposed at the hyperbolic 
axis $\rho=0$, where the angular circle shrinks smoothly. 
The two independent local solutions behave as $\rho^{|m|}$ 
and $\rho^{-|m|}$ for $m\neq0$, while for $m=0$ the two 
behaviors are constant and logarithmic. Regularity selects 
the first branch in each case.

Introducing the radial variable $r=\tanh\rho$, the regular 
solution can be expressed in terms of a hypergeometric function,
\begin{equation}
 R^{\mathrm{reg}}_{\nu;k,m}(\rho)
 =r^{|m|}(\operatorname{sech}\rho)^{2h}
 {}_2F_1(a,b;c;r^2),
 \qquad r=\tanh\rho,
 \label{eq:boundary-regular-radial}
\end{equation}
with parameters
\begin{equation}
 a=h+\frac{|m|-ik}{2},\qquad
 b=h+\frac{|m|+ik}{2},\qquad
 c=1+|m|.
 \label{eq:boundary-hypergeometric-parameters}
\end{equation}
Here $h=(1+\nu)/2$, as defined in \eqref{eq:boundary-weight}.
The reduction to the hypergeometric equation and the 
construction of the second, singular radial solution are 
presented in the appendices.

Having fixed the interior behavior, we can extract the 
source and response coefficients from the near-boundary 
expansion of the regular solution. Using the defining function 
$\varepsilon=2e^{-\rho}$ and the relation
$\operatorname{sech}\rho=\varepsilon/(1+\varepsilon^2/4)$, 
the hypergeometric connection formula yields
\begin{equation}
 \begin{aligned}
 R^{\mathrm{reg}}_{\nu;k,m}
 ={}&
 S_{\nu;k,m}\,
 \varepsilon^{1-\nu}
 \left(1+O(\varepsilon^2)\right)+
 V_{\nu;k,m}\,
 \varepsilon^{1+\nu}
 \left(1+O(\varepsilon^2)\right),
 \end{aligned}
 \label{eq:boundary-regular-asymptotics}
\end{equation}
where
\begin{equation}
 S_{\nu;k,m}
 =\frac{\Gamma(c)\Gamma(\nu)}
        {\Gamma(a)\Gamma(b)},
 \qquad
 V_{\nu;k,m}
 =\frac{\Gamma(c)\Gamma(-\nu)}
        {\Gamma(c-a)\Gamma(c-b)}.
 \label{eq:boundary-source-response-coefficients}
\end{equation}
The coefficients $S_{\nu;k,m}$ and $V_{\nu;k,m}$ encode the 
relative contributions of the two asymptotic branches of 
the axis-regular solution.

Since the regular radial solution is fixed up to an overall 
normalization, prescribing its source coefficient determines 
its response. For generic spectral parameters with 
$S_{\nu;k,m}\neq0$, the resulting Dirichlet-to-response map 
is diagonal in the cylinder Fourier basis,
\begin{equation}
 A_{\nu;m}(k)
 =\mathcal F_\nu(k,m)J_{\nu;m}(k),
 \label{eq:boundary-dirichlet-response}
\end{equation}
with the exact spectral multiplier
\begin{equation}
 \begin{aligned}
 \mathcal F_\nu(k,m)
 ={}&\frac{V_{\nu;k,m}}{S_{\nu;k,m}}
 =\frac{\Gamma(-\nu)}{\Gamma(\nu)}
 \frac{
 \Gamma\left(h+\frac{|m|-ik}{2}\right)
 \Gamma\left(h+\frac{|m|+ik}{2}\right)}
 {
 \Gamma\left(1-h+\frac{|m|+ik}{2}\right)
 \Gamma\left(1-h+\frac{|m|-ik}{2}\right)}.
 \end{aligned}
 \label{eq:boundary-response-multiplier}
\end{equation}

Equation~\eqref{eq:boundary-response-multiplier} contains the 
complete nonlocal radial response of the scalar field on the 
undeformed hyperbolic cylinder. Its Gamma-function structure 
encodes the relation between the two asymptotic branches imposed 
by interior regularity. It will enter both the renormalized 
boundary two-point function and the reflection properties of 
the physical Cartan harmonics.

The fixed-charge response is now obtained by analytically 
continuing the cylinder spectral parameter according to 
$ik\mapsto\omega=2q-m$. The corresponding multiplier becomes
\begin{equation}
 \mathcal F_{h,q;m}
 =\frac{\Gamma(-\nu)}{\Gamma(\nu)}
 \frac{\Gamma(a_m)\Gamma(b_m)}
 {\Gamma(c_m-a_m)\Gamma(c_m-b_m)},
 \qquad \nu=2h-1,
 \label{eq:boundary-chiral-multiplier}
\end{equation}
where
\begin{equation}
 \begin{aligned}
 a_m&=h+\frac{|m|-(2q-m)}2,\\
 b_m&=h+\frac{|m|+(2q-m)}2,\\
 c_m&=1+|m|.
 \end{aligned}
 \label{eq:boundary-chiral-radial-parameters}
\end{equation}
In terms of the quasiperiodic Fourier coefficients introduced 
in \eqref{eq:boundary-quasiperiodic-source}, the chiral 
source--response relation therefore reads
\begin{equation}
 A_{\nu,m}=\mathcal F_{h,q;m}j_{\nu,m}.
 \label{eq:boundary-chiral-response}
\end{equation}

The multipliers \eqref{eq:boundary-response-multiplier} and 
\eqref{eq:boundary-chiral-multiplier} are meromorphic functions 
of the spectral parameters. Their interpretation as ordinary 
Dirichlet-to-response maps requires nonresonant asymptotic 
branches and a nonvanishing source coefficient. Zeros of 
$S_{\nu;k,m}$ signal the existence of regular homogeneous 
solutions with vanishing Dirichlet source. For example, in the 
analytically continued fixed-charge sector, the choice $q=h$ 
and $m=0$ gives the axis-regular solution
$e^{-2h\tau}\operatorname{sech}^{2h}\rho$, whose source 
coefficient vanishes. The corresponding unit-source 
normalization consequently develops a pole.

Such exceptional values are naturally described by the 
meromorphic family of radial solutions, but do not define 
an ordinary invertible Dirichlet problem. Similarly, resonant 
integer values of $\nu$ require a separate treatment of the 
logarithmic asymptotic branches, the finite-part prescription, 
and the associated local logarithmic counterterms. Unless 
stated otherwise, we work at generic nonresonant spectral 
parameters with nonvanishing source coefficients.

The fixed-charge multiplier 
\eqref{eq:boundary-chiral-multiplier} is the principal result 
of the scalar boundary construction on the cylinder. It 
provides the spectral data needed to reconstruct the chiral 
boundary two-point function and, subsequently, to construct 
the warped conformal-primary wavefunctions.

\subsection{CSS-compatible hyperbolic metric representatives}
\label{subsec:boundary-css-prescription}

We now turn to a geometric realization of the warped celestial 
description, inspired by the Comp\`ere--Song--Strominger (CSS) 
boundary conditions in three-dimensional gravity
\cite{CompereSongStrominger2013}. In contrast to the preceding 
construction, where the chiral structure was introduced through 
a restriction on the scalar source, we now consider a family 
of hyperbolic metrics with nontrivial chiral boundary data. 
The scalar Dirichlet polarization is specified independently 
of the gravitational boundary conditions.

The starting point is the Milne cone
\begin{equation}
 ds_4^2=-dT^2+T^2h_{ab}(Y)dY^a dY^b.
 \label{eq:boundary-css-cone}
\end{equation}
An important property of this geometry is that the 
four-dimensional metric is locally flat whenever the 
$T$-independent leaf metric $h_{ab}$ has constant sectional 
curvature $-1$. This allows us to incorporate locally 
hyperbolic CSS-compatible metrics into the Milne construction 
while preserving the local flatness of the four-dimensional 
geometry. For complexified leaf metrics, this statement is 
understood in the corresponding complexified spacetime. 
Throughout this construction, we take the leaf data to be 
independent of the Milne time $T$.

To describe the relevant family of metrics, introduce a 
Fefferman--Graham radial coordinate $z$, with the conformal 
boundary at $z=0$, and complex boundary coordinates $(x,y)$. 
The vacuum hyperbolic metric takes the form
\begin{equation}
 h_0=\frac{dz^2+dx\,dy}{z^2}.
 \label{eq:boundary-css-vacuum}
\end{equation}
Introducing a chiral function $B(x)$ through the coordinate 
shift $v=y-B(x)$, we consider the CSS-compatible family
\begin{equation}
 \begin{aligned}
 h_{\mathrm{CSS}}={}&\frac{dz^2}{z^2}
 +\frac{dx\,dv}{z^2}
 +a(x)\,dx^2+b\,dv^2+z^2a(x)b\,dx\,dv,
 \end{aligned}
 \label{eq:boundary-css-metric}
\end{equation}
where $a(x)$ is a chiral function and $b$ is a fixed constant.

The geometric role of these parameters becomes transparent 
in the Fefferman--Graham expansion,
\begin{equation}
 \begin{aligned}
 h_{\mathrm{CSS}}
 &=\frac{dz^2}{z^2}
 +\frac1{z^2}
 \left(g_{(0)}+z^2g_{(2)}+z^4g_{(4)}\right),\\
 g_{(0)}&=dx\,dv,\\
 g_{(2)}&=a(x)\,dx^2+b\,dv^2,\\
 g_{(4)}&=a(x)b\,dx\,dv.
 \end{aligned}
 \label{eq:boundary-css-fg-data}
\end{equation}
The coefficient $g_{(4)}$ is fixed by the three-dimensional 
Einstein equations and does not constitute independent 
boundary data. Returning to the original coordinates $(x,y)$, 
the leading boundary metric becomes
\begin{equation}
 g_{(0)}=dx\,dy-B'(x)\,dx^2.
 \label{eq:boundary-css-leading-metric}
\end{equation}
Thus, while $B(x)$ parametrizes the chiral component of the 
leading boundary metric, $a(x)$ and $b$ enter the subleading 
Fefferman--Graham data.

Despite the presence of these nontrivial boundary functions, 
the metric \eqref{eq:boundary-css-metric} satisfies
\begin{equation}
 R_{ab}[h_{\mathrm{CSS}}]=-2h^{\mathrm{CSS}}_{ab},
 \label{eq:boundary-css-curvature}
\end{equation}
and therefore has constant sectional curvature $-1$. Its 
inverse metric and exact Laplace--Beltrami operator are given 
in Appendix~\ref{app:css-renormalization}. As we will see below, 
the constant-curvature property allows the metric to be 
locally mapped to the vacuum hyperbolic geometry, providing 
an exact method for solving the scalar boundary-value problem.

For general chiral data, \eqref{eq:boundary-css-metric} 
defines a complexified hyperbolic metric. On the standard 
Euclidean real section, specified by $v=x^*$ and real $z>0$, 
reality requires $a(x)=b^*$. Since $b$ is held fixed, a 
nonconstant $a(x)$ therefore requires either complexification 
or a different choice of real section. On the standard real 
section, the tangential metric eigenvalues are
$(z^{-1}\pm |a|z)^2$, so the metric is positive definite 
away from the degeneracy locus $1-abz^4=0$. These local 
properties do not determine the global reality conditions, 
monodromy, or admissible identifications of the geometry.

Having specified the background, we now turn to the scalar 
representation. The metric is independent of the coordinate 
$v$, and hence $\partial_v$ generates an isometry of the 
complexified geometry. It is therefore natural to decompose 
the scalar field into sectors of definite charge under 
$-i\partial_v$,
\begin{equation}
 -i\partial_v\varphi_{\nu,Q}
 =Q\varphi_{\nu,Q},
 \qquad
 \varphi_{\nu,Q}(z,x,v)
 =e^{iQv}\chi_{\nu,Q}(z,x).
 \label{eq:boundary-css-fixed-charge}
\end{equation}
Here $Q$ denotes the charge in the CSS coordinates; its 
relation to the cylinder charge $q$ will be established in 
the next subsection. The choice of a definite charge sector 
is a restriction on the scalar representation, independent 
of the gravitational boundary polarization.

The effect of the chiral metric data on scalar propagation 
is particularly transparent in the $b=0$ sector. Substituting 
\eqref{eq:boundary-css-fixed-charge} into the hyperbolic 
eigenvalue equation gives
\begin{equation}
 \begin{aligned}
 \bigl[
 z^2\partial_z^2-z\partial_z
 +4iQz^2\partial_x
 +4Q^2a(x)z^4
 -(\nu^2-1)
 \bigr]\chi_{\nu,Q}=0.
 \end{aligned}
 \label{eq:boundary-css-charged-equation}
\end{equation}
In the original coordinates $(x,y)$, after extracting the 
factor $e^{iQy}$, the shift induced by $B(x)$ is encoded 
in the charge-dependent derivative
\begin{equation}
 D_x=\partial_x+iQB'(x).
 \label{eq:boundary-css-covariant-derivative}
\end{equation}
The two chiral functions thus enter the scalar problem in 
different ways: $a(x)$ modifies the coordinate form of the 
bulk wave operator, while $B(x)$ introduces a flat, 
charge-dependent connection. Neither changes the radial 
indicial exponents $1\pm\nu$, and the source--response 
polarization introduced in 
Section~\ref{subsec:boundary-common} remains applicable.

Rather than solving the resulting differential equation 
directly, we can exploit the local equivalence between 
the CSS-compatible metric and the vacuum hyperbolic 
geometry. To this end, introduce uniformizing functions 
$f(x)$ and $g(v)$ satisfying the Schwarzian equations
\begin{equation}
 \begin{aligned}
 \{f,x\}&=-2a(x),\\
 \{g,v\}&=-2b,
 \end{aligned}
 \qquad
 \{f,x\}
 =\frac{f'''}{f'}-\frac32
 \left(\frac{f''}{f'}\right)^2.
 \label{eq:boundary-css-schwarzian}
\end{equation}
These functions determine a local bulk coordinate 
transformation $(z,x,v)\mapsto(Z,X,Y)$, in terms of 
which the metric reduces to
\begin{equation}
 h_{\mathrm{CSS}}
 =\frac{dZ^2+dX\,dY}{Z^2}.
 \label{eq:boundary-css-uniformized-metric}
\end{equation}
Near the conformal boundary, the transformation behaves as
\begin{equation}
 \begin{aligned}
 X&=f(x)+O(z^2),\\
 Y&=g(v)+O(z^2),\\
 Z&=z\sqrt{f'(x)g'(v)}
 \left[1+O(z^2)\right].
 \end{aligned}
 \label{eq:boundary-css-boundary-map}
\end{equation}
The complete bulk transformation is presented in 
Appendix~\ref{app:css-renormalization}.

In the $b=0$ sector, one may choose $g(v)=v$, and the 
uniformizing transformation simplifies considerably:
\begin{equation}
 \begin{aligned}
 X&=f(x),\\
 Z&=z\sqrt{f'(x)},\\
 Y&=y-B(x)-\frac{z^2f''(x)}{2f'(x)}.
 \end{aligned}
 \label{eq:boundary-css-bzero-map}
\end{equation}
The uniformization makes it possible to construct scalar 
solutions on the CSS-compatible background directly from 
solutions on the vacuum hyperbolic space. Since the scalar 
field transforms by pullback, the construction is exact 
and does not require a perturbative expansion in the 
chiral functions $a(x)$ and $B(x)$.

We now implement this procedure for the Dirichlet 
boundary-value problem. The corresponding reconstruction 
kernel on the vacuum hyperbolic space is the Euclidean 
Poisson kernel
\begin{equation}
 K_\Delta^D(Z,X,Y;X_i,Y_i)
 =c_\Delta
 \left[
 \frac{Z}
 {Z^2+(X-X_i)(Y-Y_i)}
 \right]^\Delta,
 \label{eq:boundary-css-poisson-kernel}
\end{equation}
with normalization
\begin{equation}
 c_\Delta
 =\frac{\Gamma(\Delta)}
 {\pi\Gamma(\Delta-1)}
 =\frac{\nu}{\pi},
 \qquad \Delta=1+\nu.
 \label{eq:boundary-css-poisson-normalization}
\end{equation}
This normalization is chosen so that convolution with a 
boundary source $J_0(X,Y)$ reproduces $J_0$ as the 
coefficient of the $Z^{2-\Delta}$ asymptotic branch. 
The kernel and its boundary measure are initially defined 
on the Euclidean real section and subsequently continued 
to independent complex coordinates.

To express the reconstructed solution in CSS coordinates, 
we must account for the transformation of the radial 
defining function. It follows from 
\eqref{eq:boundary-css-boundary-map} that the source 
coefficient transforms according to
\begin{equation}
 J(x,v)
 =[f'(x)g'(v)]^{1-h}
 J_0(f(x),g(v)).
 \label{eq:boundary-css-source-transformation}
\end{equation}
The source therefore carries the complementary conformal 
weights $(1-h,1-h)$, as expected from the radial scaling 
$z^{2-2h}$.

Introducing the oriented boundary measure
\begin{equation}
 d\mu_{(0)}
 =\frac{i}{2}\,dx\wedge dv,
 \label{eq:boundary-css-boundary-measure}
\end{equation}
and combining the source transformation with the Jacobian 
of the boundary uniformization, we obtain the bulk solution 
with prescribed source $J$:
\begin{equation}
 \begin{aligned}
 \varphi_{\nu,J}^{\mathrm{CSS}}(z,x,v)
 ={}&c_\Delta
 \int d\mu_{(0)}(x_i,v_i)\,
 [f'(x_i)g'(v_i)]^h J(x_i,v_i)\\
 &\times
 \left[
 \frac{Z}
 {Z^2+[X-f(x_i)][Y-g(v_i)]}
 \right]^\Delta.
 \end{aligned}
 \label{eq:boundary-css-reconstruction}
\end{equation}
Here $(Z,X,Y)$ are the uniformizing coordinates evaluated 
at the bulk point $(z,x,v)$, while the integration variables 
$(x_i,v_i)$ label boundary insertions.

Equation~\eqref{eq:boundary-css-reconstruction} provides 
the exact local reconstruction of the scalar field on the 
CSS-compatible background. It satisfies the hyperbolic 
eigenvalue equation and reproduces the prescribed source 
in the defining function $z$. The dependence on the chiral 
metric data is entirely encoded in the uniformizing 
functions and the coordinate transformation. In particular, 
the coefficient of the complementary asymptotic branch 
can be extracted directly from this expression, yielding 
the source--response map needed for the renormalized 
boundary two-point functions.

The construction applies on patches where the uniformizing 
map and the analytically continued integration cycle are 
nonsingular. Extending it to a global boundary-value problem 
requires additional information about the monodromy of the 
uniformizing functions, the choice of real section, global 
identifications, and interior regularity. These are separate 
from the local reconstruction established here.

\subsection{Relation between the two boundary prescriptions}
\label{subsec:boundary-comparison}

The two constructions developed above provide complementary 
realizations of the warped celestial description. They share 
the same local four-dimensional Klein--Gordon dynamics, the 
hyperbolic spectral parameter $\nu$, and the radial asymptotic 
exponents $1\mp\nu$. In both cases, the scalar Dirichlet 
polarization identifies $J$ as the prescribed boundary source, 
while the response $A[J]$ is determined by the corresponding 
interior regularity prescription.

The distinction between the two approaches lies in the way 
the chiral structure is introduced. In the first construction, 
the geometry remains that of undeformed Minkowski spacetime, 
and the restriction is imposed directly on the scalar source 
through $(i\partial_v-q)J=0$. In the second, the CSS-compatible 
boundary conditions concern the metric data, allowing for 
nontrivial chiral functions $a(x)$ and $B(x)$, together with 
a fixed parameter $b$. The scalar Dirichlet polarization 
and the selection of a definite charge sector are imposed 
independently of these geometric conditions.

Although the two prescriptions are not equivalent in general, 
they admit a common geometric realization. Consider the 
following choice of parameters and coordinates in the 
CSS-compatible family \eqref{eq:boundary-css-metric}:
\begin{equation}
 \begin{gathered}
 a=b=\frac14,\qquad B=0,\qquad
 z=2e^{-\rho},\\
 x_{\mathrm{CSS}}=iu=\tau+i\phi,\qquad
 v_{\mathrm{CSS}}=iv=\tau-i\phi.
 \end{gathered}
 \label{eq:boundary-css-cylinder-identification}
\end{equation}
With this identification, the metric becomes
\begin{equation}
 \begin{aligned}
 h_{\mathrm{CSS}}
 ={}&d\rho^2+
 \left(z^{-2}+\frac12+\frac{z^2}{16}\right)d\tau^2+
 \left(z^{-2}-\frac12+\frac{z^2}{16}\right)d\phi^2\\
 ={}&d\rho^2+\cosh^2\!\rho\,d\tau^2
 +\sinh^2\!\rho\,d\phi^2.
 \end{aligned}
 \label{eq:boundary-css-cylinder-metric}
\end{equation}
We thus recover precisely the hyperbolic cylinder 
\eqref{eq:warped-cyl-geometry} underlying the scalar-source 
construction. The apparent degeneracy of the 
Fefferman--Graham coordinates at $z=2$ corresponds to the 
axis $\rho=0$, where the angular circle shrinks smoothly 
upon imposing the identification $\phi\sim\phi+2\pi$.

The geometric identification also determines the relation 
between the charge conventions employed in the two 
constructions. In particular,
\begin{equation}
 -i\partial_{v_{\mathrm{CSS}}}=iP_0,
 \qquad Q=iq,
 \qquad e^{iQv_{\mathrm{CSS}}}=e^{-iqv}.
 \label{eq:boundary-css-cylinder-charge}
\end{equation}
The corresponding fixed-charge scalar equations therefore 
coincide under the coordinate and charge identifications 
\eqref{eq:boundary-css-cylinder-identification} and 
\eqref{eq:boundary-css-cylinder-charge}. In particular, 
they have the same radial asymptotic structure and admit 
the same axis-regular radial solutions.

The equivalence can also be made explicit at the level 
of the near-boundary differential operators. Introduce 
the cylinder operators
\begin{equation}
 D_0=\partial_\tau^2+\partial_\phi^2,
 \qquad
 D_2=\frac12(\partial_\phi^2-\partial_\tau^2).
 \label{eq:boundary-cylinder-differential-operators}
\end{equation}
On the common cylinder representative, the differential 
operators entering the CSS near-boundary expansion satisfy
\begin{equation}
 \begin{aligned}
 \Box_{(0)}&=D_0,\qquad
 b\partial_{x_{\mathrm{CSS}}}^2+
 a\partial_{v_{\mathrm{CSS}}}^2=-\frac14D_2,\qquad
 ab=\frac1{16},
 \end{aligned}
 \label{eq:boundary-css-cylinder-operators}
\end{equation}
where $\Box_{(0)}=4\partial_x\partial_v$ in the CSS 
coordinates. These relations ensure that the local 
source descendants, as well as the differential operators 
entering the Hamilton--Jacobi subtraction, agree under 
the same identification.

The hyperbolic cylinder therefore provides a common 
geometric setting in which the two constructions reduce 
to the same unprojected scalar boundary-value problem. 
The comparison of their charge-resolved observables, 
however, involves an additional analytic ingredient. 
The reduced kernels depend not only on the underlying 
geometry but also on the contour, measure, and branch 
prescription used to implement the charge projection.

For example, at $b=1/4$ and $Q=iq$, the real-$w$ CSS 
Fourier transform with the $w+i0$ prescription leads, 
in the conventions adopted below, to a reduced response 
that differs from its cylinder counterpart by the factor 
$2e^{-2\pi i(h-q)}$. Matching the two reduced descriptions 
therefore requires a corresponding identification of the 
integration cycles, orientations, and source normalizations. 
This additional identification does not follow from the 
local equivalence of the scalar equations alone.

A related distinction concerns the choice of charge basis. 
The planar fixed-charge representation associated with 
the $b=0$ sector diagonalizes translations in the planar 
right coordinate, whereas the cylinder construction 
diagonalizes the corresponding Cartan generator. Indeed, 
under the exponential map $y_{\mathrm P}=e^{iv}$, one has
\begin{equation}
 i\partial_v
 =-y_{\mathrm P}\partial_{y_{\mathrm P}}.
 \label{eq:boundary-planar-cylinder-generator}
\end{equation}
Cylinder translations are thus realized as planar dilations. 
The relation between the planar translation basis and the 
cylinder Cartan basis involves a Fourier--Mellin change 
of representation, together with the appropriate boundary 
Weyl factors. For nonzero $b$, the uniformizing coordinate 
$g(v)$ may itself realize the translation generator as 
a dilation, making the relation to the Cartan representation 
more direct.

Having established the common geometric and spectral 
structure of the two prescriptions, we can now formulate 
a unified holographic renormalization procedure for their 
scalar boundary responses.

\subsection{Radial holographic renormalization}
\label{subsec:boundary-renormalization}

The regular bulk solutions constructed in the preceding 
subsections determine the response $A[J]$ associated with 
a prescribed scalar source. Our next objective is to 
construct the renormalized boundary functional that 
generates this response. The essential step is to separate 
the local contributions determined by the asymptotic 
expansion from the nonlocal information encoded in 
the regular bulk solution.

We perform the renormalization mode by mode on the 
hyperbolic leaves, keeping the temporal profile fixed. 
This procedure concerns the radial boundary-value problem 
on an individual leaf and is therefore distinct from the 
flat-space radial Hamilton--Jacobi construction developed 
in Ref.~\cite{AmmonCaponeSieling2026}.

For a generic spectral parameter $\nu$, consider the 
quadratic action on a hyperbolic leaf,
\begin{equation}
 S_{\mathrm{leaf}}[\varphi_\nu;h]
 =-\frac12\int d^3Y\sqrt{h}\,
 \left(
 h^{ab}\partial_a\varphi_\nu
       \partial_b\varphi_\nu
 +(\nu^2-1)\varphi_\nu^2
 \right).
 \label{eq:boundary-leaf-action}
\end{equation}
For complex spectral modes, this expression is understood 
as a bilinear pairing between the corresponding dual 
sectors. The appropriate reality pairing is imposed when 
the real four-dimensional scalar field is reconstructed. 
Variation of the action yields the hyperbolic eigenvalue 
equation
\begin{equation}
 \left(\Box_h-(\nu^2-1)\right)\varphi_\nu=0.
 \label{eq:boundary-leaf-eom}
\end{equation}

The evaluation of the action on solutions with nonvanishing 
boundary sources generally produces radial divergences. 
To regulate these contributions, we introduce a cutoff 
surface at $s=\varepsilon$, where $s$ denotes the radial 
defining function: $s=2e^{-\rho}$ for the hyperbolic 
cylinder and $s=z$ for the CSS-compatible geometry. 
In both cases, the outward-pointing radial unit normal 
is given by $n=-s\partial_s$.

Using the equation of motion and integrating by parts, 
the regulated on-shell action reduces to a boundary 
functional,
\begin{equation}
 S_{\mathrm{os},\varepsilon}
 =\frac12\int d\mu_{\gamma_\varepsilon}\,
 \varphi_\nu\,
 \varepsilon\partial_\varepsilon\varphi_\nu,
 \label{eq:boundary-regulated-action}
\end{equation}
where $d\mu_{\gamma_\varepsilon}$ is the induced measure 
on the cutoff surface. We assume the interior regularity 
conditions and boundary pairing for which no additional 
interior or endpoint contributions arise.

For the defining functions adopted in the two 
constructions, the induced measure has the asymptotic 
expansion
\begin{equation}
 d\mu_{\gamma_\varepsilon}
 =\varepsilon^{-2}
 \left[1+O(\varepsilon^4)\right]d\mu_{(0)}.
 \label{eq:boundary-cutoff-measure}
\end{equation}
Here $d\mu_{(0)}=d\tau\,d\phi$ on the cylinder, while 
in the CSS coordinates we employ the oriented boundary 
measure defined in \eqref{eq:boundary-css-boundary-measure}.

The structure of the divergences can be determined directly 
from the near-boundary solution. For generic nonresonant 
values of $\nu$, we write
\begin{equation}
 \begin{aligned}
 \varphi_\nu
 ={}&\varepsilon^{1-\nu}
 \left(
 J+\varepsilon^2J_{(2)}
 +\varepsilon^4J_{(4)}+\cdots
 \right)+\varepsilon^{1+\nu}
 \left(
 A+\varepsilon^2A_{(2)}+\cdots
 \right).
 \end{aligned}
 \label{eq:boundary-renormalization-expansion}
\end{equation}
The two asymptotic branches play distinct roles in the 
renormalization procedure. The coefficients $J_{(2n)}$ 
are determined recursively by the near-boundary field 
equation and are local differential expressions in the 
source $J$. The independent coefficient $A$, by contrast, 
is fixed by the interior regularity prescription and 
contains the nonlocal dependence on the boundary source.

The first source descendant is given by
\begin{equation}
 J_{(2)}
 =\frac{\Box_{(0)}}{4(\nu-1)}J,
 \label{eq:boundary-first-descendant}
\end{equation}
where $\Box_{(0)}=D_0$ on the hyperbolic cylinder and 
$\Box_{(0)}=4\partial_x\partial_v$ in the CSS coordinates. 
The subleading CSS metric data $a(x)$ and $b$ first 
contribute to the source expansion at order 
$\varepsilon^4$. The higher-order coefficients and 
their explicit dependence on the background geometry 
are collected in Appendix~\ref{app:css-renormalization}.

The local structure of the source descendants provides 
a systematic way to construct the counterterms. Following 
the radial Hamilton--Jacobi formulation of holographic 
renormalization
\cite{deHaroSkenderisSolodukhin2001,Skenderis2002,
Papadimitriou2010}, we introduce the source-branch radial 
evolution operator $F_s$ through
\begin{equation}
 \varepsilon\partial_\varepsilon\varphi_s
 =F_s\varphi_s,
 \label{eq:boundary-hj-definition}
\end{equation}
where $\varphi_s$ denotes the asymptotic solution containing 
the prescribed source and its local descendants, without 
the independent response branch.

The near-boundary expansion of this operator begins as
\begin{equation}
 F_s
 =1-\nu+
 \frac{\varepsilon^2\Box_{(0)}}{2(\nu-1)}
 +O(\varepsilon^4).
 \label{eq:boundary-hj-expansion}
\end{equation}
Its higher-order terms follow recursively from the radial 
Riccati equation and consist of local differential 
operators constructed from the boundary metric data.

The divergent part of the on-shell action is removed by 
the counterterm functional
\begin{equation}
 S_{\mathrm{ct},\varepsilon}
 =-\frac12\int d\mu_{\gamma_\varepsilon}\,
 \varphi_\nu F_s\varphi_\nu,
 \label{eq:boundary-counterterm-action}
\end{equation}
where $F_s$ is understood with respect to the formally 
self-adjoint boundary pairing appropriate to the 
quadratic action. In a minimal local renormalization 
scheme, its asymptotic expansion is truncated at the 
order required to cancel the radial divergences.

It is useful to distinguish the two radial operators 
that enter the construction. The Hamilton--Jacobi 
operator $F_s$ is determined locally by the asymptotic 
geometry and governs the subtraction of the divergent 
source contributions. The Dirichlet-to-response 
multiplier $\mathcal F_\nu(k,m)$, obtained in 
\eqref{eq:boundary-response-multiplier}, instead 
encodes the nonlocal relation between the source 
and response imposed by interior regularity. 
Holographic renormalization isolates the latter 
by removing the divergent local contributions 
associated with the former.

The cancellation can be exhibited explicitly in the 
spectral domain $0<\operatorname{Re}\nu<1$, where only 
the leading counterterm $F_s=1-\nu$ is required. 
Substituting the asymptotic expansion 
\eqref{eq:boundary-renormalization-expansion} into 
the regulated action and the counterterm functional 
gives
\begin{equation}
 \begin{aligned}
 S_{\mathrm{os},\varepsilon}
 &=\frac12\int d\mu_{(0)}
 \left[
 (1-\nu)\varepsilon^{-2\nu}J^2
 +2JA+o(1)
 \right],\\
 S_{\mathrm{ct},\varepsilon}
 &=-\frac12\int d\mu_{(0)}
 \left[
 (1-\nu)\varepsilon^{-2\nu}J^2
 +2(1-\nu)JA+o(1)
 \right].
 \end{aligned}
 \label{eq:boundary-counterterm-cancellation}
\end{equation}
The divergent terms cancel, leaving the finite 
source--response pairing. The resulting renormalized 
quadratic functional is
\begin{equation}
 S_{\mathrm{ren}}^{(2)}[J;h]
 =\nu\int d\mu_{(0)}\,
 J\,A[J;h]+S_{\mathrm{local}}[J].
 \label{eq:boundary-renormalized-action}
\end{equation}
Here the argument $h$ denotes the hyperbolic leaf metric, 
rather than the conformal weight, and $S_{\mathrm{local}}$ 
collects the finite local contributions associated with 
the choice of renormalization scheme. The overall sign 
is inherited from the convention for the leaf action 
\eqref{eq:boundary-leaf-action}.

Equation~\eqref{eq:boundary-renormalized-action} is the 
central result of the radial renormalization procedure. 
It expresses the nonlocal part of the boundary functional 
entirely in terms of the response determined by the 
regular bulk solution. In particular, it applies to 
both the undeformed hyperbolic cylinder and the 
CSS-compatible metric representatives.

With the symmetric bilinear pairing appropriate to the 
quadratic action, variation with respect to the source 
yields
\begin{equation}
 \delta S_{\mathrm{ren}}^{(2)}
 =2\nu\int d\mu_{(0)}\,
 A\,\delta J+\delta S_{\mathrm{local}},
 \label{eq:boundary-renormalized-variation}
\end{equation}
and therefore the renormalized one-point response is
\begin{equation}
 \langle\mathcal O_\nu\rangle_J
 =2\nu A[J]+\text{local terms}.
 \label{eq:boundary-renormalized-response}
\end{equation}
The universal factor $2\nu$ is the difference between 
the two radial indicial exponents and is therefore 
independent of the choice of locally hyperbolic metric 
representative. The dependence on the background 
geometry and the interior regularity prescription is 
instead contained in the functional $A[J]$. A further 
variation with respect to the source gives the 
renormalized boundary two-point kernel.

For larger values of $\operatorname{Re}\nu$, additional 
higher-derivative counterterms are required, as determined 
by the expansion of $F_s$. Resonant integer values of 
$\nu$ require a separate treatment of the logarithmic 
asymptotic branches and their associated counterterms. 
In either case, finite local terms remain dependent 
on the renormalization scheme.

The continuation to the physical principal series deserves 
particular attention. As discussed in 
Section~\ref{subsec:boundary-common}, at $\nu=ip$ 
the source and response branches have the same absolute 
radial scaling. We therefore define the renormalized 
functional on the principal series by analytic continuation 
from a generic spectral domain,
\begin{equation}
 S_{\mathrm{ren}}(ip)
 =
 \left.
 \operatorname{AC}_{\nu}
 \left[
 \lim_{\varepsilon\to0}
 \left(
 S_{\mathrm{os},\varepsilon}(\nu)
 +S_{\mathrm{ct},\varepsilon}(\nu)
 \right)
 \right]
 \right|_{\nu=ip}.
 \label{eq:boundary-renormalization-continuation}
\end{equation}
The order of operations is essential: the local 
subtraction and the removal of the radial cutoff are 
performed before continuing to the principal series. 
Taking the cutoff limit directly at $\nu=ip$ need not 
produce the same result, since the two oscillatory 
radial branches have equal absolute order. The analytic 
continuation thus preserves the source--response 
polarization used to formulate the original Dirichlet 
problem.

The resulting functional provides a renormalized 
description of the scalar boundary data on each 
hyperbolic leaf. Its second variation determines the 
boundary two-point functions, which we evaluate explicitly 
below for the two warped boundary prescriptions.

The reconstruction of the four-dimensional scattering 
functional involves additional ingredients, including 
the Milne-time spectral pairing, the temporal endpoint 
terms, and the global continuation and normalization 
of the asymptotic states. These structures will be 
incorporated in the subsequent construction of warped 
conformal-primary wavefunctions and in the scattering 
formalism of Section~\ref{sec:warped-amplitudes}.

\subsection{Renormalized two-point functions}
\label{subsec:boundary-two-point}

Having established the renormalized boundary functional, we 
now determine the two-point functions associated with the 
two boundary prescriptions. The calculation reduces to 
extracting the source--response map from the regular bulk 
solutions and taking the second functional variation of 
\eqref{eq:boundary-renormalized-action}. We first consider 
the fixed-charge construction on the hyperbolic cylinder 
and subsequently extend the analysis to CSS-compatible 
backgrounds.

\subsubsection{The fixed-charge cylinder kernel}

We begin with an unrestricted scalar source on the real 
hyperbolic cylinder. Since the Dirichlet-to-response map 
is diagonal in the Fourier basis $e^{-ik\tau+im\phi}$, 
the renormalized quadratic functional takes the form
\begin{equation}
 \begin{aligned}
 S_{\mathrm{ren}}^{(2)}[J]
 ={}&2\pi\nu
 \sum_{m\in\mathbb Z}
 \int_{\mathbb R}\frac{dk}{2\pi}\,
 J_{\nu;m}(k)\,
 \mathcal F_\nu(k,m)\,
 J_{\nu;-m}(-k)+S_{\mathrm{local}}[J].
 \end{aligned}
 \label{eq:boundary-cylinder-fourier-action}
\end{equation}
The pairing of opposite Fourier labels follows from 
translation invariance along the cylinder. Taking the 
second functional variation with respect to the paired 
sources, we obtain the spectral two-point response
\begin{equation}
 \begin{aligned}
 \mathcal G_\nu(k,m)
 &=2\nu\,\mathcal F_\nu(k,m)\\
 &=2\nu\frac{\Gamma(-\nu)}{\Gamma(\nu)}
 \prod_{\sigma=\pm1}
 \frac{
 \Gamma\left(
 h+\frac{|m|+\sigma ik}{2}
 \right)}
 {
 \Gamma\left(
 1-h+\frac{|m|+\sigma ik}{2}
 \right)}
 \quad\bmod\;\text{local terms}.
 \end{aligned}
 \label{eq:boundary-spectral-two-point}
\end{equation}
This expression contains the complete nonlocal spectral 
response on the undeformed hyperbolic cylinder.

On the physical principal series $\nu=ip$, the radial 
response multiplier $\mathcal F_{ip}(k,m)$ has unit modulus 
for real $p$ and $k$, away from exceptional spectral values. 
This property reflects the relation between the two 
oscillatory radial branches and will subsequently enter 
the normalization and reflection properties of the physical 
Cartan harmonics. It should not, however, be interpreted 
as a positivity condition for a boundary WCFT.

We now pass to the mixed coordinate--charge representation 
by restricting the sources according to 
\eqref{eq:boundary-fixed-charge-condition}. The quadratic 
boundary pairing naturally couples a charge-$q$ source 
to its dual charge-$(-q)$ sector. Since the unrestricted 
pairing on the noncompact cylinder need not converge 
for generic complex charges, it is convenient to introduce 
a reduced boundary functional. For finite harmonic sums, 
this reduction is obtained by evaluating the mixed 
functional over a finite interval of $\tau$ and dividing 
by the interval length after performing the angular 
integration.

Choosing the reference contour at $\tau=0$, the reduced 
pairing becomes
\begin{equation}
 \begin{aligned}
 \langle j_{-q},j_q\rangle_{\mathrm{red}}
 &:=\int_0^{2\pi}du\,
 j_{-q}(u)j_q(u)\\
 &=2\pi\sum_{m\in\mathbb Z}
 j_{-q,-m}j_{q,m}.
 \end{aligned}
 \label{eq:boundary-reduced-pairing}
\end{equation}
Although the individual chiral sources are quasiperiodic, 
their opposite-charge pairing is periodic and therefore 
well defined on the cylinder.

Let $\mathsf F_q$ denote the chiral response operator 
whose Fourier multiplier is $\mathcal F_{h,q;m}$, as 
given in \eqref{eq:boundary-chiral-multiplier}. For 
independent sources of opposite charges, the reduced 
generating functional takes the form
\begin{equation}
 W_{\mathrm{red}}^{(q,-q)}
 =2\nu
 \langle j_{-q},\mathsf F_qj_q\rangle_{\mathrm{red}}
 +W_{\mathrm{local}}.
 \label{eq:boundary-reduced-functional}
\end{equation}
Its mixed second variation gives the response operator 
$2\nu\mathsf F_q$ with respect to the reduced measure $du$.

The neutral sector $q=0$ requires the usual distinction 
between a quadratic functional of a single source and 
a bilinear functional of two independent sources. When 
the two neutral sources are identified, the corresponding 
single-source functional is
\begin{equation}
 W_{\mathrm{single}}[j]
 =\frac12 W_{\mathrm{red}}^{(0,0)}[j,j]
 =\nu\langle j,\mathsf F_0j\rangle_{\mathrm{red}}
 +W_{\mathrm{local,single}}.
 \label{eq:boundary-single-source-functional}
\end{equation}
The factor of $1/2$ ensures that its second variation 
reproduces the same normalization $2\nu\mathsf F_0$ 
as the mixed variation of the independent-source 
functional.

Restoring the dependence on the right cylinder coordinate, 
we obtain the fixed-charge response kernel in the form 
of a twisted Fourier series,
\begin{equation}
 \mathcal G_{\nu,q}^{\mathrm C}(x,v_{12})
 =\frac{2\nu}{2\pi}e^{-iqv_{12}}
 \sum_{m\in\mathbb Z}
 \mathcal F_{h,q;m}e^{-i(q-m)x},
 \label{eq:boundary-chiral-two-point-series}
\end{equation}
where
\begin{equation}
 x=u-u_0,\qquad v_{12}=v-v_0.
 \label{eq:boundary-two-point-differences}
\end{equation}
The superscript $\mathrm C$ refers to the cylinder 
prescription. The Fourier series is understood either 
in its convergence domain or through meromorphic 
continuation as a distribution.

The Gamma-function structure of the spectral multiplier 
allows the Fourier series to be resummed explicitly. 
Using the Fourier coefficients of the cylinder power law, 
one finds
\begin{equation}
 \begin{aligned}
 &\frac1{2\pi}\sum_{m\in\mathbb Z}
 \mathcal F_{h,q;m}e^{-i(q-m)x}\\
 &\qquad=
 \frac{\Gamma(h-q)\Gamma(h+q)}
 {2\pi\Gamma(2h-1)}
 \frac{e^{-iqx}}
 {(1-e^{ix})^{h-q}
  (1-e^{-ix})^{h+q}}.
 \end{aligned}
 \label{eq:boundary-chiral-fourier-sum}
\end{equation}
This identity is initially established as an Abel-regularized, 
locally integrable Fourier distribution for 
$\operatorname{Re}h<1/2$, subject to the appropriate 
additional restrictions on $h\pm q$, and is subsequently 
extended by meromorphic distributional continuation. 
Since this initial convergence domain differs from 
the radial renormalization domain, the comparison is 
understood at the level of their meromorphic continuations, 
rather than as a pointwise identity at coincident 
insertions. The derivation and the associated branch 
prescriptions are presented in 
Appendix~\ref{app:css-renormalization}.

Substituting \eqref{eq:boundary-chiral-fourier-sum} into 
\eqref{eq:boundary-chiral-two-point-series}, we obtain 
the closed expression for the renormalized fixed-charge 
response,
\begin{equation}
 \begin{aligned}
 \mathcal G_{h,q}^{\mathrm C}
 (u,v;u_0,v_0)
 ={}&
 \frac{2\nu\,\Gamma(h-q)\Gamma(h+q)}
 {2\pi\Gamma(2h-1)}\\
 &\times
 \frac{
 e^{-iq[(v-v_0)+(u-u_0)]}}
 {
 (1-e^{i(u-u_0)})^{h-q}
 (1-e^{-i(u-u_0)})^{h+q}}
 +\text{contact terms},
 \end{aligned}
 \label{eq:boundary-cylinder-two-point-closed}
\end{equation}
where $\nu=2h-1$. The product of the two chiral powers 
encodes both the conformal weight and the charge-dependent 
quasiperiodicity of the kernel.

The warped conformal structure becomes particularly 
transparent on the ordered interval $0<u-u_0<2\pi$. 
Choosing the principal branches of the two factors 
in the denominator, the expression simplifies to
\begin{equation}
 \begin{aligned}
 &\left\langle
 \mathcal O_{h,q}(u,v)
 \mathcal O_{h,-q}(u_0,v_0)
 \right\rangle_{\mathrm{leaf}}\\
 &\qquad=
 \mathcal N_{h,q}^{\mathrm C}
 \frac{e^{-iq(v-v_0)}}
 {[2\sin((u-u_0)/2)]^{2h}}
 +\text{contact terms},
 \end{aligned}
 \label{eq:boundary-cylinder-warped-two-point}
\end{equation}
with normalization
\begin{equation}
 \mathcal N_{h,q}^{\mathrm C}
 =e^{-i\pi q}
 \frac{2\nu\,\Gamma(h-q)\Gamma(h+q)}
 {2\pi\Gamma(2h-1)}.
 \label{eq:boundary-cylinder-two-point-normalization}
\end{equation}
The phase $e^{-i\pi q}$ is associated with the chosen 
ordering and analytic branch. Continuation to other 
ordering intervals must be consistent with the 
quasiperiodicity of the original Fourier kernel.

Equation~\eqref{eq:boundary-cylinder-warped-two-point} 
is the central result of the fixed-charge boundary 
construction. The exponential dependence on the right 
coordinate is dictated by charge covariance, while 
the chiral power law is fixed by the conformal weight 
$h$. This is precisely the global warped-primary 
structure anticipated in 
\eqref{eq:warped-expected-two-point}.

In contrast to the purely symmetry-based determination 
of the coordinate dependence, the bulk calculation 
also fixes the nonlocal normalization 
$\mathcal N_{h,q}^{\mathrm C}$ in the chosen radial 
and reduced-source conventions. The characteristic 
Gamma-function dependence is a direct consequence 
of regular scalar propagation on the hyperbolic 
leaf.

\subsubsection{Two-point functions on CSS-compatible backgrounds}

We now extend the calculation to the CSS-compatible 
hyperbolic geometries introduced in 
Section~\ref{subsec:boundary-css-prescription}. The 
essential advantage of this construction is that 
the scalar boundary response can be obtained directly 
from the uniformized reconstruction formula 
\eqref{eq:boundary-css-reconstruction}.

Recall that the local geometry is determined by the 
uniformizing functions $f(x)$ and $g(v)$, together 
with the chiral coordinate shift $v=y-B(x)$. 
Extracting the coefficient of the $z^{1+\nu}$ 
asymptotic branch from the reconstructed bulk solution 
gives, away from coincident boundary points,
\begin{equation}
 \begin{aligned}
 A(x,v)={}&c_\Delta
 \int d\mu_{(0)}(x_i,v_i)\,
 J(x_i,v_i)\\
 &\times
 \frac{
 [f'(x)f'(x_i)g'(v)g'(v_i)]^h}
 {
 [f(x)-f(x_i)]^\Delta
 [g(v)-g(v_i)]^\Delta}
 +A_{\mathrm{local}},
 \end{aligned}
 \label{eq:boundary-css-response-functional}
\end{equation}
where $\Delta=2h=1+\nu$. The nonlocal response is 
therefore expressed in terms of the vacuum boundary 
kernel transformed by the two uniformizing functions.

Using the renormalized variational relation 
\eqref{eq:boundary-renormalized-variation}, we obtain 
the nonlocal two-point kernel
\begin{equation}
 \begin{aligned}
 \mathcal G_\nu^{a,b,B}(1,2)
 ={}&\frac{2\nu^2}{\pi}
 \frac{
 [f'(x_1)f'(x_2)]^h}
 {[f(x_1)-f(x_2)]^{2h}}
 \frac{
 [g'(v_1)g'(v_2)]^h}
 {[g(v_1)-g(v_2)]^{2h}},
 \end{aligned}
 \label{eq:boundary-css-full-two-point}
\end{equation}
where
\begin{equation}
 v_i=y_i-B(x_i).
 \label{eq:boundary-css-v-coordinates}
\end{equation}
The overall coefficient follows from the normalization 
$c_\Delta=\nu/\pi$ of the Euclidean Poisson kernel 
and the universal factor $2\nu$ in the renormalized 
source--response relation. It is fixed here by the 
chosen leaf action and boundary-measure conventions.

The factorized structure of 
\eqref{eq:boundary-css-full-two-point} reflects its 
origin in the locally uniformized hyperbolic geometry. 
Each factor transforms as a conformal two-point kernel 
of weight $h$ under the corresponding boundary 
reparametrization.

To obtain the warped representation, we retain the 
coordinate dependence of the left sector while 
diagonalizing translations in the right coordinate. 
For the constant-$b$ uniformizations considered here, 
the right factor depends only on the separation 
$w=v_1-v_2$. We therefore introduce the charge-space 
coefficient
\begin{equation}
 \mathcal F_{\Delta,b}(Q)
 =\int_{\mathcal C}dw\,e^{-iQw}
 \frac{
 [g'(v_1)g'(v_2)]^h}
 {[g(v_1)-g(v_2)]^\Delta},
 \qquad \Delta=2h,
 \label{eq:boundary-css-charge-transform}
\end{equation}
where the contour $\mathcal C$ specifies the 
ordering and analytic continuation of the right 
coordinate.

The resulting charge-resolved two-point kernel is
\begin{equation}
 \begin{aligned}
 \mathcal G_{\nu,Q}^{a,b,B}(1,2)
 ={}&\frac{2\nu^2}{\pi}
 \mathcal F_{\Delta,b}(Q)
 e^{iQ[y_{12}-B(x_1)+B(x_2)]}\\
 &\times
 \frac{
 [f'(x_1)f'(x_2)]^h}
 {[f(x_1)-f(x_2)]^{2h}},
 \end{aligned}
 \label{eq:boundary-css-warped-two-point}
\end{equation}
with $y_{12}=y_1-y_2$. The unprojected kernel is 
recovered through the inverse Fourier transform, 
using the measure $dQ/(2\pi)$ and the corresponding 
integration prescription.

This expression makes the distinct roles of the CSS 
boundary data manifest. The function $a(x)$ determines 
the left conformal structure through the uniformizing 
map $f(x)$, the function $B(x)$ introduces a 
charge-dependent phase, and the constant parameter $b$ 
controls the spectral coefficient 
$\mathcal F_{\Delta,b}(Q)$. We now evaluate this 
coefficient explicitly for the two relevant classes 
of uniformization.

For $b=0$, the right uniformizing map may be chosen 
as $g(v)=v$. The right factor then reduces to a 
planar power law. With the ordered distribution 
$(w+i0)^{-\Delta}$, its Fourier transform is
\begin{equation}
 \begin{aligned}
 \mathcal F_{\Delta,0}(Q)
 &=\int_{\mathbb R}dw\,
 e^{-iQw}(w+i0)^{-\Delta}\\
 &=\frac{2\pi e^{-i\pi\Delta/2}}
 {\Gamma(\Delta)}
 \Theta(Q)Q^{\Delta-1}.
 \end{aligned}
 \label{eq:boundary-css-plane-transform}
\end{equation}
The identity is initially understood on the real 
charge contour in the corresponding distributional 
domain and is extended in the spectral parameters 
using the prescribed analytic continuation. The 
support condition $\Theta(Q)$ follows from the 
chosen $i0$ prescription.

Substituting this result into 
\eqref{eq:boundary-css-warped-two-point}, we obtain
\begin{equation}
 \begin{aligned}
 \mathcal G_{\nu,Q}^{a,0,B}(1,2)
 ={}&\mathcal N_{\nu,Q}\,
 e^{iQ[y_{12}-B(x_1)+B(x_2)]}
 \frac{
 [f'(x_1)f'(x_2)]^h}
 {[f(x_1)-f(x_2)]^{2h}},
 \end{aligned}
 \label{eq:boundary-css-bzero-two-point}
\end{equation}
where
\begin{equation}
 \mathcal N_{\nu,Q}
 =\frac{2\nu^2}{\pi}\,
 \mathcal F_{\Delta,0}(Q).
 \label{eq:boundary-css-bzero-normalization}
\end{equation}
The resulting kernel has the characteristic warped-primary 
form on the chosen CSS-compatible background. In particular, 
the effect of $B(x)$ is entirely contained in the phase
associated with the right-coordinate shift, in agreement 
with its interpretation as a flat, charge-dependent 
connection in the scalar equation.

For nonzero $b$, write $b=\beta^2$. A convenient solution 
of the right Schwarzian equation is
$g(v)=e^{2\beta v}$. The right conformal factor then 
takes the form
\begin{equation}
 \frac{
 [g'(v_1)g'(v_2)]^h}
 {[g(v_1)-g(v_2)]^{2h}}
 =
 \left[
 \frac{\beta}{\sinh(\beta w)}
 \right]^\Delta.
 \label{eq:boundary-css-nonzero-b-factor}
\end{equation}
Thus the constant subleading metric datum $b$ replaces 
the planar right-coordinate power law by a hyperbolic 
one, while leaving the left conformal structure unchanged.

The corresponding charge-space coefficient can again 
be evaluated exactly. For real $\beta>0$ and the 
specified $w+i0$ ordering, the positive and negative 
half-lines give two Euler beta integrals. Their sum 
yields
\begin{equation}
 \begin{aligned}
 \mathcal F_{\Delta,b}(Q)
 =(2\beta)^{\Delta-1}\bigg[
 &B\left(
 \frac{\Delta}{2}+\frac{iQ}{2\beta},
 1-\Delta
 \right)\\
 &+e^{-i\pi\Delta}
 B\left(
 \frac{\Delta}{2}-\frac{iQ}{2\beta},
 1-\Delta
 \right)
 \bigg],
 \end{aligned}
 \label{eq:boundary-css-nonzero-b-transform}
\end{equation}
where $B(r,s)=\Gamma(r)\Gamma(s)/\Gamma(r+s)$ is 
Euler's beta function. The relative phase between 
the two contributions is determined by the ordering 
prescription on the negative half-line. The derivation, 
the initial convergence domain, and the equivalent 
Gamma-function representation are given in 
Appendix~\ref{app:css-renormalization}.

In the limit $\beta\to0$, the hyperbolic right-coordinate 
kernel approaches its planar counterpart, and 
\eqref{eq:boundary-css-nonzero-b-transform} reduces 
to \eqref{eq:boundary-css-plane-transform} in the 
corresponding distributional sense. The parameter $b$ 
therefore modifies the charge-dependent normalization 
of the boundary response without changing the relation 
between the hyperbolic spectral parameter $\nu$ and 
the chiral conformal weight $h$.

The resulting CSS-compatible two-point functions 
provide a geometric generalization of the fixed-charge 
cylinder construction. The chiral conformal factor 
is determined by $f(x)$, the right-coordinate shift 
produces the phase associated with $B(x)$, and the 
constant metric datum $b$ determines the charge-space 
coefficient.

As established in 
Section~\ref{subsec:boundary-comparison}, the two 
prescriptions coincide at the level of the unprojected 
scalar boundary-value problem on their common 
hyperbolic cylinder representative. Matching their 
reduced charge-space kernels additionally requires 
a consistent identification of the integration 
contours, branch prescriptions, reduced measures, 
and source normalizations. In particular, the 
real-$w$ Fourier transform used above is not 
automatically identical to the reduced cylinder 
charge projection.

The common feature of both constructions is the 
emergence of the global warped-primary two-point 
structure directly from the scalar boundary-value 
problem. The bulk calculation determines the 
nonlocal response beyond the coordinate dependence 
fixed by symmetry, providing explicit spectral 
normalizations and a natural starting point for 
the reconstruction of warped conformal-primary 
wavefunctions. The realization established here 
concerns global warped covariance of probe-scalar 
responses; a local Virasoro--$U(1)$ current algebra 
and its central extensions would require an 
independent gravitational analysis.

\section{Warped conformal-primary wavefunctions}
\label{sec:wcpw-main}

Having established the boundary reconstruction and the 
corresponding two-point responses, we now turn to the 
construction of massive warped conformal-primary wavefunctions 
(WCPWs). These wavefunctions provide a realization of the 
mixed coordinate--charge representation at the level of 
four-dimensional scalar solutions.

We develop two complementary constructions. The first 
proceeds directly from the fixed-charge boundary-value problem 
on the hyperbolic cylinder, while the second implements a 
one-sided Cartan transform of ordinary massive celestial 
wavefunctions. The agreement between these constructions 
on their common analytic domain makes the representation-
theoretic origin of the warped description explicit.

The resulting analytic generating kernels intertwine the 
complexified global warped algebra. To establish their 
connection with physical asymptotic states, we subsequently 
extract the regular principal-series coefficients and normalize 
them with respect to the four-dimensional Klein--Gordon product.

\subsection{Defining properties of warped conformal-primary
wavefunctions}
\label{subsec:wcpw-definition}

The defining feature of a warped conformal-primary wavefunction 
is that it combines a chiral conformal representation with 
a definite right-Cartan charge. In contrast to ordinary 
celestial wavefunctions, which retain both celestial insertion 
coordinates, the warped wavefunctions retain a single chiral 
coordinate and replace the dependence on the opposite 
coordinate by its spectral label.

Let $X=(T,\rho,u,v)$ denote a bulk point in the future 
timelike cone, and let $u_0$ specify an insertion on the 
chiral celestial cylinder. We denote the corresponding 
massive warped conformal-primary wavefunction by
$\mathcal W^\eta_{h,q}(X;u_0)$, where $h$ is the chiral 
conformal weight, $q$ is the right-Cartan charge, and 
$\eta=\pm1$ labels the Minkowski-frequency branch.

The relation between the conformal weight and the spectral 
parameter of the hyperbolic Laplacian follows from the 
separation of variables introduced in 
Section~\ref{subsec:boundary-common},
\begin{equation}
 \nu=2h-1,
 \qquad
 \Box_{H^3}\varphi_\nu=(\nu^2-1)\varphi_\nu.
 \label{eq:wcpw-spectral-weight}
\end{equation}
The representation labels $h$ and $q$ characterize the 
hyperbolic harmonic dependence of the wavefunction and 
are independent of the physical particle mass $M>0$.

We characterize the warped conformal-primary wavefunctions 
by three requirements: the four-dimensional Klein--Gordon 
equation, a definite right-Cartan charge, and covariance 
under the global left conformal algebra. These requirements 
take the differential form
\begin{align}
 (\Box_4-M^2)\mathcal W^\eta_{h,q}&=0,
 \label{eq:wcpw-kg}\\
 P_0\mathcal W^\eta_{h,q}
 &=q\,\mathcal W^\eta_{h,q},
 \qquad P_0=i\partial_v,
 \label{eq:wcpw-charge}\\
 \left(L_n+\ell_n^{(h)}(u_0)\right)
 \mathcal W^\eta_{h,q}&=0,
 \qquad n=-1,0,1,
 \label{eq:wcpw-intertwining}
\end{align}
where the operators acting on the boundary insertion are
\begin{equation}
 \ell_n^{(h)}(u_0)
 =e^{inu_0}
 \left(i\partial_{u_0}-nh\right).
 \label{eq:wcpw-insertion-generators}
\end{equation}
For the separated generating kernel, these equations are 
understood on its initial analytic convergence domain and 
on consistently continued patches away from singular 
divisors. In particular, the local Klein--Gordon equation 
does not by itself establish a globally homogeneous 
distributional continuation of the kernel.

The charge condition \eqref{eq:wcpw-charge} determines 
the dependence on the right cylinder coordinate explicitly,
\begin{equation}
 \mathcal W^\eta_{h,q}(T,\rho,u,v;u_0)
 =e^{-iqv}F^\eta_{h,q}(T,\rho,u;u_0).
 \label{eq:wcpw-charge-dependence}
\end{equation}
The nontrivial coordinate dependence is therefore carried 
by the remaining function $F^\eta_{h,q}$. Since the 
construction is formulated in complexified cylinder 
coordinates, the charge $q$ may initially take complex 
values. Its restriction to the physical Cartan spectrum 
will be specified when constructing the normalized 
one-particle basis.

The remaining conditions implement the global conformal 
symmetry of the left sector. The corresponding complexified 
Killing generators of the hyperbolic geometry 
\eqref{eq:warped-cyl-geometry} are
\begin{align}
 L_0&=i\partial_u,
 \nonumber\\
 L_n&=e^{inu}
 \left[
 i\coth(2\rho)\partial_u
 -i\operatorname{csch}(2\rho)\partial_v
 +\frac n2\partial_\rho
 \right],
 \qquad n=\pm1.
 \label{eq:wcpw-bulk-generators}
\end{align}
These generators act within the hyperbolic leaves, leaving 
the Milne time $T$ unchanged, and commute with the 
right-Cartan generator $P_0$. Together, they realize the 
complexified global warped algebra
$\mathfrak{sl}(2,\mathbb C)_L\oplus\mathbb C P_0$ 
on bulk scalar functions.

The action on the boundary insertion is determined by 
the transformation law of a chiral primary introduced 
in Section~\ref{subsec:warped-symmetry}. Under a 
reparametrization $u_0'=f(u_0)$, a primary of conformal 
weight $h$ transforms as
\begin{equation}
 \mathcal O_h'(f(u_0))
 =[f'(u_0)]^{-h}\mathcal O_h(u_0).
 \label{eq:wcpw-primary-law}
\end{equation}
For an infinitesimal transformation 
$f(u_0)=u_0+\epsilon(u_0)$, the corresponding variation is
\begin{equation}
 \delta_\epsilon\mathcal O_h
 =-\left(\epsilon\partial_{u_0}
 +h\epsilon'\right)\mathcal O_h.
 \label{eq:wcpw-infinitesimal-primary}
\end{equation}
Choosing the global conformal vector fields 
$\epsilon_n=i e^{inu_0}$, with $n=-1,0,1$, gives 
$\delta_{\epsilon_n}=-\ell_n^{(h)}$ and reproduces 
the insertion generators 
\eqref{eq:wcpw-insertion-generators}.

The condition \eqref{eq:wcpw-intertwining} thus expresses 
the compatibility between the action of the global 
conformal generators on the bulk point and their action 
on the boundary insertion. In representation-theoretic 
terms, the warped conformal-primary wavefunction acts 
as an intertwining kernel between the bulk scalar 
representation and the chiral boundary primary 
representation. It is the combined action of the two 
representations that vanishes, rather than either 
action separately.

The simplest consequence of this intertwining relation 
follows from the zero-mode condition,
\begin{equation}
 (\partial_u+\partial_{u_0})
 \mathcal W^\eta_{h,q}=0.
 \label{eq:wcpw-zero-mode}
\end{equation}
It implies that the dependence on the bulk chiral 
coordinate and the boundary insertion enters only 
through the difference $u-u_0$. The remaining 
$n=\pm1$ conditions relate this chiral dependence 
to the radial profile, thereby implementing the 
full global left conformal covariance.

These defining conditions identify the representation 
structure of the warped conformal-primary wavefunctions. 
Their explicit realization requires a choice of radial 
boundary data, an interior regularity prescription, and 
a definite Minkowski-frequency branch. In the following 
subsection, we obtain the corresponding generating kernel 
directly from the fixed-charge Dirichlet problem developed 
in Section~\ref{sec:boundary-conditions}.

\subsection{Reconstruction from fixed-charge boundary data}
\label{subsec:wcpw-reconstruction}

We work on the undeformed Minkowski background
in the hyperbolic cylinder coordinates
introduced in Section~2. The scalar source
restriction is
\begin{equation}
 (P_0-q)J_\nu=0,
 \qquad
 J_\nu(u,v)=e^{-iqv}j_\nu(u),
 \label{eq:wcpw-source-condition}
\end{equation}
where the quasiperiodic function $j_\nu$
satisfies
\begin{equation}
 j_\nu(u+2\pi)=e^{-2\pi iq}j_\nu(u).
 \label{eq:wcpw-source-periodicity}
\end{equation}
As shown in Section~3, it admits an expansion
in harmonics
$e^{-i(q-m)u}$ with $m\in\mathbb Z$.

The regular hyperbolic solution associated
with each harmonic was obtained in
\eqref{eq:boundary-regular-radial}.
Let
$R^{\mathrm{reg}}_{\nu;\omega,m}(\rho)$
denote its analytic continuation from
$ik$ to the parameter
\begin{equation}
 \omega=2q-m.
 \label{eq:wcpw-radial-frequency}
\end{equation}
Its boundary source coefficient is
$S_{\nu;\omega,m}$, given by
\eqref{eq:boundary-source-response-coefficients}
after the same continuation. We introduce
the unit-source regular radial function
\begin{equation}
 \mathcal R_{h,q;m}(\rho)
 =
 \left.
 \frac{
 R^{\mathrm{reg}}_{\nu;\omega,m}(\rho)}
 {S_{\nu;\omega,m}}
 \right|_{\nu=2h-1,\ \omega=2q-m}.
 \label{eq:wcpw-unit-source-radial}
\end{equation}
For generic parameters it has the asymptotic
expansion
\begin{equation}
 \begin{aligned}
 \mathcal R_{h,q;m}(\rho)
 ={}&
 \varepsilon^{2-2h}
 \left(1+O(\varepsilon^2)\right)+
 \mathcal F_{h,q;m}
 \varepsilon^{2h}
 \left(1+O(\varepsilon^2)\right),
 \end{aligned}
 \label{eq:wcpw-radial-asymptotics}
\end{equation}
where $\mathcal F_{h,q;m}$ is the exact
Dirichlet-to-response multiplier derived
in \eqref{eq:boundary-chiral-multiplier}.

The normalization
\eqref{eq:wcpw-unit-source-radial}
is useful because it separates the prescribed
boundary source from the response determined
by regularity. At generic parameters, the
space of axis-regular radial solutions is
one-dimensional for each harmonic.
Consequently, a source-normalized axis-regular solution is
unique for each generic harmonic. This statement does not imply
uniqueness for an unrestricted cylinder source without conditions
at $\tau\to\pm\infty$, nor does it hold at a source zero.
Exceptional spectral parameters and resonant logarithmic
branches require separate prescriptions as explained in
Section~\ref{subsec:boundary-scalar-prescription}.

The remaining freedom is the temporal
dependence. The separated Klein--Gordon
equation derived in
\eqref{eq:boundary-temporal-equation}
has two independent Bessel solutions.
We select the Minkowski-frequency branch
\begin{equation}
 \mathcal T_\nu^\eta(T)
 =4\pi\frac{K_\nu(a_\eta)}{a_\eta},
 \qquad
 a_\eta=0^++i\eta MT,
 \qquad
 \eta=\pm1.
 \label{eq:wcpw-temporal-factor}
\end{equation}
The indicated boundary value of the
modified Bessel function specifies the
analytic branch. At large positive $T$,
\begin{equation}
 \mathcal T_\nu^\eta(T)
 \propto T^{-3/2}e^{-i\eta MT}.
 \label{eq:wcpw-temporal-asymptotics}
\end{equation}
With our conventions, $\eta=+1$
corresponds to positive Minkowski frequency.
The overall normalization is chosen to
agree with the massive conformal-primary
integral introduced below.

To obtain a wavefunction with a definite
boundary insertion, we specialize the
source to a twisted delta distribution
at $u_0$. Define
\begin{equation}
 \delta_q(x)
 =\frac1{2\pi}
 \sum_{m\in\mathbb Z}
 e^{-i(q-m)x}.
 \label{eq:wcpw-twisted-delta}
\end{equation}
This distribution reproduces quasiperiodic
sections with the boundary condition
\eqref{eq:wcpw-source-periodicity}.
We prescribe
\begin{equation}
 \left[\mathcal W^\eta_{h,q}
 \right]_{\varepsilon^{2-2h}}
 =
 \mathcal T_{2h-1}^\eta(T)
 e^{-iqv}\delta_q(u-u_0).
 \label{eq:wcpw-delta-source}
\end{equation}
Here the brackets denote extraction of the
source coefficient in the asymptotic
polarization of Section~3. The descendants
of this coefficient are fixed by the radial
equation and treated in the same subtraction
convention. The modewise axis-regular solution with this boundary source is
\begin{equation}
 \begin{aligned}
 \mathcal W^\eta_{h,q}(X;u_0)
 ={}&
 \frac{
 \mathcal T_{2h-1}^\eta(T)e^{-iqv}}
 {2\pi}
 \sum_{m\in\mathbb Z}
 e^{-i(q-m)(u-u_0)}
 \mathcal R_{h,q;m}(\rho).
 \end{aligned}
 \label{eq:wcpw-fourier-series}
\end{equation}
Each Fourier coefficient is determined by the field equation,
source normalization, axis regularity, and frequency prescription.
The sum is initially defined only where its Fourier expansion
converges; global smoothness of its continuation does not follow.
The Fourier series can be summed explicitly.
Introduce
\begin{equation}
 x=u-u_0,
 \qquad r=\tanh\rho.
 \label{eq:wcpw-x-r}
\end{equation}
The result is
\begin{align}
 \mathcal W^\eta_{h,q}(X;u_0)
 ={}&
 \mathcal T_{2h-1}^\eta(T)
 \frac{\Gamma(h-q)\Gamma(h+q)}
 {2\pi\Gamma(2h-1)}
 e^{-iq(v+x)}
 (\operatorname{sech}\rho)^{2h}
 \nonumber\\
 &\times
 (1-re^{ix})^{-(h-q)}
 (1-re^{-ix})^{-(h+q)}.
 \label{eq:wcpw-closed-form}
\end{align}
This is the massive warped
conformal-primary reconstruction kernel. The resummation follows by expanding the
two factors
\begin{equation}
 (1-re^{ix})^{-(h-q)}
 (1-re^{-ix})^{-(h+q)}
 \label{eq:wcpw-binomial-product}
\end{equation}
and comparing their Fourier coefficients
with the hypergeometric radial functions.
The Gamma-function prefactor in
\eqref{eq:wcpw-closed-form} ensures that
every Fourier coefficient has unit
source normalization. The detailed
resummation is given in the appendices.

The binomial expansions converge initially
when
\begin{equation}
 |re^{ix}|<1,
 \qquad
 |re^{-ix}|<1.
 \label{eq:wcpw-convergence-domain}
\end{equation}
For real auxiliary $x$, these conditions
hold at every finite $\rho$.
On the physical Euclidean section, they
define a strip
$|\tau-\tau_0|<-\log r$.
Outside this domain, the closed formula defines branchwise
analytic continuations, not a canonical smooth function on
the entire real leaf. For example, at $u_0=0$, $\phi=0$,
$\tau=\log2$, and $r=1/2$, the factor
$1-re^{i(u-u_0)}$ vanishes; for generic $h-q$ the
continuation is singular there. The modewise-regular
Fourier coefficients are not made singular by this fact.
A continuation crossing such divisors needs a stated path,
branch, and possibly contour or residue prescription.
The closed formula is generically multivalued and need not
solve the homogeneous Klein--Gordon equation as a global
distribution on the real leaf.

The closed expression
\eqref{eq:wcpw-closed-form} has been
obtained directly from the scalar
boundary-value problem. We next show
that it satisfies the global warped
primary conditions introduced above.

\subsection{Global warped-primary covariance}
\label{subsec:wcpw-covariance}

The bulk equation and fixed-charge
condition follow immediately from the
construction. Each summand in
\eqref{eq:wcpw-fourier-series} solves
the hyperbolic eigenvalue equation
with eigenvalue $\nu^2-1$, while
$\mathcal T_\nu^\eta$ solves the
corresponding temporal equation.
Consequently,
\begin{equation}
 (\Box_4-M^2)
 \mathcal W^\eta_{h,q}=0.
 \label{eq:wcpw-kg-verified}
\end{equation}
Likewise, the factor $e^{-iqv}$ gives
\begin{equation}
 P_0\mathcal W^\eta_{h,q}
 =q\mathcal W^\eta_{h,q}.
 \label{eq:wcpw-charge-verified}
\end{equation}
These relations hold term by term in the initial convergence domain and as local differential identities on analytic patches avoiding the singular divisors. They do not by themselves extend as a global homogeneous distributional Klein--Gordon equation across those divisors. It remains to verify the primary
intertwining equations
\eqref{eq:wcpw-intertwining}.
Rather than differentiating the closed
expression directly, we use the
boundary-value problem that defines
the kernel. The leading action of the bulk generator
$L_n$ on the source branch
$\varepsilon^{2-2h}$ induces the
boundary operator
\begin{equation}
 \ell_n^{(1-h)}(u)
 =e^{inu}\left(
 i\partial_u-n(1-h)
 \right).
 \label{eq:wcpw-source-generator}
\end{equation}
Thus the source coefficient transforms
with left weight $1-h$.
The twisted delta distribution satisfies
the dual intertwining identity
\begin{equation}
 \ell_n^{(1-h)}(u)
 \delta_q(u-u_0)
 =
 -\ell_n^{(h)}(u_0)
 \delta_q(u-u_0),
 \qquad n=-1,0,1.
 \label{eq:wcpw-delta-intertwining}
\end{equation}
This follows from its Fourier series or
from its pairing with a quasiperiodic
test section.

Consider now
\begin{equation}
 \left(
 L_n+\ell_n^{(h)}(u_0)
 \right)\mathcal W^\eta_{h,q}.
 \label{eq:wcpw-combined-action}
\end{equation}
The bulk generators commute with the
Klein--Gordon operator and with $P_0$.
They also preserve regularity at the
hyperbolic axis. By
\eqref{eq:wcpw-delta-intertwining},
the combined action has vanishing
boundary source. It is therefore
a regular solution of the homogeneous
boundary-value problem with zero
source.

At generic spectral parameters, modewise uniqueness in the initial analytic class implies that each coefficient of this solution vanishes. No global uniqueness of the continued closed kernel is used. Hence
\begin{equation}
 \left(
 L_n+\ell_n^{(h)}(u_0)
 \right)\mathcal W^\eta_{h,q}=0,
 \qquad n=-1,0,1.
 \label{eq:wcpw-primary-verified}
\end{equation}
Analytic continuation extends this local identity to other nonsingular analytic patches with consistently chosen branches. The temporal factor does not
affect the argument because $L_nT=0$.

The insertion weight $h$ has therefore
followed from the boundary-value problem:
it is dual to the source weight $1-h$
under the one-dimensional source pairing.
This also explains why the same weight
appears in the renormalized two-point
response of Section~3.

On a common analytic patch, or with consistently transported branches, the finite form of the covariance condition is
\begin{equation}
 \mathcal W^\eta_{h,q}
 (gX;f(u_0))
 =
 [f'(u_0)]^{-h}
 \mathcal W^\eta_{h,q}(X;u_0),
 \label{eq:wcpw-finite-primary}
\end{equation}
where $g$ is the corresponding global
bulk transformation and $f$ its
induced action on the insertion
coordinate.

The charge assigned to the insertion
is determined by the same
intertwining structure. Restoring
a second insertion coordinate $v_0$
through
\begin{equation}
 e^{iqv_0}\mathcal W^\eta_{h,q}(X;u_0),
 \label{eq:wcpw-restored-coordinate}
\end{equation}
we obtain
\begin{equation}
 \left(P_0+i\partial_{v_0}\right)
 \left[
 e^{iqv_0}
 \mathcal W^\eta_{h,q}(X;u_0)
 \right]=0.
 \label{eq:wcpw-charge-pairing}
\end{equation}
The bulk wavefunction thus carries
charge $q$, while the corresponding
boundary insertion carries the dual
charge $-q$.

An independent verification of
\eqref{eq:wcpw-primary-verified}
can be obtained directly from
\eqref{eq:wcpw-closed-form}.
It reduces to identities between
the logarithmic derivatives of the
two factors in
\eqref{eq:wcpw-binomial-product}.
We leave this calculation to the
appendices.

\subsection{Physical spectrum, normalization, and completeness}
\label{subsec:wcpw-physical-spectrum}

The closed WCPW is a local analytic generating function, not a globally regular one-particle wavefunction on the real hyperbolic leaf. To use it as a basis for
scattering, we must identify its
physical spectral coefficients and
normalize them with respect to the
four-dimensional Klein--Gordon product. The underlying spectral
resolution is that of scalar harmonic analysis on the hyperbolic
symmetric space \cite{Helgason2000,Ruhl1970,KarateevEtAl2019}.

For a fixed charge $q$, define the
angular Fourier coefficient
\begin{equation}
 E^\eta_{h,q;m}(X)
 =
 \int_0^{2\pi}du_0\,
 e^{-i(q-m)u_0}
 \mathcal W^\eta_{h,q}(X;u_0).
 \label{eq:wcpw-extracted-definition}
\end{equation}
Using \eqref{eq:wcpw-fourier-series}
gives
\begin{equation}
 E^\eta_{h,q;m}(X)
 =
 \mathcal T^\eta_{2h-1}(T)
 e^{-iqv-i(q-m)u}
 \mathcal R_{h,q;m}(\rho).
 \label{eq:wcpw-extracted-mode}
\end{equation}
This coefficient is still defined
by analytic continuation in $h$
and $q$. The physical spectral
labels are
\begin{equation}
 h=\frac{1+ip}{2},
 \qquad
 q=\frac{m+ik}{2},
 \qquad
 p>0,\quad k\in\mathbb R,\quad
 m\in\mathbb Z.
 \label{eq:wcpw-physical-labels}
\end{equation}
For these values,
\begin{equation}
 2q-m=ik,
 \qquad
 e^{-iqv-i(q-m)u}
 =e^{-ik\tau+im\phi}.
 \label{eq:wcpw-physical-cylinder-mode}
\end{equation}
Thus the extracted functions have
precisely the dependence on the
real cylinder coordinates used in
the original separation of the
Klein--Gordon equation.

The extraction is performed on the initial analytic germ,
where the Fourier series converges, before continuing the
extracted mode to physical labels. Continuing the closed
sum first and extracting on a fixed real contour can cross
its singular divisors and need not give the same answer.
No coefficient-extraction operation is interchanged with an
unrestricted global bulk or mass-shell integral here. A fixed arbitrary
complex-$q$ sector is not itself
the complete physical spectrum.
Completeness requires varying
$(p,k,m)$ over the ranges in
\eqref{eq:wcpw-physical-labels}.

We establish completeness by relating
the extracted functions to the
ordinary massive conformal-primary
basis. Let $\widehat p$ be a future
unit timelike vector on the mass
hyperboloid $H_3$, and let
$Q(n)=(1,n)$, where $n\in S^2$.
Define
\begin{equation}
 P_\Delta(\widehat p;n)
 =(-\widehat p\cdot Q(n))^{-\Delta},
 \qquad
 d\mu(\widehat p)
 =\frac{d^3\widehat p}{\widehat p^0}.
 \label{eq:wcpw-poisson-kernel}
\end{equation}
The ordinary massive conformal-primary
wavefunction is
\begin{equation}
 \Phi_\Delta^\eta(X;n)
 =
 \int_{H_3}d\mu(\widehat p)\,
 P_\Delta(\widehat p;n)
 e^{i\eta M\widehat p\cdot X}.
 \label{eq:wcpw-ordinary-cpw}
\end{equation}
Inside the future timelike cone,
it factorizes as
\begin{equation}
 \Phi_{1+\nu}^\eta(TY;n)
 =
 \mathcal T_\nu^\eta(T)
 P_{1+\nu}(Y;n).
 \label{eq:wcpw-cpw-factorization}
\end{equation}
This identity also fixes the
normalization of the temporal
function in
\eqref{eq:wcpw-temporal-factor}.

On the principal series
$\Delta=1+ip$, the hyperbolic
harmonic transform has the resolution
of the identity
\begin{equation}
 \begin{aligned}
 \delta_H(Y,Y')
 ={}&
 \int_0^\infty
 \frac{p^2\,dp}{(2\pi)^3}
 \int_{S^2}d\Omega_n
 P_{1+ip}(Y;n)
 P_{1-ip}(Y';n).
 \end{aligned}
 \label{eq:wcpw-hyperbolic-resolution}
\end{equation}
Together with the plane-wave
representation, this establishes
completeness of the ordinary massive
conformal-primary basis
\cite{PasterskiShao2017}. Using the global Klein--Gordon
product, the normalized spherical
conformal-primary modes are
\begin{equation}
 \Psi^\eta_{p,S}(X;n)
 =
 n_p\Phi^\eta_{1+ip}(X;n),
 \qquad
 n_p=\frac{Mp}{\sqrt2(2\pi)^3}.
 \label{eq:wcpw-spherical-normalization}
\end{equation}
The sign of their norm is
determined by the frequency
label $\eta$. The normalization
follows from the plane-wave
Klein--Gordon product and
the hyperbolic orthogonality
relation; its derivation is
given in the appendices.

We next express this basis in
the cylinder conformal frame.
The sphere-to-cylinder map is
\begin{equation}
 \cos\theta_0=\tanh\tau_0,
 \qquad
 \Omega_0=\operatorname{sech}\tau_0,
 \qquad
 d\Omega_0=\Omega_0^2
 d\tau_0\,d\phi_0.
 \label{eq:wcpw-sphere-cylinder-map}
\end{equation}
The dressed wavefunction is
\begin{equation}
 \Psi^\eta_{p,C}
 (X;\tau_0,\phi_0)
 =
 \Omega_0^{1+ip}
 \Psi^\eta_{p,S}(X;n_0).
 \label{eq:wcpw-cylinder-dressing}
\end{equation}
Because
$|\Omega_0^{1+ip}|^2=\Omega_0^2$,
the dressing compensates the
change of boundary measure
and preserves the
principal-series norm.

Applying the unitary cylinder
Fourier transform gives
\begin{equation}
 \begin{aligned}
 \mathcal B^\eta_{p,k,m}(X)
 ={}&
 \frac1{2\pi}
 \int_{\mathbb R}d\tau_0
 \int_0^{2\pi}d\phi_0
 e^{-ik\tau_0+im\phi_0}
 \Psi^\eta_{p,C}
 (X;\tau_0,\phi_0).
 \end{aligned}
 \label{eq:wcpw-normalized-modes}
\end{equation}
These modes obey
\begin{equation}
 \begin{aligned}
 \left(
 \mathcal B^\eta_{p,k,m},
 \mathcal B^{\eta'}_{p',k',m'}
 \right)_{\mathrm{KG}}
 ={}&
 \eta\,\delta_{\eta\eta'}
 \delta(p-p')\delta(k-k')\delta_{mm'}.
 \end{aligned}
 \label{eq:wcpw-kg-normalization}
\end{equation}
Their completeness follows from
the completeness of the spherical
conformal-primary basis and the
invertibility of the cylinder
Weyl map and Fourier transform.

It remains to relate these
normalized modes to the
source-normalized coefficients
\eqref{eq:wcpw-extracted-mode}.
The Poisson kernel has the
spherical boundary source
coefficient
\begin{equation}
 \left[
 P_\Delta(Y;n_0)
 \right]_{\varepsilon_S^{2-\Delta}}
 =
 d_\Delta\delta_{S^2}(n,n_0),
 \qquad
 d_\Delta=\frac{2^\Delta\pi}{\Delta-1},
 \label{eq:wcpw-poisson-source}
\end{equation}
where $\varepsilon_S$ is the
spherical defining function.
The relation between the
spherical and cylinder
defining functions, together
with the Weyl dressing in
\eqref{eq:wcpw-cylinder-dressing},
converts this into a cylinder
delta source with the same
coefficient $d_\Delta$.

The Fourier-transformed ordinary
conformal-primary mode and the
extracted WCPW therefore have
the same boundary source, axis
regularity, and temporal branch,
up to their overall normalization.
By uniqueness of the regular
radial problem,
\begin{equation}
 \left.
 \mathcal B^\eta_{p,k,m}
 \right|_{\mathrm{cone}}
 =
 \left.
 c_p E^\eta_{h,q;m}
 \right|_{
 h=(1+ip)/2,\,
 q=(m+ik)/2},
 \label{eq:wcpw-physical-identification}
\end{equation}
where
\begin{equation}
 c_p=\frac{n_pd_{1+ip}}{2\pi}
 =\frac{M2^{ip}}
 {i\sqrt2(2\pi)^3}.
 \label{eq:wcpw-physical-factor}
\end{equation}
Beyond the future cone,
\eqref{eq:wcpw-physical-identification}
specifies the continuation of
the extracted mode through
the global conformal-primary
integral.

\subsection{Momentum-space realization of the physical basis}
\label{subsec:wcpw-momentum-basis}

The preceding construction provides
a normalized basis of on-shell
solutions. We now make its relation
to momentum eigenstates explicit.
This is useful for interpreting
warped spectral coefficients as
physical asymptotic data and
for relating warped scattering
amplitudes to ordinary
momentum-space amplitudes.

Let $P^\mu$ be a future-directed
on-shell momentum, $P^2=-M^2$,
and introduce
\begin{equation}
 d\Pi_P
 =\frac{d^3P}{(2\pi)^3\,2E_{\mathbf P}},
 \qquad
 e_P(X)=e^{iP\cdot X},
 \qquad
 E_{\mathbf P}=\sqrt{\mathbf P^2+M^2}.
 \label{eq:wcpw-momentum-measure}
\end{equation}
The positive-frequency plane waves
satisfy
\begin{equation}
 (e_P,e_{P'})_{\mathrm{KG}}
 =(2\pi)^3\,2E_{\mathbf P}
 \delta^{(3)}(\mathbf P-\mathbf P').
 \label{eq:wcpw-plane-wave-norm}
\end{equation}
We denote the physical warped labels
collectively by
$\alpha=(p,k,m)$ and write
\begin{equation}
 \int d\alpha
 =
 \sum_{m\in\mathbb Z}
 \int_0^\infty dp
 \int_{\mathbb R}dk.
 \label{eq:wcpw-spectral-measure}
\end{equation}
The overlap of a momentum eigenstate
with a normalized warped mode defines
the transformation kernel
\begin{equation}
 U_\alpha(P)
 =(e_P,\mathcal B^+_\alpha)_{\mathrm{KG}}.
 \label{eq:wcpw-momentum-overlap}
\end{equation}
Consequently,
\begin{equation}
 \mathcal B^+_\alpha(X)
 =
 \int d\Pi_P\,U_\alpha(P)e_P(X).
 \label{eq:wcpw-momentum-expansion}
\end{equation}
Using the ordinary conformal-primary
representation, the kernel is
\begin{equation}
 \begin{aligned}
 U_{p,k,m}(P)
 ={}&
 \frac{\sqrt2\,p}{2\pi M}
 \int_{\mathbb R}d\tau_0
 \int_0^{2\pi}d\phi_0\,
 e^{-ik\tau_0+im\phi_0}
 (\operatorname{sech}\tau_0)^{1+ip}\left[-\frac{P}{M}\cdot Q(n_0)\right]^{-1-ip},
 \end{aligned}
 \label{eq:wcpw-momentum-kernel}
\end{equation}
where $n_0$ is parametrized by
$(\tau_0,\phi_0)$ as in
\eqref{eq:wcpw-sphere-cylinder-map}.
This is the usual massive
celestial harmonic kernel,
expressed in the cylinder
Fourier basis.

The Klein--Gordon normalization
\eqref{eq:wcpw-kg-normalization}
gives
\begin{equation}
 \int d\Pi_P\,
 U_\alpha(P)^*U_\beta(P)
 =
 \delta(p-p')\delta(k-k')\delta_{mm'}.
 \label{eq:wcpw-momentum-orthogonality}
\end{equation}
Completeness gives the inverse identity
\begin{equation}
 \int d\alpha\,
 U_\alpha(P)U_\alpha(P')^*
 =
 (2\pi)^3\,2E_{\mathbf P}
 \delta^{(3)}(\mathbf P-\mathbf P').
 \label{eq:wcpw-momentum-completeness}
\end{equation}
These relations are understood on
the space of positive-frequency
wave packets.

A positive-frequency solution may
therefore be expanded equivalently
as
\begin{equation}
 \Phi_+(X)
 =
 \int d\Pi_P\,a(P)e_P(X)
 =
 \int d\alpha\,
 a_\alpha\mathcal B^+_\alpha(X).
 \label{eq:wcpw-two-expansions}
\end{equation}
The coefficient functions are
related by
\begin{equation}
 \begin{aligned}
 a_\alpha
 &=\int d\Pi_P\,
 U_\alpha(P)^*a(P),\qquad 
 a(P)
 =\int d\alpha\,
 U_\alpha(P)a_\alpha.
 \end{aligned}
 \label{eq:wcpw-inverse-basis-transform}
\end{equation}
In particular,
\begin{equation}
 \int d\Pi_P\,|a(P)|^2
 =
 \int d\alpha\,|a_\alpha|^2.
 \label{eq:wcpw-basis-isometry}
\end{equation}
The physical Cartan modes thus furnish an invertible, norm-preserving representation of the massive one-particle Hilbert space. Their individual eigenfunctions are generalized, delta-normalized modes.

\subsection{The right-Cartan transform of ordinary
celestial wavefunctions}
\label{subsec:wcpw-cartan-transform}

The same analytic germ can be obtained by a one-sided transform of an ordinary massive conformal-primary wavefunction in its complexified right insertion coordinate. The relation to the
Cartan ($m$-) basis used in WZW harmonic analysis
\cite{TeschnerMini,RibaultMini} will be made explicit in
Section~\ref{sec:sigma-model-interpretation}.

Introduce independent complex
insertion coordinates
\begin{equation}
 z_0=e^{iu_0},
 \qquad
 \zeta_0=e^{iv_0}.
 \label{eq:wcpw-planar-insertion}
\end{equation}
On the physical celestial sphere
these coordinates are related
by the appropriate reality
condition. For the integral
transform below, they are
treated independently and
the result is defined by
analytic continuation. A convenient null-vector
representative is
\begin{equation}
 \mathsf Q^\mu(z,\zeta)
 =
 (1+z\zeta,\,
 z+\zeta,\,
 -i(z-\zeta),\,
 z\zeta-1),
 \qquad
 \mathsf Q^2=0.
 \label{eq:wcpw-planar-null-vector}
\end{equation}
The massive celestial
conformal-primary wavefunction
in this representative is
\begin{equation}
 \begin{aligned}
 \Phi^\eta_{\Delta,\mathrm{pl}}
 (X;z_0,\zeta_0)
 ={}&
 \int_{H_3}d\mu(\widehat p)\,
 \left[
 -\widehat p\cdot
 \mathsf Q(z_0,\zeta_0)
 \right]^{-\Delta} e^{i\eta M\widehat p\cdot X}.
 \end{aligned}
 \label{eq:wcpw-planar-cpw}
\end{equation}
We take $\Delta=2h$. The right Cartan generator acts on
this wavefunction according to
\begin{equation}
 P_0\Phi^\eta_{2h,\mathrm{pl}}
 =
 \left(
 \zeta_0\partial_{\zeta_0}+h
 \right)
 \Phi^\eta_{2h,\mathrm{pl}}.
 \label{eq:wcpw-right-cartan-action}
\end{equation}
The derivative term generates
rescalings of the right insertion
coordinate, while the additional
term is the conformal weight
of the original primary.

To diagonalize this generator,
we introduce the one-sided
Mellin transform
\begin{equation}
 \begin{aligned}
 \mathfrak M_{h,q}[F_{2h}](X;u_0)
 ={}&
 N_hz_0^h
 \int_0^\infty
 \frac{d\zeta_0}{\zeta_0}\,
 \zeta_0^{h-q}
 F_{2h}(X;z_0,\zeta_0),\quad
 N_h=\frac{2h-1}{2\pi}.
 \end{aligned}
 \label{eq:wcpw-right-cartan-transform}
\end{equation}
This is the ordinary Mellin
transform in the right insertion
coordinate, evaluated at
$s=h-q$. The shift by $h$
accounts for the primary-weight
term in
\eqref{eq:wcpw-right-cartan-action}.
The factor $z_0^h$ implements
the left cylinder convention,
and $N_h$ is chosen to match
the boundary source normalization
of \eqref{eq:wcpw-delta-source}. Integration by parts gives
\begin{equation}
 \begin{aligned}
 P_0\mathfrak M_{h,q}[F_{2h}]
 &=
 \left[-(h-q)+h\right]
 \mathfrak M_{h,q}[F_{2h}]=q\,\mathfrak M_{h,q}[F_{2h}],
 \end{aligned}
 \label{eq:wcpw-cartan-eigenvalue}
\end{equation}
provided the endpoint term vanishes.
The bulk Klein--Gordon equation
and left-primary covariance are
also preserved by the transform.

The transform is defined initially
in a convergence domain and
extended by analytic continuation.
Since $\zeta_0$ varies independently
of $z_0$, it is an analytic
intertwiner, rather than a
unitary transformation on the
real celestial sphere. The
physical unitary change of
basis is the principal-series
Fourier transform established
in the preceding subsections.

We define the one-sided right-Cartan transform as an iterated
analytic operation in its initial convergence domain, with the
right-insertion integral performed before continuation. The
following equality defines the resulting analytic germ; it does
not authorize exchange with an unrestricted real mass-shell
integral:
\begin{equation}
 \mathcal W^{\eta,\mathrm{germ}}_{h,q}(X;u_0)
 =
 \mathfrak M_{h,q}
 \left[\Phi^\eta_{2h,\mathrm{pl}}\right](X;u_0)
 \quad\text{on the common analytic domain}.
 \label{eq:wcpw-transform-definition}
\end{equation}
Inside the future cone,
the factorization
\eqref{eq:wcpw-cpw-factorization}
leaves the temporal function
$\mathcal T^\eta_{2h-1}(T)$
unchanged. For fixed $Y$, write
\begin{equation}
 -Y\cdot\mathsf Q(z_0,\zeta_0)
 =
 \mathsf A+\mathsf B\zeta_0,
 \label{eq:wcpw-linear-null-factor}
\end{equation}
where
\begin{equation}
 \begin{aligned}
 \mathsf A=-Y\cdot\mathsf Q_0,\quad
 \mathsf B=-Y\cdot\mathsf Q_1,\quad
 \mathsf Q(z_0,\zeta_0)
&=\mathsf Q_0+\zeta_0\mathsf Q_1.
 \end{aligned}
 \label{eq:wcpw-null-decomposition}
\end{equation}
The remaining integral is
\begin{equation}
 \begin{aligned}
 &\int_0^\infty d\zeta_0\,
 \zeta_0^{h-q-1}
 (\mathsf A+\mathsf B\zeta_0)^{-2h}=
 \mathsf A^{-h-q}
 \mathsf B^{-h+q}
 \frac{
 \Gamma(h-q)\Gamma(h+q)}
 {\Gamma(2h)}.
 \end{aligned}
 \label{eq:wcpw-cartan-beta-integral}
\end{equation}
The integral converges initially
for positive $\mathsf A,\mathsf B$
and $\operatorname{Re}(h\pm q)>0$.
Other values are defined by
analytic continuation with the
specified branches.

Substituting the cylinder
coordinates and using
$N_h=(2h-1)/(2\pi)$ yields
\begin{align}
 \mathfrak M_{h,q}
 \left[
 \Phi^\eta_{2h,\mathrm{pl}}
 \right]
 ={}&
 \mathcal T^\eta_{2h-1}(T)
 \frac{
 \Gamma(h-q)\Gamma(h+q)}
 {2\pi\Gamma(2h-1)}
 e^{-iq(v+x)}
 (\operatorname{sech}\rho)^{2h}
 \nonumber\\
 &\times
 (1-re^{ix})^{-(h-q)}
 (1-re^{-ix})^{-(h+q)},
 \label{eq:wcpw-transform-evaluated}
\end{align}
where $x=u-u_0$ and $r=\tanh\rho$. This is precisely the boundary-value formula \eqref{eq:wcpw-closed-form} on their common analytic domain. The equality does not determine a global continuation across singular divisors, nor identify the continued separated kernel with the ordinary real-cycle mass-shell integral.
The normalization follows
from the beta integral,
while the temporal dependence
is inherited from the ordinary
massive conformal-primary
wavefunction.

The equality is local in the sense of Section~\ref{subsec:wcpw-reconstruction}. The transform acts on a celestial insertion coordinate, not on the particle energy; it is not the physical unitary cylinder Fourier transform.

\subsection{Frequency conjugation and the scattering basis}
\label{subsec:wcpw-scattering-basis}

For scattering, outgoing modes are related to incoming modes by complex conjugation, which also involves the radial reflection coefficient.

On the physical principal
series, define
\begin{equation}
 F_\alpha=\mathcal F_{ip}(k,m),
 \qquad
 R_\alpha(\rho)
 =
 \left.
 \mathcal R_{h,q;m}(\rho)
 \right|_{
 h=(1+ip)/2,\,
 q=(m+ik)/2}.
 \label{eq:wcpw-physical-response-data}
\end{equation}
Here $\mathcal F_{ip}(k,m)$
is the Dirichlet-to-response
multiplier
\eqref{eq:boundary-response-multiplier}.
For real $p,k$ and integer $m$,
the two radial branches are
complex conjugates. Regularity
implies
\begin{equation}
 F_\alpha^*=F_\alpha^{-1},
 \qquad
 R_\alpha^*=F_\alpha^{-1}R_\alpha.
 \label{eq:wcpw-radial-conjugation}
\end{equation}
Thus the response multiplier is
a phase on the physical spectrum,
away from exceptional parameters. Introduce the involution
\begin{equation}
 \iota(p,k,m)=(p,-k,-m).
 \label{eq:wcpw-spectral-involution}
\end{equation}
Using the temporal frequency
prescription and the physical
mode normalization, we obtain
\begin{equation}
 \left(
 \mathcal B_\alpha^+
 \right)^*
 =
 c_p^*F_\alpha^{-1}
 E^-_{\iota\alpha}.
 \label{eq:wcpw-mode-conjugation}
\end{equation}
Complex conjugation therefore
exchanges the temporal frequency
branches, reverses the cylinder
Fourier labels, and introduces
the radial response phase.

This relation is important
when converting between the
source-normalized WCPW
coefficients and the
Klein--Gordon-normalized
asymptotic states. It fixes
the mass-dependent normalization
and reflection factors that
enter the scattering prescription.

\section{Warped celestial scattering}
\label{sec:warped-amplitudes}

We now use the normalized physical Cartan basis in the Arefeva--Faddeev--Slavnov (AFS)
coherent-state prescription \cite{KimKrausMontenMyers2023}. The physical scattering
functional is defined on wave packets by the unitary momentum-space transform. We separately
compare two regulated momentum-defined analytic generating expressions and derive their
homogeneous three- and four-point contact transforms. A source-space coefficient is a
derivative with respect to the regular source-normalized modes; it is distinct from an
analytic generating coefficient retaining the chiral insertion coordinates.

\subsection{Interacting scalar theory and asymptotic states}
\label{subsec:warped-amplitude-conventions}

We consider a collection of real scalar fields $\phi_s$
with physical masses $M_s>0$. Different masses are needed
for the decay processes studied below, where a heavy
parent particle produces lighter daughters.
The masses specify the physical scattering problem,
whereas the warped weights and charges label the basis
used to describe its external states.

The action is
\begin{align}
 I[\phi_s]
 ={}&\int_{\Mink}d^4X
 \left[
 -\frac12\sum_s
 \left(
 \partial_\mu\phi_s\partial^\mu\phi_s
 +M_s^2\phi_s^2
 \right)+V(\phi)
 \right],
 \nonumber\\
 V(\phi)
 ={}&\sum_{N=3}^4\frac1{N!}
 \sum_{s_1,\ldots,s_N}
 \lambda_{s_1\cdots s_N}
 \phi_{s_1}\cdots\phi_{s_N}.
 \label{eq:afs-species-action}
\end{align}
The coupling tensors are symmetric. With the path-integral
weight $e^{iI}$, the corresponding labelled vertex is
$+i\lambda_{s_1\cdots s_N}$. In particular, a heavy
field $H$ coupled to identical lighter fields $\varphi$
may have interaction terms
$\lambda_3H\varphi^2/2!$ and
$\lambda_4H\varphi^3/3!$.

We calculate coefficients with one interaction vertex.
The four-point result is therefore linear in the quartic
coupling; diagrams containing two cubic vertices are
not included. The decay amplitudes are perturbative
coefficients defined relative to free asymptotic fields.
Since a parent particle above the decay threshold
generally acquires a width at higher orders, this
calculation does not assume that it remains an exact
stable particle of the interacting theory.

We use the metric signature $(-,+,+,+)$.
For a future-directed on-shell momentum
$P^\mu=M_s\widehat p^\mu$, introduce
\begin{equation}
 \begin{gathered}
 \widehat p^2=-1,\qquad
 \widehat p^0>0,\qquad
 d\mu(\widehat p)
 =\frac{d^3\widehat p}{\widehat p^0},\\
 d\Pi_P
 =\frac{d^3P}{(2\pi)^3\,2E_{\mathbf P}}
 =\frac{M_s^2}{2(2\pi)^3}d\mu(\widehat p).
 \end{gathered}
 \label{eq:amplitude-measure-conversion}
\end{equation}
The plane wave $e^{iP\cdot X}$ has positive
Minkowski frequency. Incoming particles are
represented by positive-frequency modes, while
outgoing particles enter through their complex
conjugates.

For each species $s$, let
\begin{equation}
 B_{s\alpha}(X)
 =\mathcal B^+_{s\alpha}(X)
 \label{eq:afs-physical-basis}
\end{equation}
denote the normalized positive-frequency warped
basis constructed in
Section~\ref{subsec:wcpw-physical-spectrum}.
The collective spectral label and its measure are
\begin{equation}
 \begin{gathered}
 \alpha=(p,k,m),\qquad
 \int d\alpha
 =\sum_{m\in\mathbb Z}
 \int_0^\infty dp\int_{\mathbb R}dk,\\
 h=\frac{1+ip}{2},\qquad
 q=\frac{m+ik}{2}.
 \end{gathered}
 \label{eq:amplitude-physical-labels}
\end{equation}
Here $m$ is an angular Fourier number and should
not be confused with the particle masses denoted
by $m_a$ below.

All physical scattering functionals below are defined first on
wave packets whose momentum-space coefficients belong to
$C_c^\infty(H_3)$ for every external leg (and whose supports
avoid kinematic critical points). Their pullbacks to the
$(p,k,m)$ basis form a dense test domain by the unitary map
\eqref{eq:wcpw-inverse-basis-transform}. Generalized
spectral amplitudes are distributions on this domain, not
pointwise values of divergent plane-wave overlaps. Analytic
right-Cartan transforms use a distinct charge contour and
specified branches. Only limits proved on stated test spaces
will be removed. In particular, a delta distribution in real
analytic charges is never evaluated at complex physical charges.

\subsection{The warped AFS scattering functional}
\label{subsec:warped-afs-functional}

The AFS prescription formulates scattering as a
boundary-value problem in time. It fixes the
positive-frequency part of the field at the initial
endpoint and the negative-frequency part at the
final endpoint. In the coherent-state formulation,
these conditions follow from the temporal endpoint
wavefunctionals rather than being imposed independently
of the action \cite{ArefevaSlavnovFaddeev1974,KimKrausMontenMyers2023}.
Related boundary path-integral formulations and the extraction of the
flat-space $S$-matrix from asymptotic data are developed in
Refs.~\cite{JainEtAl2026,AmmonCaponeSieling2026}.

We first express the asymptotic data in the physical
warped basis. Let $a_{s\alpha}$ and
$\bar b_{s\alpha}$ be independent incoming and
outgoing coherent-state variables. Define
\begin{equation}
 \begin{aligned}
 f_{s,+}(X)
 &=\int d\alpha\,
 a_{s\alpha}B_{s\alpha}(X),\\
 f_{s,-}(X)
 &=\int d\alpha\,
 \bar b_{s\alpha}B_{s\alpha}(X)^*,\\
 \bar\phi_s(X)&=f_{s,+}(X)+f_{s,-}(X).
 \end{aligned}
 \label{eq:afs-free-data}
\end{equation}
The functions $f_{s,+}$ and $f_{s,-}$ are
solutions of the free Klein--Gordon equation
with positive and negative Minkowski frequency,
respectively. The field $\bar\phi_s$ will be
the free classical solution around which the
interaction expansion is organized.

For unnormalized coherent states, the free
scattering functional is
\begin{equation}
 \mathcal S_0[\bar b,a]
 =e^{\mathcal B},
 \qquad
 \mathcal B
 =\sum_s\int d\alpha\,
 \bar b_{s\alpha}a_{s\alpha}.
 \label{eq:afs-free-overlap}
\end{equation}
The quantity $\mathcal B$ is the coherent-state
overlap in the orthonormal physical basis.

To see how this normalization arises from the
temporal boundary problem, introduce
\begin{equation}
 \omega_s=\sqrt{-\boldsymbol\nabla^2+M_s^2}.
 \label{eq:afs-frequency-operator}
\end{equation}
At finite initial and final times $t_i<t_f$,
the endpoint coherent-state wavefunctionals
modify the variation of the bulk action.
Their variation gives the mixed conditions
\begin{equation}
 \begin{aligned}
 \dot\phi_{s,i}
 &=i\omega_s\phi_{s,i}
   -2i\omega_sf_{s,+,i},\\
 \dot\phi_{s,f}
 &=-i\omega_s\phi_{s,f}
   +2i\omega_sf_{s,-,f}.
 \end{aligned}
 \label{eq:afs-mixed-endpoints}
\end{equation}
Equivalently, for
\begin{equation}
 \phi_{s,\pm}
 =\frac12
 \left(
 \phi_s\pm i\omega_s^{-1}\dot\phi_s
 \right),
 \label{eq:afs-frequency-components}
\end{equation}
the conditions become
\begin{equation}
 \phi_{s,+}(t_i)=f_{s,+}(t_i),
 \qquad
 \phi_{s,-}(t_f)=f_{s,-}(t_f).
 \label{eq:afs-asymptotic-conditions}
\end{equation}
The interaction is switched off near the
finite endpoints, and the scattering limit
is taken after smearing.

The free saddle is precisely $\bar\phi_s$.
Its bulk action reduces to temporal boundary
terms. Combining them with the coherent-state
endpoint functionals gives
\begin{equation}
 iI_0[\bar\phi]
 +\sum_s(\Lambda_{i,s}+\Lambda_{f,s})
 =\mathcal B.
 \label{eq:afs-free-saddle}
\end{equation}
Here $\Lambda_{i,s}$ and $\Lambda_{f,s}$
denote the initial and final endpoint
wavefunctionals. Each endpoint contributes
one half of the corresponding Klein--Gordon
overlap. The complete endpoint action and
the explicit evaluation of the free saddle
are given in the appendices.

The interaction correction is now determined
by stationarity of the free saddle. At first
order in the couplings, the displacement of
the classical solution does not contribute:
its effect begins at second order.
Consequently,
\begin{equation}
 \log\mathcal S_{\mathrm{tree}}[\bar b,a]
 =\mathcal B
 +i\int_{\Mink}d^4X\,V(\bar\phi)
 +O(\lambda^2).
 \label{eq:afs-tree-generator}
\end{equation}
Here $O(\lambda^2)$ denotes contributions
containing at least two interaction vertices.

The connected interaction coefficients are
obtained by differentiating
$\log\mathcal S-\mathcal B$ with respect to
the coherent-state variables. For labelled
incoming and outgoing particles, the
single-vertex result is
\begin{equation}
 \begin{aligned}
 \mathcal A^{\mathrm{phys}}_{\mathrm{out};\mathrm{in}}
 ={}&i\lambda_{s_1\cdots s_N}
 \int_{\Mink}d^4X\,
 \prod_{\mathrm{in}}B_{s_i\alpha_i}(X)
 \prod_{\mathrm{out}}B_{s_j\beta_j}(X)^*
 +O(\lambda^2).
 \end{aligned}
 \label{eq:afs-physical-contact}
\end{equation}
The derivatives cancel the vertex factorials for labelled particles. Occupation-number normalization factors for coincident states and identical-particle symmetry factors in decay rates are separate from this labelled coefficient.

Recall the normalization and conjugation
relations
\begin{equation}
 \begin{gathered}
 c_{s,p}
 =\frac{M_s2^{ip}}{i\sqrt2(2\pi)^3},
 \qquad
 \iota(p,k,m)=(p,-k,-m),\qquad
 F_\alpha=\mathcal F_{ip}(k,m),
 \end{gathered}
 \label{eq:afs-mode-normalization}
\end{equation}
where $F_\alpha$ is the regular radial
response multiplier of
\eqref{eq:boundary-response-multiplier}.
The physical and source-normalized
modes satisfy
\begin{equation}
 B_{s\alpha}=c_{s,p}E^+_{s\alpha},
 \qquad
 B_{s\alpha}^*
 =c_{s,p}^*F_\alpha^{-1}
 E^-_{s,\iota\alpha}.
 \label{eq:afs-global-mode-map}
\end{equation}
In particular, complex conjugation
reverses the cylinder Fourier labels,
exchanges the Minkowski-frequency
branches, and introduces the radial
reflection phase. Reversing only the
frequency sign would not reproduce
the normalized outgoing state.

Introduce branch-resolved source
coefficients by writing
\begin{equation}
 \begin{aligned}
 \Phi_{s,j}(X)
 =\int d\alpha\,
 \bigl[
 j^+_{s\alpha}E^+_{s\alpha}(X)
 +j^-_{s\alpha}E^-_{s\alpha}(X)
 \bigr],
 \end{aligned}
 \label{eq:afs-source-field}
\end{equation}
with
\begin{equation}
 j^+_{s\alpha}=c_{s,p}a_{s\alpha},
 \qquad
 j^-_{s\alpha}
 =c_{s,p}^*F_\alpha^{-1}
 \bar b_{s,\iota\alpha}.
 \label{eq:afs-source-map}
\end{equation}
Then $\Phi_{s,j}=\bar\phi_s$, and the
scattering functional becomes
\begin{align}
 \log\mathcal S_{\mathrm{tree}}[j^-,j^+]
 ={}&
 \sum_s\gamma_s
 \int d\alpha\,
 F_\alpha
 j^-_{s,\iota\alpha}j^+_{s\alpha}+i\int_{\Mink}d^4X\,V(\Phi_j)
 +O(\lambda^2),
 \label{eq:afs-warped-generator}
\end{align}
where
\begin{equation}
 \gamma_s=|c_{s,p}|^{-2}
 =\frac{2(2\pi)^6}{M_s^2}.
 \label{eq:afs-free-source-normalization}
\end{equation}
The mixed free derivative is
$\gamma_sF_\alpha\delta_{\beta,\iota\alpha}$.
Conversion back to the physical coherent-state
variables gives $\delta_{\alpha\beta}$,
as required by the orthonormality of the
physical basis.

Let
$G^{\eta_1\cdots\eta_N}_{s_i\alpha_i}$
denote the $N$th source derivative of the
connected interaction functional at zero source.
At one interaction vertex,
\begin{equation}
 G^{\eta_1\cdots\eta_N}_{s_i\alpha_i}
 =i\lambda_{s_1\cdots s_N}
 \int_{\Mink}d^4X\,
 \prod_iE^{\eta_i}_{s_i\alpha_i}(X)
 +O(\lambda^2).
 \label{eq:afs-source-contact}
\end{equation}
This is the warped AFS source-space coefficient.

\subsection{Exact physical wave-packet generating functional}
\label{subsec:afs-rigorous-physical-functional}

The normalized physical scattering coefficients can be extracted
from a generating functional without invoking any global
continuation of the closed right-Cartan WCPW. This is also a
precise domain for the formal spacetime integrals above.
For an external leg of species $s$, define momentum coefficients
from the normalized spectral sources by
\begin{equation}
 \begin{aligned}
 f_{s,+}(P;a)&=\int d\alpha\,a_{s\alpha}U_{s\alpha}(P),\\
 f_{s,-}(P;\bar b)&=\int d\alpha\,\bar b_{s\alpha}U_{s\alpha}(P)^*.
 \end{aligned}
 \label{eq:afs-test-momentum-coefficients}
\end{equation}
Fix a dense class of spectral sources for which the displayed
momentum coefficients are smooth and compactly supported on
the positive mass hyperboloids. For fixed masses strictly away
from a threshold or another critical value of the momentum map,
the pullback of the four-dimensional momentum delta distribution
to these supports defines the usual finite-order distribution.
The connected single-vertex functional is then the multilinear
form
\begin{equation}
 \begin{aligned}
 \mathfrak V_N[\{a\},\{\bar b\}]
 ={}&i(2\pi)^4\lambda_{s_1\cdots s_N}
 \int\prod_{i=1}^N d\Pi_{P_i}\;
 \delta^{(4)}\!\left(\sum_i\eta_iP_i\right)\\
 &\times\prod_{i\in\mathrm{in}}f_{s_i,+}(P_i;a)
 \prod_{j\in\mathrm{out}}f_{s_j,-}(P_j;\bar b),
 \end{aligned}
 \label{eq:afs-exact-smeared-functional}
\end{equation}
where $\eta_i=+1$ for incoming and $-1$ for outgoing
legs. The phase and delta signs are equivalent to
\eqref{eq:afs-physical-contact}; their overall simultaneous
reversal is immaterial. By construction this form is
independent of the choice of one-particle representation.
Inserting \eqref{eq:afs-test-momentum-coefficients} and taking
functional derivatives gives the distributional kernel
\begin{equation}
 \begin{aligned}
 \mathcal A^{\mathrm{phys}}_{\alpha_{r+1}\cdots\alpha_N;\alpha_1\cdots\alpha_r}
 ={}&i(2\pi)^4\lambda_{s_1\cdots s_N}
 \int\prod_i d\Pi_{P_i}\;
 \delta^{(4)}\!\left(\sum_{i=1}^{r}P_i-\sum_{j=r+1}^NP_j\right)\\
 &\times\prod_{i=1}^{r}U_{s_i\alpha_i}(P_i)
 \prod_{j=r+1}^{N}U_{s_j\alpha_j}(P_j)^*.
 \end{aligned}
 \label{eq:afs-exact-physical-extraction}
\end{equation}
The equality is understood after smearing the spectral labels,
and uses only the unitary identities
\eqref{eq:wcpw-momentum-orthogonality}--\eqref{eq:wcpw-momentum-completeness}.
It gives an exact generating-to-physical extraction rule for the
\emph{physical wave-packet functional} \eqref{eq:afs-exact-smeared-functional}.
No equality with coefficient extraction from a closed analytic
right-Cartan amplitude is needed or asserted.

The exact physical kernel also exhibits Cartan charge conservation. The change of
integration variables by a simultaneous axial boost and rotation of all momenta, using the
invariance of the measures and momentum delta distribution, multiplies the kernel by the
corresponding character of the sum of incoming minus outgoing Cartan labels. Thus the
amplitude is supported on
\begin{equation}
 \sum_{\mathrm{in}} k_i=\sum_{\mathrm{out}}k_j,\qquad
 \sum_{\mathrm{in}}m_i=\sum_{\mathrm{out}}m_j,
 \qquad \sum_{\mathrm{in}}q_i=\sum_{\mathrm{out}}q_j.
 \label{eq:afs-exact-cartan-conservation}
\end{equation}
These are physical real-Cartan selection rules, independent of threshold kinematics and not obtained by evaluating an analytic-charge delta distribution at complex charges.

\subsection{Momentum-defined right-Cartan transforms of contact amplitudes}
\label{subsec:warped-amplitude-equivalence}

The AFS construction expresses physical scattering
coefficients as spacetime overlaps of normalized modes.
Their equality with the momentum-space basis transform
follows from the unitary kernel $U_\alpha(P)$ in
\eqref{eq:wcpw-momentum-kernel}. Separately, we compare
two constructions of a regulated analytic generating
coefficient using identical momentum-defined kernels.
This formal comparison does not identify the latter with
an integral of the globally continued separated WCPW.

Recall the right-Cartan momentum kernel
introduced in Section~4,
\begin{equation}
 \mathcal K_{h,q}(\widehat p;z)
 =N_hz^h
 \int_0^\infty d\zeta\,
 \zeta^{h-q-1}
 G_{2h}(\widehat p;z,\zeta),
 \qquad
 N_h=\frac{2h-1}{2\pi},
 \label{eq:warped-momentum-kernel}
\end{equation}
where $z=e^{iu}$ and
\begin{equation}
 G_{2h}(\widehat p;z,\zeta)
 =
 [-\widehat p\cdot\mathsf Q(z,\zeta)]^{-2h}.
 \label{eq:warped-momentum-poisson}
\end{equation}
The integral acts on one complexified
celestial insertion coordinate and
diagonalizes the right Cartan generator.
It is distinct from the energy Mellin
transform used for massless celestial
states. Define instead the momentum-generated object, on a
specified regularized real mass-shell cycle, by
\begin{equation}
 \mathcal W^{\eta,\mathrm{mom}}_{h,q}(X;u)
 :=\int_{H_3}d\mu(\widehat p)\,
 \mathcal K_{h,q}(\widehat p;z)
 e^{i\eta M\widehat p\cdot X}.
 \label{eq:amplitude-global-W}
\end{equation}
The beta-integral calculation in
\eqref{eq:wcpw-transform-evaluated} identifies the separated
expression with the \emph{iterated right-Cartan analytic germ}
defined in \eqref{eq:wcpw-transform-definition}; it does not
establish equality of that germ with the ordinary real-cycle
integral \eqref{eq:amplitude-global-W}. In particular, the latter
is not in general equal to the natural real-section
continuation of the separated expression: the latter may have
interior singularities and distributional source terms.
For instance, at $h=1$, $q=u_0=0$ the spatial separated
factor is $y^2/[2\pi(1-(s+ix)^2)]$ in upper-half-space
coordinates, with poles on two real vertical lines.
Its distributional Laplacian is nonzero, while a
real-mass-shell integral of on-shell plane waves is
homogeneous. A distinct global cycle/residue completion
would have to be exhibited to restore an unconditional
global identification.

For comparison, one may \emph{formally} replace the physical mode
factors with momentum-defined generating objects. The following
spacetime integral is notation for the jointly regulated
momentum-space pairing (not a product of arbitrary unsmeared
distributions):
\begin{equation}
 \mathcal A_N^{\mathrm{W,AFS}}
 =i\lambda_{s_1\cdots s_N}
 \int_{\Mink}d^4X\,
 \prod_i
 \mathcal W^{\eta_i,\mathrm{mom}}_{h_i,q_i}(X;u_i).
 \label{eq:afs-analytic-contact}
\end{equation}
This expression retains the chiral insertion coordinates $u_i$
and analytic parameters $(h_i,q_i)$. Physical coefficients
are defined independently in the regular-mode AFS basis;
extraction from the integrated momentum-defined expression
cannot be presumed. For one external leg, define the modewise
extraction on the initial separated germ by
\begin{equation}
 \begin{aligned}
 \mathcal E^{\mathrm{germ}}_\alpha[f]
 :=\left.
 \int_0^{2\pi}du_0\,
 e^{-i(q-m)u_0}f(h,q;u_0)
 \right|_{
 h=(1+ip)/2,\,
 q=(m+ik)/2}.
 \end{aligned}
 \label{eq:afs-coefficient-extraction}
\end{equation}
For the separated Fourier series, extraction is performed
in the initial analytic convergence strip, followed by
continuation of the extracted coefficient:
\begin{equation}
 \mathcal E^{\mathrm{germ}}_\alpha
 [\mathcal W^{\eta,\mathrm{germ}}]=E^\eta_\alpha.
 \label{eq:afs-extraction-identity}
\end{equation}
Here the extraction is on the separated germ, not on an unrestricted integral of \eqref{eq:amplitude-global-W} or \eqref{eq:afs-analytic-contact}. The physical coefficients are given independently by \eqref{eq:afs-exact-physical-extraction}.

For a single scalar interaction vertex, the plane-wave coefficient is
\begin{equation}
 \mathcal A_N^{\mathrm{pw}}
 =i(2\pi)^4\lambda_{s_1\cdots s_N}
 \delta^{(4)}
 \left(
 \sum_i\eta_iM_i\widehat p_i
 \right).
 \label{eq:mellin-route-plane-amplitude}
\end{equation}
Momentum conservation is the result
of integrating the local interaction
vertex over four-dimensional
Minkowski spacetime. The ordinary massive celestial
transform gives
\begin{equation}
 \begin{aligned}
 \widetilde{\mathcal A}_N
 (\{z_i,\zeta_i\})
 ={}&
 \int\prod_i d\mu(\widehat p_i)\,
 \prod_i
 G_{2h_i}(\widehat p_i;z_i,\zeta_i)\mathcal A_N^{\mathrm{pw}}.
 \end{aligned}
 \label{eq:mellin-route-celestial-amplitude}
\end{equation}
Applying the right-Cartan transform
to each insertion defines
\begin{equation}
 \begin{aligned}
 \mathcal A_N^{\mathrm{W,M}}
 ={}&
 \prod_i
 \left[
 N_{h_i}z_i^{h_i}
 \int_0^\infty d\zeta_i\,
 \zeta_i^{h_i-q_i-1}
 \right]
 \widetilde{\mathcal A}_N
 (\{z_i,\zeta_i\}).
 \end{aligned}
 \label{eq:mellin-route-warped-amplitude}
\end{equation}
The superscript $\mathrm M$ distinguishes
this formal analytic route from the rigorously defined
physical AFS functional \eqref{eq:afs-exact-smeared-functional}. Combining the external integrations
gives
\begin{align}
 \mathcal A_N^{\mathrm{W,M}}
 ={}&
 i(2\pi)^4\lambda_{s_1\cdots s_N}
 \int\prod_i d\mu(\widehat p_i)\,
 \prod_i
 \mathcal K_{h_i,q_i}(\widehat p_i;z_i)
 \delta^{(4)}
 \left(
 \sum_i\eta_iM_i\widehat p_i
 \right).
 \label{eq:afs-momentum-generating-amplitude}
\end{align}
To compare the two momentum-defined expressions, substitute
\eqref{eq:amplitude-global-W} into the \emph{regulated meaning}
of \eqref{eq:afs-analytic-contact}, with compact momentum
windows and a common insertion prescription held fixed.
The spacetime integration gives
\begin{equation}
 \int_{\Mink}d^4X\,
 e^{iX\cdot\sum_i\eta_iM_i\widehat p_i}
 =
 (2\pi)^4
 \delta^{(4)}
 \left(
 \sum_i\eta_iM_i\widehat p_i
 \right).
 \label{eq:afs-spacetime-delta}
\end{equation}
When these integrations are legitimate as operations on a common
regulated test-function domain, the two expressions agree:
\begin{equation}
 \mathcal A_N^{\mathrm{W,AFS}}
 =
 \mathcal A_N^{\mathrm{W,M}}.
 \label{eq:warped-amplitude-equivalence}
\end{equation}
This identity compares only the two momentum-defined regulated single-vertex expressions on a common test domain.
We use $\mathcal A_N^{\mathrm W}$ below only as a formal
momentum-defined \emph{analytic transform}. For a fixed smooth compact
momentum window $w_i$ on each unit hyperboloid, let
$\mathcal A_{N,W}^{\mathrm W}$ denote the regulated functional obtained
by replacing each $\mathcal K_i$ by $w_i\mathcal K_i$, with the same
insertion prescription, and write $W(Y)=\prod_i w_i(Y)$ for the
common-velocity window. We assume that the resulting external data
are smooth on their supports. The physical amplitude always means
\eqref{eq:afs-exact-physical-extraction}.

For explicit analytic transforms, the reduced three-point ratio
transform admits a tempered distributional definition on
$q_i=i\kappa_i$ in the convergence strip
\eqref{eq:w3-convergence-domain}, proved in
Appendix~\ref{app:w3-tempered-charge}. The four-point result
is a \emph{family with an explicit Gaussian Mellin--Barnes
regulator} $\delta>0$, defined in
\eqref{eq:w4-regulated-MB}; it is not denoted an undamped
amplitude and no limit $\delta\to0^+$ is assumed.
The reduced three-point coefficients admit meromorphic continuation. The four-point family is defined at fixed external weights and prescribed contours; no meromorphic continuation of the nonholomorphic damping in the weights is assumed.
We use the analytic charge contour
\begin{equation}
 q_i=i\kappa_i,
 \qquad
 \kappa_i\in\mathbb R,
 \label{eq:amplitude-analytic-charge}
\end{equation}
together with the right-coordinate
$+i0$ prescription specified in
Appendix~\ref{app:warped-sectors}.
The equivalence
\eqref{eq:warped-amplitude-equivalence}
does not select this contour:
it compares the two constructions
after the prescription has been fixed.

For decay kinematics we will write
the parent with $\eta_1=-1$ and
the daughters with $\eta_a=+1$.
This simultaneously reverses the
frequency signs relative to the
physical AFS assignment, where
the incoming parent has positive
frequency and the outgoing states
are complex conjugated.
For the single scalar contact
vertices considered here, the
generating integral is unchanged
because
$\delta^{(4)}(-Q)=\delta^{(4)}(Q)$.
This reversal does not conjugate
the analytic kernels or change
their right-coordinate branches.

To obtain a normalized physical
decay amplitude, one must still
apply the mode conjugation and
normalization factors of
\eqref{eq:afs-global-mode-map}.
For one incoming parent and
$N-1$ outgoing daughters,
\begin{equation}
 \begin{aligned}
 \mathcal A^{\mathrm{phys}}_{
 \alpha_2\cdots\alpha_N;\alpha_1}
 ={}&
 c_{1,p_1}
 \prod_{a=2}^N
 \frac{c_{a,p_a}^*}{F_{\alpha_a}}\,
 G^{+,-,\ldots,-}_{s_i;\alpha_1,\iota\alpha_2,\ldots,\iota\alpha_N}
 +O(\lambda^2).
 \end{aligned}
 \label{eq:afs-physical-decay-map}
\end{equation}
Here $G$ is defined by the direct regular-mode contact
integral \eqref{eq:afs-source-contact}, with the incoming
branch positive and the outgoing branches negative and
charge labels reflected. Equation~\eqref{eq:afs-exact-physical-extraction} already
establishes the physical coefficient extraction for every
admissible wave packet. Replacing the regular-mode
$G$ by a coefficient of an analytic right-Cartan object
would be a distinct, currently unproved global identity,
and is not used in this paper. A charge delta distribution on real
$\kappa_i$ cannot be evaluated by direct substitution
of arbitrary complex physical charges.

We now derive the near-threshold momentum-space contact reductions and evaluate their auxiliary right-Cartan transforms in explicitly stated analytic domains.

\subsection{Three-point amplitude}
\label{sec:warped-three-point}

The cubic decay provides the simplest
nontrivial example. Near threshold,
the daughter particles have small
opposite momenta in the parent rest
frame. Their unit momenta therefore
approach the parent unit momentum,
and the leading amplitude separates
into a two-body phase-space factor
and a three-kernel contact integral
on the momentum hyperboloid. The ordinary celestial near-threshold
calculation of Ref.~\cite{PasterskiShaoStrominger2017} provides the
starting point for this reduction; general fully massive celestial
three-point coefficients are also known \cite{LiuMa2025}. We work
instead with regular, physically normalized Cartan coefficients.

Consider a heavy scalar of mass $M_1$
decaying into two identical lighter
scalars of mass $m$, with cubic
coupling $\lambda$. We take
\begin{equation}
 M_1=2m(1+\epsilon),
 \qquad
 M_2=M_3=m,
 \qquad
 0<\epsilon\ll1.
 \label{eq:w3-threshold-masses}
\end{equation}
The formal momentum-defined right-Cartan transform is
\begin{align}
 \mathcal A_3^{\mathrm W}
 ={}&
 i(2\pi)^4\lambda
 \int\prod_{i=1}^3d\mu(\widehat p_i)\,
 \prod_{i=1}^3
 \mathcal K_{h_i,q_i}(\widehat p_i;z_i)
 \delta^{(4)}
 \left(
 -M_1\widehat p_1
 +m\widehat p_2+m\widehat p_3
 \right).
 \label{eq:w3-warped-amplitude}
\end{align}
In the parent rest frame, define
\begin{equation}
 E=1+\epsilon,
 \qquad
 r=\sqrt{E^2-1}.
 \label{eq:w3-relative-momentum}
\end{equation}
Momentum conservation fixes the
daughter unit momenta to be
\begin{equation}
 \widehat p_2=(E,r\mathbf n),
 \qquad
 \widehat p_3=(E,-r\mathbf n),
 \qquad
 \mathbf n\in S^2.
 \label{eq:w3-daughter-momenta}
\end{equation}
The integrated daughter phase-space
factor is
\begin{equation}
 \begin{aligned}
 \frac1{m^4}\frac{r}{2E}
 \int_{S^2}d\Omega_{\mathbf n}
 &=
 \frac{2\pi}{m^4}\frac rE=
 \frac{2\pi\sqrt{2\epsilon}}{m^4}
 +O(\epsilon^{3/2}).
 \end{aligned}
 \label{eq:w3-threshold-phase-space}
\end{equation}
For a general parent unit momentum $Y$,
both daughter unit momenta tend to $Y$
as $\epsilon\to0$. Angular averaging
removes terms odd in their relative
momentum. Consequently, for smooth
regulated kernels the leading amplitude
is
\begin{equation}
 \begin{aligned}
 \mathcal A_{3,W}^{\mathrm W}
 ={}&
 \frac{i\,2^{11/2}\pi^5\lambda}{m^4}
 \sqrt{\epsilon}
 \int_{H_3}d\mu(Y)\,W(Y)\,
 \prod_{i=1}^3
 \mathcal K_{h_i,q_i}(Y;z_i)+O_W(\epsilon^{3/2}).
 \end{aligned}
 \label{eq:w3-contact-reduction}
\end{equation}
Thus, at leading threshold order,
the dependence on the external
representations is entirely
contained in a hyperbolic contact
integral. The error estimate is for fixed positive masses and
smooth, integrably regulated external test data, with
the required momentum derivatives dominated uniformly
near threshold. It is not uniform in unbounded spectral
labels, insertion collisions or regulator removal.
The expansion precedes analytic continuation of the
momentum-defined generating kernels. The exact
two-body reduction and the
normalization of the phase-space
factor are given in
Appendix~\ref{app:w3-kinematics}.

The window $W(Y)$ remains in the leading coefficient. We now
consider separately the homogeneous contact factor obtained from the
unwindowed ordinary Poisson-kernel contact diagram by the prescribed
right-Cartan transform. In general the windowed overlap is not equal
to this auxiliary factor. For instance, for a divergence-free bulk
Killing generator $L$ and insertion generators $D_i$ satisfying
$(L+\sum_iD_i)\prod_i G_i=0$, integration by parts gives
\begin{equation}
 \sum_i D_i\int_{H_3}d\mu(Y)\,W\prod_iG_i
 =\int_{H_3}d\mu(Y)\,(LW)\prod_iG_i.
 \label{eq:windowed-contact-ward}
\end{equation}
The right-hand side need not vanish for a fixed window. Removing the
windows and interchanging that limit with the threshold expansion and
analytic continuation would require additional bounds. We do not
assume such an interchange. Define
\begin{equation}
 H^{(3)}=\sum_{i=1}^3h_i,
 \qquad
 a_{ij}=h_i+h_j-h_k,
 \qquad
 \{i,j,k\}=\{1,2,3\},
 \label{eq:w3-exponents}
\end{equation}
and let
\begin{equation}
 z_{ij}=z_i-z_j,
 \qquad
 \zeta_{ij}=\zeta_i-\zeta_j.
 \label{eq:w3-coordinate-differences}
\end{equation}
The ordinary hyperbolic contact
integral is
\begin{equation}
 \begin{aligned}
 &\int_{H_3}d\mu(Y)
 \prod_{i=1}^3
 G_{2h_i}(Y;z_i,\zeta_i)=
 \frac{
 \pi\Gamma(H^{(3)}-1)
 \prod_{i<j}\Gamma(a_{ij})
 }{
 2\prod_i\Gamma(2h_i)
 }
 \prod_{i<j}
 (z_{ij}\zeta_{ij})^{-a_{ij}}.
 \end{aligned}
 \label{eq:w3-ordinary-contact}
\end{equation}
The relations
$a_{ij}+a_{ik}=2h_i$
fix the three pairwise exponents.
There is no independent cross-ratio
at three points. The right-Cartan integrations
factorize into a common positive
scale and two independent ratios.
On the contour $q_i=i\kappa_i$,
the scale integral is
\begin{equation}
 \int_0^\infty\frac{dt}{t}\,
 t^{-\sum_iq_i}
 =
 2\pi\delta\left(\sum_i\kappa_i\right).
 \label{eq:w3-charge-delta}
\end{equation}
This is a Fourier identity in
$\log t$, understood distributionally.
It gives the charge-conservation
condition of the analytic
generating amplitude.

For $q_i=i\kappa_i$ in the domain
\eqref{eq:w3-convergence-domain}, the remaining ratio
integrations define a bounded continuous coefficient
$\mathcal J_+(h_i,q_i)$ on the plane $\sum_i\kappa_i=0$;
its product with the charge delta is thus a tempered
distribution. The proof and the exact test-space meaning
are given in Appendix~\ref{app:w3-tempered-charge}.
The subscript $+$ records the
chosen right-coordinate
branch prescription.
The integral splits into six
ordered sectors, each of which
can be expressed through beta
functions and generalized
hypergeometric functions
${}_3F_2(1)$. The sector
decomposition and analytic
continuation are given in
Appendix~\ref{app:warped-sectors}.

To express the result on the
celestial cylinder, introduce
\begin{equation}
 S_{ij}
 =2i\sin\frac{u_i-u_j}{2},
 \qquad
 z_{ij}
 =e^{i(u_i+u_j)/2}S_{ij}.
 \label{eq:w3-cylinder-differences}
\end{equation}
All left-coordinate powers are first fixed on the ordered real
reference patch $0<u_N<\cdots<u_1<2\pi$ ($N=3,4$), with
$\log S_{ij}=\log|S_{ij}|+i\pi/2$ for $i<j$, and
$\log z_i=iu_i$, $\log z_{ij}=i(u_i+u_j)/2+\log S_{ij}$.
The Euclidean pair powers are split into left and right factors on
compatible logarithms continued from the original contact diagram;
there is no independent principal-branch reset of the left powers.
Away from the reference patch these logarithms are continued together
along a common path avoiding coincident insertions. The phases in the
pairwise factors cancel the left-cylinder dressings $\prod_i z_i^{h_i}$.
Restoring the second insertion
coordinates $v_i$ and multiplying by the cubic threshold prefactor
in \eqref{eq:w3-contact-reduction} defines the auxiliary leading
expression (not a remainder-controlled expansion of the windowed
amplitude):
\begin{align}
 \mathscr G_3^{\mathrm{W,iter,lead}}
 (\{u_i,v_i\})
 ={}&
 2\pi\delta\left(\sum_i\kappa_i\right)
 \mathcal C_+^{\mathrm W}
 (h_i,q_i;m,\epsilon)
 \frac{
 \exp(i\sum_iq_iv_i)
 }{
 \prod_{i<j}S_{ij}^{a_{ij}}
 },
 \label{eq:w3-final-cylinder}
\end{align}
where
\begin{equation}
 \begin{aligned}
 \mathcal C_+^{\mathrm W}
 ={}&
 \frac{i\,2^{3/2}\pi^3\lambda}{m^4}
 \sqrt{\epsilon}\,
 \frac{
 \Gamma(H^{(3)}-1)
 \prod_{i<j}\Gamma(a_{ij})
 }{
 \prod_{i=1}^3\Gamma(2h_i-1)
 }\mathcal J_+(h_i,q_i).
 \end{aligned}
 \label{eq:w3-final-coefficient}
\end{equation}
The normalization uses
\begin{equation}
 \frac{N_h}{\Gamma(2h)}
 =\frac1{2\pi\Gamma(2h-1)}.
 \label{eq:w3-cartan-normalization}
\end{equation}
The coordinate dependence has
the global warped three-point
form. The chiral powers are fixed
by the weights $h_i$, while the
exponential contains the charges.
With our conventions, the
insertion charge is $-q_i$
under $i\partial_{v_i}$.

The coefficient contains the
cubic interaction, the two-body
threshold factor, and the
branch-dependent right-Cartan
integral. The latter is not fixed
by the global Ward identities.
It carries the representation-theoretic and
analytic information of the
chosen auxiliary transform.

The coordinate factor follows from the homogeneous
three-kernel contact transform. In the initial strip the
scale-reduced six-sector right-coordinate factor is a tempered
charge distribution, not an ordinary function of arbitrary
complex charges. Its coordinate-dressed version is in general
only asserted to be a distribution on compactly supported smooth
charge tests, as explained in Appendix~\ref{app:w3-tempered-charge}. Its identification with a globally unsmeared
momentum-conservation transform outside that strip is not
established by the sector calculation alone. Global warped
covariance of the displayed noncontact factor is a
kinematical consequence of the construction, not evidence of
a local quantum WCFT.
The normalized physical decay amplitude is defined separately
by the regular-mode AFS map
\eqref{eq:afs-physical-decay-map}. Its identification with a
coefficient extracted from the displayed analytically continued
three-point generating structure has not been proved.

\subsection{Four-point amplitude}
\label{sec:warped-four-point}

The quartic process follows the
same principle, but contains two
additional features. Three-body
phase space retains an internal
invariant mass before the threshold
limit, and the resulting
four-kernel contact integral
depends on a cross-ratio.
Global warped covariance fixes
a coordinate prefactor but does
not determine the remaining
function of the cross-ratio. Hyperbolic contact integrals and their
Mellin representations are familiar from AdS correlation functions
\cite{FreedmanEtAl1999,Symanzik1972,Penedones2011} and appear in
other celestial constructions \cite{CasaliMeltonStrominger2022}.

Consider a heavy scalar with
a quartic coupling $\lambda_4$
to three lighter particles of
masses $m_2,m_3,m_4$. Define
\begin{equation}
 S=m_2+m_3+m_4,
 \qquad
 M_1=S(1+\epsilon),
 \qquad
 0<\epsilon\ll1.
 \label{eq:w4-threshold-masses}
\end{equation}
The generating amplitude is
\eqref{eq:afs-momentum-generating-amplitude},
with momentum-conservation
constraint
\begin{equation}
 -M_1\widehat p_1
 +\sum_{a=2}^4m_a\widehat p_a=0.
 \label{eq:w4-momentum-conservation}
\end{equation}
The exact daughter phase space
can be evaluated by introducing
the invariant mass
\begin{equation}
 s=-(p_2+p_3)^2,
 \qquad
 p_a=m_a\widehat p_a.
 \label{eq:w4-invariant-mass}
\end{equation}
This factorizes the three-body
measure into two successive
two-body phase spaces.
The derivation is given in
Appendix~\ref{app:w4-kinematics}.

Near threshold, the integrated
unit-hyperboloid phase-space
factor is
\begin{equation}
 \Phi_3
 =
 4\pi^3
 \frac{\sqrt S}
 {(m_2m_3m_4)^{3/2}}
 \epsilon^2
 +O(\epsilon^3).
 \label{eq:w4-threshold-phase-factor}
\end{equation}
All three daughter unit momenta
approach the parent unit momentum
$Y$. The leading amplitude
therefore becomes
\begin{equation}
 \begin{aligned}
 \mathcal A_{4,W}^{\mathrm W}
 ={}&
 i64\pi^7\lambda_4
 \frac{\sqrt S}
 {(m_2m_3m_4)^{3/2}}
 \epsilon^2\\
 &\times\int_{H_3}d\mu(Y)\,W(Y)
 \prod_{i=1}^4
 \mathcal K_{h_i,q_i}(Y;z_i)
 +O_W(\epsilon^3).
 \end{aligned}
 \label{eq:w4-contact-reduction}
\end{equation}
As at three points, the $O_W(\epsilon^3)$ remainder
assumes fixed positive masses and smooth regulated
wave packets with integrable derivative bounds.
Writing $Q=S\epsilon$ for the excess parent mass,
uniform nonrelativistic use in hierarchical daughter
masses additionally requires $Q\ll\min_a m_a$.
No uniformity is asserted for unbounded spectral labels,
insertion collisions or removal of the regulator. The
expansion precedes continuation of the momentum-defined
analytic generating kernels. As at three points, the window remains
in the leading overlap. Separately, the homogeneous ordinary
hyperbolic contact factor can be evaluated using
Schwinger parametrization and the
Symanzik star formula, prior to the prescribed auxiliary
right-Cartan transform. Let
\begin{equation}
 H^{(4)}=\sum_{i=1}^4h_i.
 \label{eq:w4-total-weight}
\end{equation}
The ordinary four-kernel integral
has the Mellin--Barnes representation
\begin{equation}
 \begin{aligned}
 &\int_{H_3}d\mu(Y)
 \prod_{i=1}^4
 G_{2h_i}(Y;z_i,\zeta_i)=
 \frac{
 \pi\Gamma(H^{(4)}-1)
 }{
 2\prod_i\Gamma(2h_i)
 }
 \int_{\mathcal C}[d\gamma]\,
 \prod_{i<j}
 \Gamma(\gamma_{ij})
 (z_{ij}\zeta_{ij})^{-\gamma_{ij}},
 \end{aligned}
 \label{eq:w4-Mellin-contact}
\end{equation}
where the Mellin variables
satisfy
\begin{equation}
 \sum_{j\ne i}\gamma_{ij}
 =2h_i.
 \label{eq:w4-Mellin-constraints}
\end{equation}
The derivation and contour
prescription are given in
Appendix~\ref{app:w4-mellin}.

There are six pairwise exponents
and four independent constraints,
so two independent Mellin variables
remain. To avoid confusion with
the leaf spectral parameter $\nu$,
we denote these variables by
$\mu$ and $\sigma$ and choose
\begin{equation}
 \gamma_{24}=\mu,
 \qquad
 \gamma_{34}=\sigma.
 \label{eq:w4-independent-Mellin}
\end{equation}
The remaining exponents are
\begin{align}
 \gamma_{12}
 &=\sigma+h_1+h_2-h_3-h_4,
 \nonumber\\
 \gamma_{13}
 &=\mu+h_1+h_3-h_2-h_4,
 \nonumber\\
 \gamma_{14}
 &=2h_4-\mu-\sigma,
 \nonumber\\
 \gamma_{23}
 &=H^{(4)}-2h_1-\mu-\sigma,
 \label{eq:w4-Mellin-exponents}
\end{align}
with
\begin{equation}
 [d\gamma]
 =\frac{d\mu}{2\pi i}
  \frac{d\sigma}{2\pi i}.
 \label{eq:w4-Mellin-measure}
\end{equation}
Two distinct integral transforms
appear in this calculation.
The Mellin--Barnes representation
parametrizes the dependence of
the hyperbolic contact integral
on pairwise insertion separations.
The right-Cartan Mellin transform
instead integrates the right
insertion coordinates and
selects their charges. At fixed $\gamma_{ij}$, the
right-Cartan integrations again
produce a common positive-scale
factor
\begin{equation}
 2\pi\delta\left(\sum_i\kappa_i\right).
 \label{eq:w4-charge-delta}
\end{equation}
The three remaining ratio integrals
define
\begin{equation}
 \mathcal J_{4,+}
 (\gamma_{ij};h_i,q_i).
 \label{eq:w4-ratio-integral}
\end{equation}
Their 24 ordered sectors and
branch phases are specified in
Appendix~\ref{app:warped-sectors}.

The primary definition of the four-point auxiliary expression is the
pairwise Mellin integral, with fixed contours and branches:
\begin{align}
 \mathscr G_{4,+,\delta}^{\mathrm{W,iter,lead}}
 ={}&2\pi\delta\left(\sum_i\kappa_i\right)e^{i\sum_iq_iv_i}
 \mathcal C_4^{\mathrm W}\nonumber\\
 &\times\int_{\mathcal C}[d\gamma]\,R_\delta(\gamma)
 \mathcal J_{4,+}(\gamma_{ij};h_i,q_i)
 \prod_{i<j}\Gamma(\gamma_{ij})S_{ij}^{-\gamma_{ij}}.
 \label{eq:w4-pairwise-definition}
\end{align}
Here $R_\delta$ is defined in \eqref{eq:w4-regulated-MB} and
$\mathcal C_4^{\mathrm W}$ in \eqref{eq:w4-final-coefficient}.
We now introduce the chiral cross-ratio on the ordered reference
patch specified above. With
$S_{ij}=2i\sin[(u_i-u_j)/2]$,
define
\begin{equation}
 \chi
 =\frac{S_{12}S_{34}}
 {S_{13}S_{24}},
 \qquad
 1-\chi
 =\frac{S_{14}S_{23}}
 {S_{13}S_{24}}.
 \label{eq:w4-cylinder-cross-ratio}
\end{equation}
On this patch $0<\chi<1$, and the cross-ratio and prefactor ratios
have real logarithms. Elsewhere their logarithms are inherited from
the pairwise powers in \eqref{eq:w4-pairwise-definition}, as specified
in Appendix~\ref{app:warped-sectors}. The Mellin constraints allow
the cylinder powers to be
rearranged into a fixed
coordinate prefactor multiplying
a function of $\chi$. Let
\begin{equation}
 h_{ij}=h_i-h_j.
 \label{eq:w4-weight-differences}
\end{equation}
With the scale integral treated as a charge distribution and
with the explicitly Gaussian-damped Mellin--Barnes contour
\eqref{eq:w4-regulated-MB}, the resulting \emph{regulated
auxiliary generating expression} is
\begin{align}
 \mathscr G_{4,+,\delta}^{\mathrm{W,iter,lead}}
 (\{u_i,v_i\})
 ={}&
 2\pi\delta\left(\sum_i\kappa_i\right)
 e^{i\sum_iq_iv_i}\nonumber\\
 &\times\frac{
 (S_{24}/S_{14})^{h_{12}}
 (S_{14}/S_{13})^{h_{34}}
 }{
 S_{12}^{h_1+h_2}
 S_{34}^{h_3+h_4}
 }
 \mathcal F_{4,+,\delta}^{\mathrm{contact,iter}}(\chi),
 \label{eq:w4-final-factorized}
\end{align}
where the dynamical cross-ratio
function is
\begin{align}
 \mathcal F_{4,+,\delta}^{\mathrm{contact,iter}}(\chi)
 ={}&
 \mathcal C_4^{\mathrm W}
 \int_{\mathcal C}
 \frac{d\mu}{2\pi i}
 \frac{d\sigma}{2\pi i}
 R_\delta(\gamma)
 \left[
 \prod_{i<j}
 \Gamma(\gamma_{ij})
 \right]\nonumber\\
 &\times\mathcal J_{4,+}
 (\gamma_{ij};h_i,q_i)
 \chi^{h_3+h_4-\sigma}
 (1-\chi)^{
 h_1-h_2-h_3-h_4+\mu+\sigma},
 \label{eq:w4-dynamical-function}
\end{align}
with normalization
\begin{equation}
 \begin{aligned}
 \mathcal C_4^{\mathrm W}
 ={}&
 i2\pi^4\lambda_4
 \frac{\sqrt S}
 {(m_2m_3m_4)^{3/2}}
 \epsilon^2
 \frac{\Gamma(H^{(4)}-1)}
 {\prod_{i=1}^4\Gamma(2h_i-1)}.
 \end{aligned}
 \label{eq:w4-final-coefficient}
\end{equation}

The coefficient follows from
the three-body threshold
phase-space factor, the
ordinary hyperbolic contact
normalization, and the four
right-Cartan normalization
factors $N_{h_i}$.

The superscript ``contact''
refers to a single local
quartic bulk vertex. It does
not mean that the resulting
boundary function is supported
only at coincident insertions.
The nontrivial dependence on
$\chi$ is determined by the
interaction integral and the
analytic prescription, rather
than by global warped covariance
alone.

Global symmetry fixes the coordinate prefactor but leaves the cross-ratio function
undetermined. Equation~\eqref{eq:w4-dynamical-function} defines that function for fixed
external weights and $\delta>0$ in the common strip. No removal of the Gaussian or
identification with an unwindowed physical amplitude is asserted. The comparison with global
Ward identities is given in Appendix~\ref{app:warped-Ward-comparison}.

\subsection{Physical interpretation of the warped amplitudes}
\label{subsec:warped-amplitude-interpretation}

The physical wave-packet transform \eqref{eq:afs-exact-physical-extraction} and the
regulated analytic identity \eqref{eq:warped-amplitude-equivalence} concern distinct
representations. The controlled windowed threshold expansions yield common-velocity
overlaps, whereas the homogeneous auxiliary contact transforms exhibit global warped-primary
coordinate dependence. Their unwindowed identification or physical extraction is not
assumed. In particular, the analytic contour $q_i=i\kappa_i$ differs from the physical
spectrum
\begin{equation}
 h_i=\frac{1+ip_i}{2},
 \qquad
 q_i=\frac{m_i+ik_i}{2}.
 \label{eq:amplitude-physical-spectrum-reminder}
\end{equation}
For physical coefficients we use the regular-mode map \eqref{eq:afs-physical-decay-map}. The
auxiliary three-point coefficient is not thereby a WCFT operator-product coefficient. The
following section relates both types of contact tensors to the harmonic analysis of the
$H_3^+$ WZW minisuperspace.

\section{WZW minisuperspace interpretation}
\label{sec:sigma-model-interpretation}

The preceding constructions admit a natural interpretation in the
minisuperspace sector of the $H_3^+$ Wess--Zumino--Witten (WZW)
sigma model. The connection follows from the common hyperbolic
geometry, but is more precise than an identification of target
spaces. The warped conformal-primary wavefunctions are closely
related to the standard Cartan harmonics of $H_3^+$, the
renormalized scalar two-point function involves the corresponding
reflection operator, and the near-threshold scattering amplitudes
are governed by the same invariant tensors that appear in WZW
minisuperspace harmonic analysis.

These structures are well known in the representation theory of
$SL(2,\mathbb C)$ \cite{TeschnerMini,RibaultMini}. Our construction
provides their realization in a four-dimensional flat-space
scattering problem, with a boundary-value characterization of
the wavefunctions, a physical frequency prescription, and an
independently determined normalization of the asymptotic states.
We explain this relation below and demonstrate how known WZW
minisuperspace data can be used to evaluate warped celestial
amplitude coefficients.

\subsection{Hyperbolic harmonics and the Cartan basis}
\label{subsec:wzw-common-geometry}

The target space of the Euclidean $H_3^+$ WZW model is
\begin{equation}
 H_3^+=SL(2,\mathbb C)/SU(2).
 \label{eq:wzw-target-space}
\end{equation}
In the minisuperspace approximation, the relevant objects are
functions on this target space, organized into representations
of $SL(2,\mathbb C)$. Their spectral properties are determined
by the hyperbolic Laplacian.

The same space appears naturally in massive celestial
holography. The future mass shell of a massive particle,
$P^\mu=M\widehat p^\mu$ with $\widehat p^2=-1$ and
$\widehat p^0>0$, is parametrized by a copy of $H_3^+$.
Moreover, the constant-time leaves of the Milne slicing
of Minkowski spacetime have the same intrinsic geometry.
This explains why the hyperbolic harmonics of the WZW model
also enter the construction of massive celestial wavefunctions.

The connection becomes particularly transparent in the
warped basis. As shown in Section~\ref{sec:wcpw-main},
the right-Cartan transform retains one celestial insertion
coordinate while diagonalizing the Cartan generator
associated with the other. This is closely related to
the position-to-Cartan transformation used in the
harmonic analysis of the $H_3^+$ model.

To make the correspondence precise, recall the physical
warped spectral labels
\begin{equation}
 h=\frac{1+ip}{2},\qquad
 q=\frac{n+ik}{2},
 \qquad p>0,\quad k\in\mathbb R,\quad n\in\mathbb Z.
 \label{eq:wzw-physical-labels}
\end{equation}
Here $n$ denotes the angular Fourier number.
In the standard WZW notation, these labels are related
to the spin $j$ and the two Cartan eigenvalues
$(\mathfrak m,\bar{\mathfrak m})$ by
\begin{equation}
 j=-h,\qquad
 \mathfrak m=q,\qquad
 \bar{\mathfrak m}=q-n.
 \label{eq:wzw-main-cartan-labels}
\end{equation}
In particular,
$\mathfrak m-\bar{\mathfrak m}=n\in\mathbb Z$ and
$\mathfrak m+\bar{\mathfrak m}=ik\in i\mathbb R$,
as required for the corresponding continuous-series
Cartan harmonics. The identification also preserves
the quadratic Casimir,
\begin{equation}
 4j(j+1)=\nu^2-1=-(1+p^2),
\end{equation}
which determines the eigenvalue of the hyperbolic Laplacian.

The identification holds at the level of the wavefunctions
themselves. Let
$\Phi^j_{\mathfrak m,\bar{\mathfrak m}}(Y)$ denote the
standard $H_3^+$ Cartan harmonic in the normalization
specified in Appendix~\ref{app:wzw-cartan-dictionary}.
Then the regular radial functions constructed in Section~4
satisfy
\begin{equation}
 e^{-ik\tau+in\phi}\mathcal R_{h,q;n}(\rho)
 =-\frac14\Phi^{-h}_{q,q-n}(Y).
 \label{eq:wzw-main-radial-identity}
\end{equation}
The equality follows by relating the hypergeometric
representations of the two functions and matching their
normalizations. The explicit derivation is given in
Appendix~\ref{app:wzw-cartan-dictionary}.

Consequently, the physical warped modes are proportional
to the established WZW minisuperspace harmonics, multiplied
by the four-dimensional temporal factor
$\mathcal T^\eta_{2h-1}(T)$. The WZW harmonic analysis
describes the hyperbolic part of the solution, while the
Minkowski-frequency prescription and Klein--Gordon
normalization are supplied by the four-dimensional
construction. In particular, the physical mass $M$
is independent of the representation labels.

\subsection{Reflection and invariant tensors}
\label{subsec:wzw-invariant-amplitudes}

The common representation space also explains two structures
encountered earlier in the paper: the scalar boundary response
and the hyperbolic contact integrals appearing in scattering
amplitudes. The source--response map is the hyperbolic boundary
scattering operator in the sense of conformal geometry
\cite{GrahamZworski2003}; it should not be confused with the
four-dimensional $S$-matrix.

First, consider the regular Dirichlet-to-response map derived
in Section~\ref{sec:boundary-conditions}. For each hyperbolic
harmonic, regularity fixes the ratio of the two asymptotic
coefficients,
$\mathcal F_\nu(k,n)=V_\nu/S_\nu$.
Exchanging the two radial branches corresponds to
$\nu\mapsto-\nu$, and the response multiplier obeys
\begin{equation}
 \mathcal F_\nu(k,n)\mathcal F_{-\nu}(k,n)=1,
 \qquad
 \mathcal G_\nu(k,n)=2\nu\mathcal F_\nu(k,n).
 \label{eq:wzw-main-reflection-response}
\end{equation}
Here $\mathcal G_\nu$ denotes the nonlocal part of the
renormalized two-point response, modulo local terms.
On the physical principal series $\nu=ip$,
the multiplier $\mathcal F_{ip}(k,n)$ is a phase
for real $p,k$.

In the WZW minisuperspace language, the equivalent
representations with spins $j$ and $-j-1$ are related
by a classical reflection intertwiner. Since $j=-h$,
this is precisely the exchange $\nu\mapsto-\nu$.
The scalar Dirichlet-to-response map therefore realizes
the same reflection structure in the boundary normalization
fixed by our regularity prescription. More explicitly,
for generic nonresonant parameters and nonvanishing
source coefficients,
\begin{equation}
 \Phi^j_{\mathfrak m,\bar{\mathfrak m}}
 =
 \mathcal F_\nu(k,n)
 \Phi^{-j-1}_{\mathfrak m,\bar{\mathfrak m}}.
 \label{eq:wzw-explicit-reflection}
\end{equation}

This observation connects the renormalized boundary
two-point function to the normalization of physical
warped modes. As discussed in Section~5, the same
response multiplier enters the AFS source-to-state
map through the complex conjugation of the radial
solutions. Thus the reflection structure appears both
in the boundary-value problem and in the construction
of asymptotic scattering states, although the corresponding
radial and temporal functionals remain distinct.

The second connection concerns interactions. Near massive
decay thresholds, momentum conservation forces the
unit momenta of the outgoing particles to approach the
unit momentum of the parent. As shown in
Section~\ref{sec:warped-amplitudes}, the leading physical
scattering coefficients reduce to common-point overlaps
of regular hyperbolic harmonics. The corresponding
homogeneous analytic contact factors take the form
\begin{equation}
 \mathcal I_N^{\mathrm{mini}}
 =\int_{H_3}d\mu(Y)
 \prod_{i=1}^N\mathcal K_{h_i,q_i}(Y;z_i),
 \qquad N=3,4,
 \label{eq:wzw-main-contact-overlaps}
\end{equation}
where $\mathcal K_{h,q}$ is the right-Cartan
momentum kernel defined in
\eqref{eq:warped-momentum-kernel}.

For smooth compactly supported wave packets, the
corresponding regular-mode overlaps are well-defined
multilinear forms. The unwindowed analytic integrals
in \eqref{eq:wzw-main-contact-overlaps} are interpreted
through the three-point charge distribution or the
four-point Gaussian-regulated family described in Section~5.
Both involve the same hyperbolic representation functions
as WZW minisuperspace correlation functions. At three points,
the corresponding overlaps belong to the known space
of noncompact trilinear invariants
\cite{RibaultMini}. The right-Cartan transform
produces the ratio integral $\mathcal J_+(h_i,q_i)$
appearing in \eqref{eq:w3-final-coefficient}.
Its ordered sectors and analytic phases specify
a particular combination of these invariant
structures.

At four points, the contact integral has a
nontrivial dependence on the chiral cross-ratio.
Its Mellin--Barnes representation, derived in
Section~\ref{sec:warped-four-point}, may be viewed
as a higher-point counterpart of the same harmonic
analysis. For regular physical harmonics, the
corresponding local interaction tensor admits a
decomposition into intermediate principal-series
representations.

The WZW connection therefore provides a common
representation-theoretic interpretation of the
boundary response, the warped wavefunctions, and
the leading near-threshold interaction coefficients.
It also clarifies which parts of the amplitudes
arise from symmetry and which depend on
four-dimensional dynamics. The hyperbolic
invariant tensors belong to the representation
theory of $H_3^+$, while the particle masses,
interaction couplings, threshold phase space,
and momentum-conservation constraints are
determined by the original flat-space theory.

\subsection{Celestial scattering from WZW kernels}
\label{subsec:wzw-scope}

The correspondence provides an alternative to direct integration of warped kernels: one can
start from known WZW minisuperspace correlation functions. To reconcile the position and
Cartan conventions of Ref.~\cite{RibaultMini}, use the Hermitian matrix
\begin{equation}
 \mathbf H_{\mathrm R}(Y)=
 \begin{pmatrix}e^\tau\cosh\rho&e^{i\phi}\sinh\rho\\
 e^{-i\phi}\sinh\rho&e^{-\tau}\cosh\rho\end{pmatrix},
 \qquad D_{\mathrm R}=(\bar x,1)\mathbf H_{\mathrm R}(x,1)^t.
\end{equation}
With the embedding \eqref{eq:warped-cylinder-embedding}, the planar denominator obeys
\begin{equation}
 -Y\cdot\mathsf Q(z,\zeta)=z\zeta D_{\mathrm R},
 \qquad x=-\zeta^{-1},\quad\bar x=-z^{-1}.
\end{equation}
In the convention of Ref.~\cite{RibaultMini}, $\Phi^j_{x,\bar x}(Y)=(2j+1)D_{\mathrm R}^{2j}/\pi$. The position-basis harmonic in our planar convention is therefore
\begin{equation}
 \widehat\Phi^j(Y;z,\zeta)
 =(z\zeta)^{2j}\Phi^j_{-1/\zeta,-1/z}(Y)
 =\frac{2j+1}{\pi}G_{-2j}(Y;z,\zeta),
 \label{eq:wzw-dressed-position-harmonic}
\end{equation}
where the powers are fixed on the Euclidean real section and continued consistently. Introducing the one-sided Cartan transform
\begin{equation}
 (\mathsf M_{h,q}^{(+)}f)(z)
 =
 z^h\int_0^\infty d\zeta\,
 \zeta^{h-q-1}f(z,\zeta),
\end{equation}
the warped momentum kernel
\eqref{eq:warped-momentum-kernel} is expressed as
\begin{equation}
 \mathcal K_{h,q}(Y;z)
 =
 -\frac12\mathsf M_{h,q}^{(+)}\widehat\Phi^{-h}(Y),
 \label{eq:wzw-right-cartan-kernel}
\end{equation}
where the boundary coordinates of $\widehat\Phi^{-h}$ are
complexified and treated independently.

Consequently, the minisuperspace correlation function
\begin{equation}
 \mathscr W_N^{(x)}
 =
 \int_{H_3^+}dh_{\mathrm R}(Y)
 \prod_{i=1}^N\widehat\Phi^{j_i}(Y;z_i,\zeta_i),
 \qquad dh_{\mathrm R}=2d\mu(Y),
\end{equation}
is the position-basis correlator with the external factors of
\eqref{eq:wzw-dressed-position-harmonic} included, and determines the
homogeneous warped contact transform through
\begin{equation}
 \mathcal I_N^{\mathrm{mini}}
 =
 \frac{(-1)^N}{2^{N+1}}
 \left[
 \prod_{i=1}^N\mathsf M_{h_i,q_i}^{(+)}
 \right]
 \mathscr W_N^{(x)}
 \bigg|_{j_i=-h_i}.
 \label{eq:wzw-amplitude-transform}
\end{equation}
The relation is understood with the convergence domains,
ordering prescriptions and regulators specified in Section~5.

At three points, comparison with the known WZW trilinear
invariants $g^{ab}$ of Ref.~\cite{RibaultMini} gives
\begin{equation}
 J_{abc}
 =
 \frac{\Gamma(1-a_{ab})\Gamma(1-a_{bc})}
 {\Gamma(a_{ac})}\,g^{ca},
 \qquad
 j_i=-h_i,\quad \mathfrak m_i=q_i,
 \label{eq:wzw-ordered-sector-matching}
\end{equation}
where $J_{abc}$ is the ordered-sector coefficient
\eqref{eq:w3-sector-closed}. The equality holds on the
charge conservation plane in the common convergence
domain and extends meromorphically for the reduced
coefficients. Here $\mathfrak m_i=q_i$ is the parameter in the chiral invariant in the
transformed planar coordinates, not an additional physical Cartan projection. The $g^{ab}$
are chiral trilinear invariants, not the full physical $H_3^+$ three-point tensor, which
pairs chiral and antichiral invariants. The three-point ratio integral consequently becomes
\begin{equation}
 \mathcal J_+(h_i,q_i)
 =
 \sum_{(a,b,c)\in S_3}
 e^{-i\pi\Theta_{abc}}
 \frac{\Gamma(1-a_{ab})\Gamma(1-a_{bc})}
 {\Gamma(a_{ac})}\,g^{ca}.
 \label{eq:wzw-right-cartan-invariant-sum}
\end{equation}
Substitution into \eqref{eq:w3-final-coefficient} expresses
the analytic warped three-point amplitude through known
WZW trilinear invariants, with their particular linear
combination selected by the right-Cartan prescription.

For physical scattering, the corresponding construction
uses the regular normalized Cartan harmonics
\begin{equation}
 H_\alpha(Y)
 =
 \sqrt{d_M}\,U_\alpha(MY)
 =
 t_\alpha\Phi^{-h}_{q,q-n}(Y),
 \qquad
 d_M=\frac{M^2}{2(2\pi)^3},
 \qquad
 t_\alpha=\frac{i2^{ip}}{4(2\pi)^{3/2}}.
 \label{eq:wzw-normalized-harmonics}
\end{equation}
The physical common-velocity interaction tensor is
therefore proportional to the corresponding WZW
Cartan-basis correlation function:
\begin{equation}
 \begin{aligned}
 \mathcal I_{1;2\cdots N}
 &:=
 \int_{H_3}d\mu(Y)\,
 H_{\alpha_1}\prod_{a=2}^NH_{\alpha_a}^*=
 \frac12t_{\alpha_1}\prod_{a=2}^Nt_{\alpha_a}^*
 \mathscr W_N
 (\alpha_1,\alpha_2^{\mathrm c},\ldots,\alpha_N^{\mathrm c}),
 \end{aligned}
 \label{eq:wzw-physical-invariant-overlap}
\end{equation}
where $\alpha^{\mathrm c}$ denotes the conjugated
representation labels
$(-j-1,-\mathfrak m,-\bar{\mathfrak m})$, and
$\mathscr W_N$ is defined with the measure $dh_{\mathrm R}$.

\begin{figure}[t]
    \centering
    \includegraphics[width=0.82\textwidth]{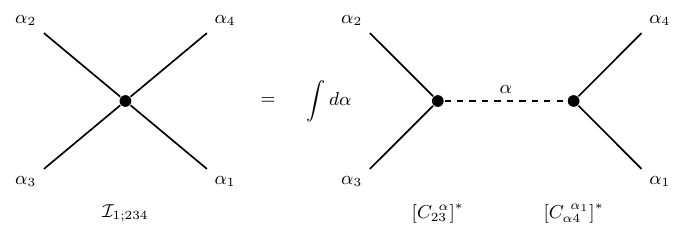}
    \caption{Spectral decomposition of the quartic minisuperspace
    invariant into two trilinear multiplication coefficients.
    The dashed line denotes the integration over intermediate
    principal-series modes rather than a physical propagator.}
    \label{fig:quartic-wzw-decomposition}
\end{figure}

Combining these tensors with the relativistic phase-space
factors of Section~5 gives the leading physical threshold
amplitudes
\begin{align}
 \mathcal A_3^{\mathrm{phys}}
 &=
 \frac{i\lambda\sqrt{2\epsilon}}{8\pi}
 \frac{d_{M_1}}{\sqrt{\prod_{i=1}^3d_{M_i}}}
 \mathcal I_{1;23}
 +O_{\mathscr D'}(\epsilon^{3/2}),
 \label{eq:wzw-physical-cubic-amplitude}
 \\
 \mathcal A_4^{\mathrm{phys}}
 &=
 \frac{i\lambda_4\sqrt{Sm_2m_3m_4}}{64\pi^2}
 \epsilon^2
 \frac{d_{M_1}}{\sqrt{\prod_{i=1}^4d_{M_i}}}
 \mathcal I_{1;234}
 +O_{\mathscr D'}(\epsilon^3).
 \label{eq:wzw-physical-quartic-amplitude}
\end{align}
For these unwindowed formulas the test domain is the algebraic span of products of smooth
compactly supported physical spectral packets, with $p$ bounded away from zero and finitely
many angular labels. On such compact parameter sets the radial connection formula gives
$R_\alpha=O(e^{-\rho})$, uniformly also for a fixed finite number of radial and $k$
derivatives at large $\rho$. The latter derivatives do not change the indicial powers.
Integration by parts in $k$ in the packet integral supplies arbitrary inverse powers of
$1+|\tau|$. The resulting packets and the first two covariant derivatives in a hyperbolic
orthonormal frame are bounded by $C_L e^{-\rho}(1+|\tau|)^{-L}$ away from the axis; axis
regularity supplies the corresponding local bound in smooth coordinates. These estimates
also hold, up to constants, at bounded hyperbolic distance from $Y$, since $\rho$ and $\tau$
have bounded changes there. The daughter displacements are $O(\sqrt\epsilon)$; angular
averaging eliminates the linear terms, and the second-derivative remainder times the parent
packet has an integrable majorant with radial behavior $e^{-(N-2)\rho}$. Together with the
phase-space expansions this gives the displayed weak remainder estimates on this packet
domain. Explicit momentum windows, if used, must be retained in the overlaps.

Furthermore, the minisuperspace product decomposition expresses the four-point tensor through trilinear multiplication coefficients.
This uses the scalar harmonic resolution on $H_3^+$
\cite{TeschnerMini,RibaultMini}, rather than a finite-level WZW OPE.
For the related tensor-product completeness relations of the full
$SL(2,\mathbb C)$ principal series, see Ref.~\cite{BelousovDerkachov2021}.
In our conventions,
\begin{equation}
 C_{12}^{\ \alpha}
 =
 \int_{H_3}d\mu(Y)\,
 H_\alpha^*H_{\alpha_1}H_{\alpha_2},
 \qquad
 \mathcal I_{1;234}
 =
 \int d\alpha\,
 \left[C_{23}^{\ \alpha}
 C_{\alpha4}^{\ \alpha_1}\right]^*.
 \label{eq:wzw-invariant-factorization}
\end{equation}

The intermediate Cartan labels are fixed by charge
conservation, leaving a single principal-series integral
after extracting the overall conservation distribution.
Thus the quartic common-velocity tensor can be evaluated
from known WZW three-point functions. This harmonic
resolution does not introduce a physical propagator
or establish a factorization of the separately regulated
analytic four-point amplitude.

The correspondence separates universal minisuperspace invariant data from four-dimensional dynamics, including masses, couplings and propagation. We discuss possible extensions in Section~\ref{sec:conclusions}.

\section{Conclusions and outlook}
\label{sec:conclusions}

We have developed an alternative representation of massive
celestial scattering in four-dimensional Minkowski spacetime,
inspired by the symmetry structure of warped conformal field
theories. The underlying idea is that a suitable choice of
asymptotic-state basis may expose algebraic structures that
are less manifest in conventional celestial variables and
thereby facilitate the calculation of scattering amplitudes.
In the present construction, this possibility is realized
through an explicit correspondence with the harmonic analysis
of the $H_3^+$ Wess--Zumino--Witten model.

\subsection{Summary of results}

Starting from the hyperbolic foliation of Minkowski spacetime,
we formulated a fixed-charge scalar boundary-value problem
and determined the corresponding renormalized boundary
responses, including their generalization to locally hyperbolic
CSS-compatible geometries. The associated warped
conformal-primary wavefunctions admit two independent
constructions: through boundary reconstruction and through
a one-sided right-Cartan transform of ordinary celestial
wavefunctions. While the analytic kernels exhibit global
warped covariance, the independently regular principal-series
modes furnish a complete Klein--Gordon-normalized physical
Cartan basis. Within the AFS formulation, we employed this
basis to derive the leading near-threshold cubic and quartic
decay amplitudes and, separately, constructed analytic
three- and four-point contact transforms.

The most interesting outcome of our analysis is that the
warped representation makes contact with the established
computational machinery of noncompact WZW models. The
regular physical modes are identified with minisuperspace
Cartan harmonics, the renormalized boundary response
realizes their classical reflection intertwiner, and the
leading near-threshold amplitudes are expressed through
WZW invariant tensors with the appropriate four-dimensional
normalization, coupling and phase-space factors. In particular,
the analytic three-point transform is expressed in terms
of known chiral trilinear invariants, while the physical
quartic interaction tensor admits a spectral resolution
into trilinear multiplication coefficients. The significance
of these observations lies in the possibility of exploiting
known WZW correlation functions and representation-theoretic
identities in celestial amplitude calculations. The warped
basis thus provides not only an alternative description of
massive asymptotic states, but also a means of separating
universal harmonic structures from the dynamical data of
the underlying flat-space theory.

\subsection{Open issues and future directions}

The WZW correspondence established here concerns minisuperspace
representation theory rather than the finite-level quantum
model. Nevertheless, even at this level, it offers several
promising directions for the development of celestial
scattering theory.

A natural continuation of our analysis is the algebraic
organization of higher-point amplitudes. Established WZW
minisuperspace correlation functions and their product
decompositions
\cite{TeschnerMini,TeschnerStructure,TeschnerFactorization2000,RibaultMini}
provide a starting point for the recursive construction of
higher-point contact tensors from elementary trilinear
invariants. Furthermore, the noncompact Racah--Wigner
coefficients and $6j$ symbols
\cite{DerkachovSpiridonov2019,BelousovDerkachov2021}
may be employed to relate different harmonic decomposition
channels. Understanding how these algebraic relations are
supplemented by the dynamical constraints of four-dimensional
scattering could bring us closer to an organization of
massive celestial amplitudes in terms of boundary operator
data and their consistency relations, one of the central
objectives of celestial holography.

Perhaps the most promising application of the correspondence
would be the development of perturbative scattering rules
based on WZW invariant vertices connected by appropriate
physical propagation kernels. The completeness of the
physical Cartan basis provides a natural starting point
for studying celestial unitarity relations, exchange
amplitudes and loop corrections
\cite{LamShao2018,LawZlotnikovPartial2020}, although the
representation of off-shell propagation and momentum
conservation requires an independent analysis. Equally
important is the extension beyond the threshold approximation.
Covariant expansions about the common-velocity configuration
would generate invariant tensors with derivative insertions,
while exact relativistic kinematics suggests the introduction
of nonlocal kernels on the mass hyperboloid. These developments
would test whether WZW invariant tensors can serve as
elementary building blocks of general massive scattering
amplitudes and, ultimately, enable calculations directly in
celestial variables rather than through a subsequent
transformation of momentum-space results.

Another promising direction is the extension of the
correspondence to spinning particles through harmonic
analysis on homogeneous vector bundles over $H_3^+$ and the
construction of the associated spinning invariant tensors
\cite{LawZlotnikovMassive2020,IacobacciMuck2020,CostaGoncalvesPenedones2014}.
It would also be interesting to compare the resulting
algebraic organization of scattering with that arising in
chiral higher-spin theories
\cite{PonomarevSkvortsov2017,PonomarevTraces2022,
PonomarevHolography2023,SerraniSkvortsov2026}.
Together with an appropriate treatment of the massless
sector, such extensions would allow one to explore the
computational advantages of warped representations in
gauge theory and gravity, where the relation between
scattering amplitudes, polarization data and asymptotic
symmetries lies at the heart of the celestial programme.

The utility of the warped basis need not be restricted
to amplitude calculations. The same harmonic methods may
be employed to study matrix elements of massive-particle
detectors and BMS supertranslation charges
\cite{Campiglia2015,CampigliaLaddha2015,HaveEtAl2024},
thereby connecting WZW representation theory to asymptotic
observables and celestial Ward identities. A complementary
question concerns the gravitational realization of the
warped boundary construction. Establishing an appropriate
gravitational variational principle and determining the
associated asymptotic charge algebra would clarify whether
warped conformal symmetry admits a realization as an
independent boundary symmetry of asymptotically flat gravity.
On the analytic side, a global relation between the mixed
generating kernels and the regular physical Cartan
coefficients, as well as a regulator-independent
four-point contact transform, remain to be established.

More generally, our results illustrate how the freedom
in choosing a celestial representation may be exploited
to uncover useful relations between flat-space scattering
and lower-dimensional conformal models. The prospect of
combining the established algebraic machinery of noncompact
WZW models with the dynamical ingredients of four-dimensional
scattering offers a route towards an intrinsic celestial
formulation of perturbation theory. We expect that exploring
such alternative representations, with particular attention
to their computational advantages and underlying symmetry
structures, may provide new insights into the organization
of scattering observables and the nature of flat-space
holography.

\appendix
\section{CSS geometry and radial subtraction}
\label{app:css-renormalization}

We collect the local differential operators and subtraction terms used in
Section~\ref{sec:boundary-conditions}. All formulas are first defined for
generic noninteger $\nu$, and the source--response polarization is held
fixed under analytic continuation.

\subsection{Exact scalar operator and uniformization}

For the CSS metric \eqref{eq:boundary-css-metric}, let
$t=a(x)b z^4$. On a patch where $1-t\neq0$, its inverse metric and
coordinate density are
\begin{align}
 h^{zz}&=z^2,& h^{xx}&=-\frac{4bz^4}{(1-t)^2},&
 h^{xv}&=\frac{2z^2(1+t)}{(1-t)^2},&
 h^{vv}&=-\frac{4a(x)z^4}{(1-t)^2},\\
 \mathfrak v_h&=\frac{1-t}{2z^3}.
 \label{eq:app-css-inverse}
\end{align}
The corresponding Laplace--Beltrami operator is
\begin{align}
 \Box_{\mathrm{CSS}}={}&z^2\partial_z^2
 -z\frac{1+3t}{1-t}\partial_z
 -\frac{4bz^4}{(1-t)^2}\partial_x^2
 +\frac{4z^2(1+t)}{(1-t)^2}\partial_x\partial_v
 -\frac{4az^4}{(1-t)^2}\partial_v^2\nonumber\\
 &-\frac{4b^2a'z^8}{(1-t)^3}\partial_x
 +\frac{4ba'z^6}{(1-t)^3}\partial_v.
 \label{eq:app-css-laplacian}
\end{align}
The local volume form follows by analytic continuation from
$d\mu_{(0)}=\frac{i}{2}dx\wedge dv$; an absolute value of a complex
determinant is not used as an analytic prescription.

For completeness, the uniformizing coordinates are obtained from
local solutions of $\{f,x\}=-2a(x)$ and $\{g,v\}=-2b$.
With
\begin{equation}
 \mathcal D=4f'(x)g'(v)+z^2f''(x)g''(v),
 \label{eq:app-css-denominator}
\end{equation}
the transformation
\begin{equation}
 \begin{aligned}
 X&=f(x)-\frac{2z^2f'(x)^2g''(v)}{\mathcal D},\\
 Y&=g(v)-\frac{2z^2g'(v)^2f''(x)}{\mathcal D},\\
 Z&=\frac{4z[f'(x)g'(v)]^{3/2}}{\mathcal D}
 \end{aligned}
 \label{eq:app-css-uniformization}
\end{equation}
locally gives $h_{\mathrm{CSS}}=(dZ^2+dX\,dY)/Z^2$.
The map requires nonzero derivatives and a nonsingular $\mathcal D$.
Its global monodromy and integration cycles must be specified separately.

\subsection{Source descendants and counterterms}

Expanding the scalar equation near $z=0$ gives
\begin{equation}
 \begin{aligned}
 \Box_{\mathrm{CSS}}&=z^2\partial_z^2-z\partial_z
 +z^2\Box_{(0)}
 -4z^4\bigl(b\partial_x^2+a(x)\partial_v^2
 +ab\,z\partial_z\bigr)+O(z^6),\\
 \Box_{(0)}&=4\partial_x\partial_v.
 \end{aligned}
 \label{eq:app-css-asymptotic-operator}
\end{equation}
For the source branch
$\varphi_s=z^{1-\nu}(J+z^2J_{(2)}+z^4J_{(4)}+\cdots)$,
one finds
\begin{align}
 J_{(2)}&=\frac{\Box_{(0)}}{4(\nu-1)}J,\\
 J_{(4)}&=\frac{\Box_{(0)}^2}{32(\nu-1)(\nu-2)}J
 -\frac{b\partial_x^2+a(x)\partial_v^2+ab(1-\nu)}{2(\nu-2)}J.
 \label{eq:app-css-descendants}
\end{align}
Define $F_s$ by $z\partial_z\varphi_s=F_s\varphi_s$.
The radial Riccati equation implies
\begin{align}
 F_s={}&1-\nu+\frac{z^2\Box_{(0)}}{2(\nu-1)}\nonumber\\
 &+z^4\left[
 \frac{\Box_{(0)}^2}{8(\nu-1)^2(\nu-2)}
 -\frac{2}{\nu-2}
 \bigl(b\partial_x^2+a(x)\partial_v^2+ab(1-\nu)\bigr)
 \right]+O(z^6).
 \label{eq:app-css-Fs}
\end{align}
The ordering of the differential operators is the one displayed.
Only the terms needed to cancel divergences enter the local
counterterm action. The full series is a formal source-branch
subtraction and must not be identified with the nonlocal
response multiplier $\mathcal F_\nu(k,m)$.

On the cylinder, the exact radial operator and its first descendants
can be written using
$D_0=\partial_\tau^2+\partial_\phi^2$ and
$D_2=\tfrac12(\partial_\phi^2-\partial_\tau^2)$:
\begin{equation}
 \begin{aligned}
 \Box_{H^3}={}&\varepsilon^2\partial_\varepsilon^2
 -\varepsilon\frac{1+3t_c}{1-t_c}\partial_\varepsilon
 +\frac{\varepsilon^2}{(1+\varepsilon^2/4)^2}\partial_\tau^2
 +\frac{\varepsilon^2}{(1-\varepsilon^2/4)^2}\partial_\phi^2,\\
 &t_c=\varepsilon^4/16,\\
 J_{(2)}={}&\frac{D_0}{4(\nu-1)}J,\\
 J_{(4)}={}&\left[\frac{D_0^2}{32(\nu-1)(\nu-2)}
 +\frac{D_2}{8(\nu-2)}
 -\frac{1-\nu}{32(\nu-2)}\right]J.
 \end{aligned}
 \label{eq:app-cylinder-descendants}
\end{equation}
The corresponding subtraction operator is
\begin{equation}
 \begin{aligned}
 F_s={}&1-\nu+\frac{\varepsilon^2D_0}{2(\nu-1)}\\
 &+\varepsilon^4\left[
 \frac{D_0^2}{8(\nu-1)^2(\nu-2)}
 +\frac{D_2}{2(\nu-2)}
 -\frac{1-\nu}{8(\nu-2)}\right]+O(\varepsilon^6).
 \end{aligned}
 \label{eq:app-cylinder-Fs}
\end{equation}
The CSS expressions reduce to these cylinder expressions under
\eqref{eq:boundary-css-cylinder-identification}. For
$0<\operatorname{Re}\nu<1$ the leading term $1-\nu$ suffices;
for larger $\operatorname{Re}\nu$ more local derivative terms
are required. The subtraction is completed before analytic
continuation to $\nu=ip$. Resonant integer values require
logarithmic branches.

\subsection{Nonzero-\texorpdfstring{$b$}{b} CSS Fourier transform}
For $b=\beta^2$, $\beta>0$, the right factor in
\eqref{eq:boundary-css-charge-transform} is
$[\beta/\sinh(\beta w)]^{\Delta}$. Initially take
$0<\operatorname{Re}\Delta<1$ and $Q\in\mathbb R$.
On $w>0$ put $t=e^{-2\beta w}$, obtaining
\begin{equation}
 \begin{aligned}
 I_+&=(2\beta)^{\Delta-1}
 \int_0^1dt\,t^{\Delta/2+iQ/(2\beta)-1}(1-t)^{-\Delta}\\
 &=(2\beta)^{\Delta-1}
 B\left(\frac\Delta2+\frac{iQ}{2\beta},1-\Delta\right).
 \end{aligned}
 \label{eq:app-css-beta-positive}
\end{equation}
For $w<0$, use $w=-s$; the $w+i0$ prescription
adds the phase $e^{-i\pi\Delta}$ and yields
\begin{equation}
 I_-=(2\beta)^{\Delta-1}e^{-i\pi\Delta}
 B\left(\frac\Delta2-\frac{iQ}{2\beta},1-\Delta\right).
 \label{eq:app-css-beta-negative}
\end{equation}
Their sum is \eqref{eq:boundary-css-nonzero-b-transform}.
Gamma-function reflection combines the two terms into
\begin{equation}
 \mathcal F_{\Delta,\beta^2}(Q)
 =\frac{(2\beta)^{\Delta-1}e^{-i\pi\Delta/2}e^{\pi Q/(2\beta)}}{\Gamma(\Delta)}
 \Gamma\left(\frac\Delta2+\frac{iQ}{2\beta}\right)
 \Gamma\left(\frac\Delta2-\frac{iQ}{2\beta}\right).
 \label{eq:app-css-beta-simplified}
\end{equation}
Stirling asymptotics give the positive-$Q$ planar
limit \eqref{eq:boundary-css-plane-transform}; the
vanishing-$\beta$ limit at $Q=0$ is distributional.
Neither this real-$w$ transform nor its limit fixes the
rotated contour and reduced measure of the charged cylinder.

\subsection{Twisted cylinder Fourier coefficients}
Put $A=h-q$, $B=h+q$, and $\nu=A+B-1$.
For $\operatorname{Re}(A+B)<1$ and suitable Abel damping,
expand
\begin{equation}
 H(x)=(1-e^{ix})^{-A}(1-e^{-ix})^{-B}
 =\sum_{m\in\mathbb Z}d_m e^{imx}.
 \label{eq:app-cyl-fourier-basis}
\end{equation}
The binomial series and Gauss summation at unity give
\begin{align}
 d_m&=\frac{\Gamma(A+m)\Gamma(1-A-B)}
 {\Gamma(A)\Gamma(1-A)\Gamma(m+1-B)},&&m\geq0,\\
 d_{-n}&=\frac{\Gamma(B+n)\Gamma(1-A-B)}
 {\Gamma(B)\Gamma(1-B)\Gamma(n+1-A)},&&n>0.
 \label{eq:app-cyl-fourier-coefficients}
\end{align}
Multiplying by $\Gamma(A)\Gamma(B)/\Gamma(\nu)$
and applying $\nu=A+B-1$ reproduces
$\mathcal F_{h,q;m}$ in \eqref{eq:boundary-chiral-multiplier}
for both signs of $m$. Multiplication by
$e^{-iqx}/(2\pi)$ proves
\eqref{eq:boundary-chiral-fourier-sum} away from
contact terms. On $0<x<2\pi$ the principal branches obey
\begin{equation}
 1-e^{\pm ix}=2\sin(x/2)
 e^{\pm i(x/2-\pi/2)}.
 \label{eq:app-cyl-ordered-branches}
\end{equation}
They give the phase $e^{-i\pi q}$ in
\eqref{eq:boundary-cylinder-two-point-normalization}.
Continuation to adjacent cylinder intervals must preserve
the quasiperiodicity of the previously defined kernel,
$\mathcal G_{\nu,q}^{\mathrm C}(x+2\pi,v_{12})
=e^{-2\pi iq}\mathcal G_{\nu,q}^{\mathrm C}(x,v_{12})$,
rather than reselecting independent principal branches. The initial
locally integrable Fourier domain and the radial subtraction
domain do not overlap in $\operatorname{Re}h$; their comparison
is by meromorphic continuation as distributions, with
contact terms dependent on the subtraction scheme.

\section{Wavefunction resummation and physical normalization}
\label{app:wcpw-details}

\subsection{Fourier resummation}

Let $x=u-u_0$, $r=\tanh\rho$, and expand
\begin{equation}
 (1-re^{ix})^{-(h-q)}(1-re^{-ix})^{-(h+q)}.
 \label{eq:app-wcpw-binomial}
\end{equation}
For $m\geq0$ the coefficient of $e^{imx}$ is
\begin{equation}
 r^m\frac{(h-q)_m}{m!}
 {}_2F_1(h-q+m,h+q;m+1;r^2).
 \label{eq:app-wcpw-positive-mode}
\end{equation}
The negative-$m$ coefficients follow by exchanging the two
binomial factors. With the source normalization
$S_{\nu;\omega,m}$ of
\eqref{eq:boundary-source-response-coefficients}, this is
precisely the Fourier series of
\eqref{eq:wcpw-fourier-series}. It gives the closed kernel
\eqref{eq:wcpw-closed-form} in the common convergence strip,
and the equality extends with the same analytic branches.

\subsection{Klein--Gordon normalization}

The hyperbolic Poisson kernel has source coefficient
\begin{equation}
 [P_\Delta(Y;n_0)]_{\varepsilon_S^{2-\Delta}}
 =d_\Delta\,\delta_{S^2}(n,n_0),
 \qquad d_\Delta=\frac{2^\Delta\pi}{\Delta-1}.
 \label{eq:app-poisson-source}
\end{equation}
For the physical principal series, the spherical conformal-primary
normalization is $n_p=Mp/[\sqrt2(2\pi)^3]$.
Under the sphere-to-cylinder map,
$\varepsilon_S=\Omega\varepsilon[1+O(\varepsilon^2)]$,
and the insertion dressing $\Omega^{1+ip}$ compensates the
boundary measure. Taking the unitary Fourier transform of
these cylinder sources gives
\begin{equation}
 \mathcal B^\eta_{p,k,m}=c_p E^\eta_{h,q;m},
 \qquad c_p=\frac{n_p d_{1+ip}}{2\pi}
 =\frac{M2^{ip}}{i\sqrt2(2\pi)^3},
 \label{eq:app-wcpw-cp-normalization}
\end{equation}
initially on the future cone, with global continuation defined
by the ordinary massive conformal-primary integral.
The Plancherel identity on $H_3$ and the unitary cylinder Fourier
transform establish the norm and completeness relations
\eqref{eq:wcpw-kg-normalization} and
\eqref{eq:wcpw-momentum-completeness}.

\subsection{Direct local primary and Klein--Gordon checks}
For the closed spatial factor (suppressing constants and the
$T$ dependence), put $x=u-u_0$, $z=e^{ix}$,
$r=\tanh\rho$, $a=h-q$, and $b=h+q$. Then
\begin{equation}
 H=e^{-iq(v+x)}(1-r^2)^h
 (1-rz)^{-a}(1-r/z)^{-b}.
 \label{eq:app-primary-H}
\end{equation}
Its logarithmic derivatives are
\begin{align}
 \partial_x\log H&=-iq+\frac{iazr}{1-zr}
 -\frac{ibr/z}{1-r/z},\\
 \partial_v\log H&=-iq,\nonumber\\
 \partial_\rho\log H&=-2hr+(1-r^2)
 \left(\frac{az}{1-rz}+\frac{b/z}{1-r/z}\right).
 \label{eq:app-primary-derivatives}
\end{align}
Substituting into the bulk generators
\eqref{eq:wcpw-bulk-generators}, using
$\coth(2\rho)=(1+r^2)/(2r)$ and
$\operatorname{csch}(2\rho)=(1-r^2)/(2r)$,
and writing $X_+=rz/(1-rz)$ and
$X_-=(r/z)/(1-r/z)$, gives the explicit cancellations
\begin{align}
 \frac{L_1H}{H}
 &=-\frac{\ell_1^{(h)}(u_0)H}{H}
 =e^{iu_0}(b-aX_++bX_-),\nonumber\\
 \frac{L_{-1}H}{H}
 &=-\frac{\ell_{-1}^{(h)}(u_0)H}{H}
 =e^{-iu_0}(-a-aX_++bX_-).
 \label{eq:app-primary-direct-check}
\end{align}
For $n=0$, $H$ depends on $u,u_0$ only through
$x=u-u_0$, so $L_0H=-i\partial_{u_0}H$.
These are local identities wherever both factors are
analytic; no claim of homogeneous distributional
extension across a singular divisor follows.

For clarity, the physical radial normalization also has
a direct Sturm--Liouville check. Write
$w(\rho)=\sinh\rho\cosh\rho$ and
$u_{p,k,m}=\sqrt{w}\,\mathcal R_{(1+ip)/2,(m+ik)/2;m}$.
The radial equation becomes
\begin{equation}
 u''+\left[p^2-
 (m^2-\tfrac14)\operatorname{csch}^2\rho
 -(k^2+\tfrac14)\operatorname{sech}^2\rho\right]u=0.
 \label{eq:app-kg-radial-schrodinger}
\end{equation}
With unit-source asymptotics, its two scattering
coefficients have equal modulus one for $p>0$:
$u_p\sim 2^{-ip}e^{ip\rho}+F_{p,k,m}2^{ip}e^{-ip\rho}$,
$|F_{p,k,m}|=1$. Integrating the Wronskian identity
\begin{equation}
 (p^2-p'^2)\int_0^L u_p^*u_{p'}\,d\rho
 =\left[u_p^*u_{p'}'-(u_p^*)'u_{p'}\right]_0^L
 \label{eq:app-kg-wronskian}
\end{equation}
and taking $L\to\infty$ against smooth compactly
supported spectral packets gives
\begin{equation}
 \int_0^\infty d\rho\,w(\rho)
 \mathcal R_{p,k,m}^*(\rho)\mathcal R_{p',k,m}(\rho)
 =2\pi\delta(p-p').
 \label{eq:app-kg-radial-delta}
\end{equation}
The $\tau$ and $\phi$ integrals supply respectively
$2\pi\delta(k-k')$ and $2\pi\delta_{mm'}$, hence
$\int_{H^3}d\mu\,Z_\alpha^*Z_\beta
=(2\pi)^3\delta_{\alpha\beta}$ for
$Z_\alpha=e^{-ik\tau+im\phi}\mathcal R_{p,k,m}$.
The plane-wave Klein--Gordon product in the mass-shell
measure of \eqref{eq:wcpw-poisson-kernel} is
\begin{equation}
 (e_{M\widehat p},e_{M\widehat p'})_{\mathrm{KG}}
 =\frac{2(2\pi)^3}{M^2}\delta_H(\widehat p,\widehat p').
\end{equation}
The dressed Poisson-source identity gives the spatial
coefficient $d_{1+ip}Z_\alpha/(2\pi)$, and
$|d_{1+ip}|^2=4\pi^2/p^2$. Thus, with
$\delta_{\alpha\beta}=\delta(p-p')\delta(k-k')\delta_{mm'}$,
\begin{align}
 (\mathcal B^+_\alpha,\mathcal B^+_\beta)_{\mathrm{KG}}
 &=n_p^2\frac{2(2\pi)^3}{M^2}
 \frac{|d_{1+ip}|^2}{(2\pi)^2}
 (2\pi)^3\delta_{\alpha\beta}\nonumber\\
 &=n_p^2\frac{2(2\pi)^6}{M^2p^2}
 \delta_{\alpha\beta}=\delta_{\alpha\beta},
 \qquad n_p=\frac{Mp}{\sqrt2(2\pi)^3}.
\end{align}
Positive- and negative-frequency modes have vanishing
mixed product, and the negative-frequency norm has the
opposite sign. Finally the source-normalized mode
has coefficient $c_p=n_pd_{1+ip}/(2\pi)$, as in
\eqref{eq:app-wcpw-cp-normalization}. These steps
establish \eqref{eq:wcpw-kg-normalization} without using
a globally continued fixed-charge generating kernel.
The physical modes are globally defined by their regular
momentum-basis integral, not by globally continuing $H$.

\section{AFS endpoint terms and higher-order propagator}
\label{app:afs-endpoints}

We record the endpoint wavefunctionals underlying
\eqref{eq:afs-mixed-endpoints}. Define
$\langle f,\omega_sg\rangle=\int d^3x\,f\,\omega_sg$
without complex conjugation, where
$\omega_s=\sqrt{-\boldsymbol\nabla^2+M_s^2}$.
At finite times $t_i<t_f$ the unnormalized coherent-state
endpoint terms are
\begin{align}
 \Lambda_{i,s}={}&-\frac12\langle\phi_{s,i},\omega_s\phi_{s,i}\rangle
 +2\langle\phi_{s,i},\omega_sf_{s,+,i}\rangle
 -\langle f_{s,+,i},\omega_sf_{s,+,i}\rangle,\nonumber\\
 \Lambda_{f,s}={}&-\frac12\langle\phi_{s,f},\omega_s\phi_{s,f}\rangle
 +2\langle\phi_{s,f},\omega_sf_{s,-,f}\rangle
 -\langle f_{s,-,f},\omega_sf_{s,-,f}\rangle.
 \label{eq:app-afs-endpoint-wavefunctionals}
\end{align}
The path-integral exponent is
$iI+\sum_s(\Lambda_{i,s}+\Lambda_{f,s})$,
with source-independent vacuum factors removed.
Its endpoint variation gives the mixed conditions
\eqref{eq:afs-mixed-endpoints}. On the free solution
$\bar\phi_s=f_{s,+}+f_{s,-}$, integration by parts gives
\begin{equation}
 iI_0[\bar\phi]+\sum_s(\Lambda_{i,s}+\Lambda_{f,s})
 =\sum_s\bigl[
 \langle f_{s,-,i},\omega_sf_{s,+,i}\rangle
 +\langle f_{s,-,f},\omega_sf_{s,+,f}\rangle\bigr]
 =\mathcal B.
 \label{eq:app-afs-free-saddle}
\end{equation}
Each endpoint gives one half of the Klein--Gordon overlap,
so the free functional is $e^{\mathcal B}$.
For exchange diagrams, the mixed temporal prescription selects
the Feynman inverse of $K_s=\Box-M_s^2$,
\begin{equation}
 D_{F,s}(X-Y)
 =\int\frac{d^4l}{(2\pi)^4}
 \frac{-i\,e^{il\cdot(X-Y)}}{l^2+M_s^2-i0},
 \qquad K_sD_{F,s}=i\delta^{(4)}(X-Y).
 \label{eq:app-afs-feynman-inverse}
\end{equation}
The present contact calculations require only the first-order
interaction term in \eqref{eq:afs-tree-generator}.

\section{Three-point phase space and hyperbolic contact integral}
\label{app:w3-kinematics}

We give the details underlying the three-point reduction in
\eqref{eq:w3-contact-reduction}. The AFS functional
\eqref{eq:afs-tree-generator}, with the vertex convention of
\eqref{eq:afs-species-action}, gives the plane-wave coefficient
\begin{equation}
 \mathcal A_{\mathrm{pw}}^{(3)}
 =i(2\pi)^4\lambda\,
 \delta^{(4)}(-M_1\widehat p_1+M_2\widehat p_2+M_3\widehat p_3),
 \qquad \widehat p_i^2=-1,\quad\widehat p_i^0>0.
 \label{eq:w3-plane-amplitude}
\end{equation}
The kernel \eqref{eq:warped-momentum-kernel} can itself be evaluated by an
Euler beta integral. Writing
$-\widehat p\cdot\mathsf Q(z,\zeta)=\mathsf A+\mathsf B\zeta$, we have
\begin{equation}
 \mathcal K_{h,q}(\widehat p;z)
 =N_hz^h\frac{\Gamma(h-q)\Gamma(h+q)}{\Gamma(2h)}
 \mathsf A^{-h-q}\mathsf B^{-h+q},
 \label{eq:warped-momentum-kernel-closed}
\end{equation}
initially in its integral convergence domain and then by continuation with
fixed branches. The corresponding external wavefunction is
\begin{equation}
 \mathcal W^{\eta,\mathrm{mom}}_{h,q}(X;u)
 =\int_{H_3}d\mu(\widehat p)\,
 \mathcal K_{h,q}(\widehat p;e^{iu})e^{i\eta M\widehat p\cdot X}.
 \label{eq:w3-wavefunction}
\end{equation}
A formal spacetime representation of the corresponding
momentum-conserving transform uses only the momentum-defined
objects (with one and the same common wave-packet regulator):
\begin{equation}
 \mathcal A_3^{\mathrm{W,mom}}
 =i\lambda\int_{\mathbb R^{1,3}}d^4X\,
 \mathcal W^{-,\mathrm{mom}}_{h_1,q_1}(X;u_1)
 \mathcal W^{+,\mathrm{mom}}_{h_2,q_2}(X;u_2)
 \mathcal W^{+,\mathrm{mom}}_{h_3,q_3}(X;u_3),
 \label{eq:w3-spacetime-amplitude}
\end{equation}
understood distributionally only when the same momentum test windows
make the interchanges legitimate. No equality with the continued closed
separated WCPW is implied. Restricting the spacetime pairing to the
future Milne cone would define a different object.

For $M_1=2m(1+\epsilon)$ and $M_2=M_3=m$, the momentum delta function
can be written with an overall factor $m^{-4}$. Choose the rest frame of
$\widehat p_1$. Momentum conservation gives
\begin{equation}
 \widehat p_2=(E,r\mathbf n),\qquad
 \widehat p_3=(E,-r\mathbf n),\qquad
 E=1+\epsilon,\quad r=\sqrt{E^2-1},\quad\mathbf n\in S^2.
 \label{eq:w3-rest-kinematics}
\end{equation}
For an arbitrary smooth test function $F$ of the daughter unit momenta,
\begin{align}
 &\int d\mu(\widehat p_2)d\mu(\widehat p_3)\,
 \delta^{(4)}(-2E\widehat p_1+\widehat p_2+\widehat p_3)F
 \nonumber\\
 &\hspace{1.0cm}=\frac{r}{2E}\int_{S^2}d\Omega_{\mathbf n}\,
 F\bigl((E,r\mathbf n),(E,-r\mathbf n)\bigr).
 \label{eq:w3-phase-space}
\end{align}
The angular measure therefore supplies
\begin{equation}
 \frac{r}{2E}\int_{S^2}d\Omega_{\mathbf n}
 =\frac{2\pi r}{E}
 =2\pi\sqrt{2\epsilon}+O(\epsilon^{3/2}).
 \label{eq:w3-phase-factor}
\end{equation}
The kernels evaluated at the daughter momenta tend to their values at the
common incoming point $Y$. The terms linear in $r$ vanish on angular integration. For smooth
wavepacket data the first kernel correction is $O(r^2)$, so the
first omitted term is $O(\epsilon^{3/2})$. Substitution into the
AFS momentum integral yields \eqref{eq:w3-contact-reduction}, with
all windows evaluated at $Y$ in the leading term. The homogeneous
contact transform below is a separate analytic construction.

For completeness, the three-point ordinary celestial contact diagram can be
derived in upper-half-space coordinates by introducing a Schwinger parameter
for each of the three Poisson kernels. The transverse Gaussian integral and
the radial hyperbolic integral leave a simplex integral whose three exponents
are fixed by $a_{ij}+a_{ik}=2h_i$. Its evaluation gives
\begin{equation}
 \mathcal D(h_i)
 =\frac{\pi}{2}
 \frac{\Gamma(H^{(3)}-1)
 \Gamma(a_{12})\Gamma(a_{13})\Gamma(a_{23})}
 {\Gamma(2h_1)\Gamma(2h_2)\Gamma(2h_3)},
 \qquad H^{(3)}=h_1+h_2+h_3.
 \label{eq:w3-contact-coefficient}
\end{equation}
This is the coefficient of $\prod_{i<j}(z_{ij}\zeta_{ij})^{-a_{ij}}$.
The ordinary homogeneous contact coefficient multiplied by the threshold
prefactor, before the right-Cartan transform, is correspondingly
\begin{equation}
 C_{\mathrm{PSS}}(h_i)
 =\frac{i\,2^{9/2}\pi^6\lambda}{m^4}\sqrt{\epsilon}\,
 \frac{\Gamma(H^{(3)}-1)\prod_{i<j}\Gamma(a_{ij})}
 {\prod_i\Gamma(2h_i)}.
 \label{eq:w3-PSS-coefficient}
\end{equation}
The initial convergence conditions are
$\Re H^{(3)}>1$ and $\Re a_{ij}>0$; the resulting coefficient is
continued meromorphically as required. This reproduces the threshold
three-point construction of Pasterski, Shao, and Strominger, adapted to the
normalizations used here.\cite{PasterskiShaoStrominger2017}

\section{Four-point kinematics and threshold phase space}
\label{app:w4-kinematics}

The single-vertex quartic coefficient of
\eqref{eq:afs-tree-generator}, in the analytic frequency convention
of \eqref{eq:afs-physical-decay-map}, is
\begin{equation}
 \mathcal A_{\mathrm{pw}}^{(4)}
 =i(2\pi)^4\lambda_4\,
 \delta^{(4)}\!\left(-M_1\widehat p_1+\sum_{a=2}^4m_a\widehat p_a\right).
 \label{eq:w4-plane-amplitude}
\end{equation}
The corresponding spacetime representation is
\begin{equation}
 \mathcal A_4^{\mathrm{W,mom}}
 =i\lambda_4\int_{\mathbb R^{1,3}}d^4X\,
 \mathcal W^{-,\mathrm{mom}}_{h_1,q_1}(X;u_1)
 \prod_{a=2}^4\mathcal W^{+,\mathrm{mom}}_{h_a,q_a}(X;u_a).
 \label{eq:w4-spacetime-amplitude}
\end{equation}
This spacetime expression is only shorthand for the common-windowed
momentum-distribution pairing; it is not an integral of the
unrestricted separated WCPW. The analytic $H_3^+$ contact
transform at four points is independently retained as a
Gaussian-regulated Mellin--Barnes family, not an unproved
regulator-free identity.

Write $Y=\widehat p_1$, $P=M_1Y$, and
$p_a=m_a\widehat p_a$, and define
\begin{equation}
 K=p_2+p_3,\qquad s=-K^2,\qquad
 (m_2+m_3)^2\leq s\leq(M_1-m_4)^2.
 \label{eq:app-w4-invariant-mass}
\end{equation}
It is convenient to introduce the K\"all\'en polynomial
\begin{equation}
 \lambda(x,y,z)=x^2+y^2+z^2-2xy-2xz-2yz.
 \label{eq:w4-kallen}
\end{equation}
For $-P^2=M^2$, the two-body measure with no $(2\pi)$ factors is
\begin{equation}
 d\Pi_2(P;a,b)
 =\frac{\sqrt{\lambda(M^2,a^2,b^2)}}{8M^2}\,d\Omega.
 \label{eq:w4-two-body-phase}
\end{equation}
Inserting the invariant mass $s$ of the $(2,3)$ pair factorizes the
three-body measure:
\begin{equation}
 d\Pi_3(P;2,3,4)
 =ds\,d\Pi_2(P;\sqrt{s},m_4)\,d\Pi_2(K;m_2,m_3).
 \label{eq:w4-three-body-factorization}
\end{equation}
Since $d\mu(\widehat p_a)=2d^3p_a/(m_a^2\,2E_a)$,
this yields
\begin{align}
 &\prod_{a=2}^4d\mu(\widehat p_a)\,
 \delta^{(4)}\!\left(P-\sum_{a=2}^4p_a\right)
 \nonumber\\
 &\qquad=\frac{ds}{8M_1^2(m_2m_3m_4)^2s}
 \sqrt{\lambda(M_1^2,s,m_4^2)}
 \sqrt{\lambda(s,m_2^2,m_3^2)}\,d\Omega\,d\Omega_*.
 \label{eq:w4-exact-phase-space}
\end{align}
Here the direction $\mathbf n\in S^2$ of $K$ is measured in the incoming
rest frame, while $\mathbf n_*\in S^2$ is the direction of particle~2 in
the $K$ rest frame. Their associated momenta have magnitudes
\begin{equation}
 p(s)=\frac{\sqrt{\lambda(M_1^2,s,m_4^2)}}{2M_1},\qquad
 p_*(s)=\frac{\sqrt{\lambda(s,m_2^2,m_3^2)}}{2\sqrt{s}}.
 \label{eq:w4-two-body-momenta}
\end{equation}
The corresponding four-vectors in the incoming rest frame are
\begin{align}
 K^\mu&=(E_K,p\mathbf n),
 &p_4^\mu&=(E_4,-p\mathbf n),\nonumber\\
 E_K&=\frac{M_1^2+s-m_4^2}{2M_1},
 &E_4&=\frac{M_1^2+m_4^2-s}{2M_1},
 \label{eq:w4-parent-kinematics}
\end{align}
and in the rest frame of $K$,
\begin{align}
 p_{2*}^\mu&=(E_{2*},p_*\mathbf n_*),
 &p_{3*}^\mu&=(E_{3*},-p_*\mathbf n_*),\nonumber\\
 E_{2*}&=\frac{s+m_2^2-m_3^2}{2\sqrt{s}},
 &E_{3*}&=\frac{s+m_3^2-m_2^2}{2\sqrt{s}}.
 \label{eq:w4-daughter-kinematics}
\end{align}
A boost with speed $\beta=p/E_K$ along $\mathbf n$, followed by division
by each daughter mass, determines the unit vectors
$\widehat p_{a*}(s,\Omega,\Omega_*)$. A further Lorentz transformation
$\Lambda_Y(1,\mathbf0)=Y$ restores arbitrary incoming momentum. The exact
finite-energy windowed generating amplitude thus reads
\begin{align}
 \mathcal A_{4,W}^{\mathrm W}
 ={}&\frac{i(2\pi)^4\lambda_4}{8M_1^2(m_2m_3m_4)^2}
 \int_{H_3}d\mu(Y)\,w_1(Y)\mathcal K_{h_1,q_1}(Y;z_1)
 \nonumber\\
 &\times\int_{(m_2+m_3)^2}^{(M_1-m_4)^2}\frac{ds}{s}
 \sqrt{\lambda(M_1^2,s,m_4^2)}
 \sqrt{\lambda(s,m_2^2,m_3^2)}
 \nonumber\\
 &\times\int_{S^2}d\Omega\int_{S^2}d\Omega_*
 \prod_{a=2}^4 w_a(\Lambda_Y\widehat p_{a*})\mathcal K_{h_a,q_a}
 (\Lambda_Y\widehat p_{a*};z_a).
 \label{eq:w4-exact-reduction}
\end{align}
The exact kernels are evaluated at distinct hyperboloid points, so this
expression is generally not a common-point contact integral.

To extract its threshold behavior, put
$S=m_2+m_3+m_4$, $M_1=S+Q=S(1+\epsilon)$, and
$a=m_2+m_3$, $b=m_4$, with $Q=S\epsilon>0$. Set
\begin{equation}
 \sqrt{s}=a+e,\qquad0\leq e\leq Q.
 \label{eq:w4-threshold-variable}
\end{equation}
The square-root factors in the phase space follow from
\begin{align}
 \lambda(s,m_2^2,m_3^2)&=8a\,m_2m_3\,e+O(Q^2),\nonumber\\
 \lambda(M_1^2,s,b^2)&=8Sab\,(Q-e)+O(Q^2),
 &\frac{ds}{s}&=\frac{2\,de}{a}+O(Q\,de).
 \label{eq:w4-kallen-threshold}
\end{align}
Consequently,
\begin{align}
 &\int_{a^2}^{(M_1-b)^2}\frac{ds}{s}
 \sqrt{\lambda(M_1^2,s,b^2)}
 \sqrt{\lambda(s,m_2^2,m_3^2)}\nonumber\\
 &\quad=16\sqrt{Sm_2m_3m_4}
 \int_0^Qde\,\sqrt{e(Q-e)}+O(Q^3)\nonumber\\
 &\quad=2\pi\sqrt{Sm_2m_3m_4}\,Q^2+O(Q^3),
 \label{eq:w4-threshold-phase-integral}
\end{align}
where the last step uses
\begin{equation}
 \int_0^Qde\,\sqrt{e(Q-e)}
 =Q^2B\left(\frac32,\frac32\right)
 =\frac{\pi Q^2}{8}.
 \label{eq:w4-threshold-beta}
\end{equation}
Integrating $d\Omega\,d\Omega_*$ gives $(4\pi)^2$ and yields
\eqref{eq:w4-threshold-phase-factor} after setting $M_1=S+O(Q)$.
The power $\epsilon^2$ has the expected nonrelativistic origin: the three
spatial momentum constraints leave six relative components, whose radial
measure and energy delta function together scale as $Q^2$.
At threshold $\widehat p_a\to Y$ for $a=2,3,4$. The angular average
annihilates the term linear in the relative momenta, and the first regular
correction is of relative order $\epsilon$. This proves the reduction in
\eqref{eq:w4-contact-reduction}, retaining $W(Y)$ in the common-point
integral. The same argument applies to a smooth
nonconstant plane-wave amplitude by replacing its vertex with its value
at the threshold configuration; nonanalytic threshold singularities
require separate treatment.

\section{Four-point contact diagram and its Mellin representation}
\label{app:w4-mellin}

We derive \eqref{eq:w4-Mellin-contact} without assuming the four-point
coordinate structure. Define $H^{(4)}=\sum_{i=1}^4h_i$ and
$X_{ij}=z_{ij}\zeta_{ij}$, where
$z_{ij}=z_i-z_j$ and $\zeta_{ij}=\zeta_i-\zeta_j$. The ordinary
contact diagram is
\begin{equation}
 D_4(z_i,\zeta_i)=\int_{H_3}d\mu(Y)
 \prod_{i=1}^4G_{2h_i}(Y;z_i,\zeta_i).
 \label{eq:w4-ordinary-contact}
\end{equation}
On the Euclidean section, upper-half-space coordinates give
\begin{equation}
 d\mu(Y)=\frac{dy\,d^2w}{y^3},\qquad
 G_{2h_i}(Y;z_i,\zeta_i)
 =\left[\frac{y}{y^2+(w-z_i)(\bar w-\zeta_i)}\right]^{2h_i}.
 \label{eq:w4-poisson-kernel}
\end{equation}
Represent each denominator by a Schwinger parameter,
\begin{equation}
 A^{-2h_i}=\frac1{\Gamma(2h_i)}
 \int_0^\infty dt_i\,t_i^{2h_i-1}e^{-t_iA}.
 \label{eq:w4-schwinger-id}
\end{equation}
Writing $T=\sum_i t_i$, complete the square according to
\begin{align}
 \sum_i t_i(w-z_i)(\bar w-\zeta_i)
 ={}&T(w-z_*)(\bar w-\zeta_*)
 +\frac1T\sum_{i<j}t_it_jz_{ij}\zeta_{ij},\nonumber\\
 z_*={}&\frac1T\sum_i t_i z_i,\qquad
 \zeta_*=\frac1T\sum_i t_i\zeta_i.
 \label{eq:w4-complete-square}
\end{align}
The remaining Gaussian and radial integrals are
\begin{equation}
 \begin{aligned}
 \int d^2w\,e^{-T(w-z_*)(\bar w-\zeta_*)}&=\frac\pi T,\\
 \int_0^\infty dy\,y^{2H^{(4)}-3}e^{-Ty^2}
 &=\frac{\Gamma(H^{(4)}-1)}{2}T^{1-H^{(4)}}.
 \end{aligned}
 \label{eq:w4-Gaussian-radial}
\end{equation}
Consequently,
\begin{align}
 D_4={}&\frac{\pi\Gamma(H^{(4)}-1)}
 {2\prod_i\Gamma(2h_i)}
 \int_0^\infty\prod_i(dt_i\,t_i^{2h_i-1})\,T^{-H^{(4)}}
\exp\!\left[-\frac1T\sum_{i<j}t_it_jX_{ij}\right].
 \label{eq:w4-schwinger-contact}
\end{align}
Next write $t_i=\Lambda\alpha_i$ with $\alpha_i\geq0$ and
$\sum_i\alpha_i=1$. The combined scale dependence is
$\Lambda^{H^{(4)}-1}d\Lambda$, so that
\begin{equation}
 \int_0^\infty d\Lambda\,\Lambda^{H^{(4)}-1}e^{-\Lambda\mathcal Q}
 =\Gamma(H^{(4)})\mathcal Q^{-H^{(4)}},
 \qquad\mathcal Q=\sum_{i<j}\alpha_i\alpha_jX_{ij}.
 \label{eq:w4-Schwinger-scale}
\end{equation}
We obtain the simplex form
\begin{align}
 D_4={}&\frac{\pi\Gamma(H^{(4)}-1)\Gamma(H^{(4)})}
 {2\prod_i\Gamma(2h_i)}
 \int_{\alpha_i\geq0}\prod_i(d\alpha_i\,\alpha_i^{2h_i-1})
\delta\!\left(1-\sum_i\alpha_i\right)
 \left(\sum_{i<j}\alpha_i\alpha_jX_{ij}\right)^{-H^{(4)}}.
 \label{eq:w4-simplex-contact}
\end{align}
Applying the Symanzik star formula to this simplex integral gives
\begin{align}
 &\Gamma(H^{(4)})
 \int_{\alpha_i\geq0}\prod_i(d\alpha_i\,\alpha_i^{2h_i-1})
 \delta\!\left(1-\sum_i\alpha_i\right)\mathcal Q^{-H^{(4)}}
 \nonumber\\
 &\hspace{2cm}=\int_{\mathcal C}[d\gamma]
 \prod_{i<j}\Gamma(\gamma_{ij})X_{ij}^{-\gamma_{ij}},
 \qquad\sum_{j\ne i}\gamma_{ij}=2h_i.
 \label{eq:w4-Symanzik-star}
\end{align}
This proves \eqref{eq:w4-Mellin-contact}. The independent variables
$\mu=\gamma_{24}$ and $\sigma=\gamma_{34}$ lead to
\eqref{eq:w4-Mellin-exponents}. Initially the vertical contours are chosen
with all $\Re\gamma_{ij}>0$; the expression is subsequently continued
meromorphically. The usual scalar nonderivative contact Mellin amplitude
is constant in this representation. The nontrivial cross-ratio dependence
comes from the Mellin integration itself.

For the independent homogeneous auxiliary transform, an immediate
normalization check follows from the relation
$\Gamma(2h_i)=(2h_i-1)\Gamma(2h_i-1)$. Multiplying the contact factor
by the threshold factor in \eqref{eq:w4-contact-reduction} and the four
$N_{h_i}$ gives
\begin{equation}
 \left[i64\pi^7\lambda_4\frac{\sqrt S\,\epsilon^2}
 {(m_2m_3m_4)^{3/2}}\right]
 \frac{\pi\Gamma(H^{(4)}-1)}{2\prod_i\Gamma(2h_i)}
 \prod_iN_{h_i}
 =\mathcal C_4^{\mathrm W},
 \label{eq:w4-normalization-check}
\end{equation}
where $\mathcal C_4^{\mathrm W}$ is given in
\eqref{eq:w4-final-coefficient}. For equal external weights $h_i=h$, the
exponents pair as
\begin{equation}
 \gamma_{24}=\gamma_{13}=\mu,\quad
 \gamma_{34}=\gamma_{12}=\sigma,\quad
 \gamma_{14}=\gamma_{23}=2h-\mu-\sigma,
 \label{eq:w4-equal-weight-mellin}
\end{equation}
so that the cross-ratio function specializes to
\begin{align}
 \mathcal F_{4,+,\delta}^{\mathrm{contact,iter}}(\chi)
 ={}&\mathcal C_4^{\mathrm W}
 \int_{\mathcal C}\frac{d\mu}{2\pi i}\frac{d\sigma}{2\pi i}\,
 R_\delta(\gamma)
 \Gamma(\mu)^2\Gamma(\sigma)^2\Gamma(2h-\mu-\sigma)^2
 \nonumber\\
 &\times\mathcal J_{4,+}(\mu,\sigma;h,q_i)\,
 \chi^{2h-\sigma}(1-\chi)^{\mu+\sigma-2h}.
 \label{eq:w4-equal-weight-function}
\end{align}
The powers are to be read on the common analytically continued branch.

\section{Right-Cartan integrals, ordered sectors, and analytic prescriptions}
\label{app:warped-sectors}

We record the ratio integrals which were left implicit in the main text.
For the right-coordinate powers both calculations use the principal
logarithm and boundary values obtained from a fixed imaginary hierarchy
$\Im\zeta_1>\cdots>\Im\zeta_N$ ($N=3,4$).
For a common provisional regulator one may damp each real
mass-shell variable by $e^{-\delta\widehat p_i^0}$, each
positive right-coordinate logarithm by
$e^{-\delta(\log\zeta_i)^2}$, and the vertical Mellin variables by the Gaussian
\eqref{eq:w4-regulated-MB},
with $\delta>0$, while smearing external momenta with smooth
compactly supported wave packets. The common-scale Fourier distribution at three points is
proved independent of its approximate-identity regulator in
Appendix~\ref{app:w3-tempered-charge}. For the four-point
Mellin--Barnes family, we use the fixed Gaussian
\eqref{eq:w4-regulated-MB} and do not remove it. Other
regulators may break manifest symmetries, and no general
Fubini theorem is asserted for the undamped combined transform. The beta and sector formulas are evaluated at fixed
Mellin variables and then continued in the stated order. For example,
\begin{equation}
 (-x+i0)^{-\gamma}=e^{-i\pi\gamma}x^{-\gamma},\qquad x>0.
 \label{eq:w3-branch-phase}
\end{equation}
For a contact monomial with pairwise exponents $\gamma_{ij}$,
$\sum_{j\ne i}\gamma_{ij}=2h_i$ implies
$\sum_{i<j}\gamma_{ij}=\sum_i h_i$. The common rescaling of the
positive right coordinates is therefore always
\begin{equation}
 \int_0^\infty\frac{dt}{t}\,t^{-\sum_iq_i}.
 \label{eq:w3-scale-integral}
\end{equation}
There is no ordinary convergence domain at both endpoints. On the analytic
contour $q_i=i\kappa_i$, inserting a Gaussian regulator and putting
$\sigma=\log t$ gives
\begin{align}
 \lim_{\delta\downarrow0}\int_{-\infty}^\infty d\sigma\,
 e^{-\delta\sigma^2-i\sigma\sum_i\kappa_i}
 &=\lim_{\delta\downarrow0}\sqrt{\frac\pi\delta}
 \exp\!\left[-\frac{(\sum_i\kappa_i)^2}{4\delta}\right]=2\pi\delta\!\left(\sum_i\kappa_i\right).
 \label{eq:app-w4-charge-delta}
\end{align}
This identity is distributional in real $\kappa_i$. The ratio integrals
can subsequently be continued meromorphically in charges restricted to
$\sum_iq_i=0$; it is not meaningful to continue the Dirac distribution to
arbitrary complex charge arguments.

\subsection{Three right insertion coordinates}
\label{app:w3-sectors}

For the three-point integral in \eqref{eq:w3-ordinary-contact}, the
right-coordinate factor is
\begin{equation}
 \mathcal I_3(h_i,q_i)
 =\int_{(0,\infty)^3}\prod_{i=1}^3
 (d\zeta_i\,\zeta_i^{h_i-q_i-1})
 \prod_{i<j}(\zeta_i-\zeta_j+i0)^{-a_{ij}}.
 \label{eq:w3-right-integral}
\end{equation}
After the scale distribution is removed,
$\mathcal I_3=2\pi\delta(\sum_i\kappa_i)\mathcal J_+(h_i,q_i)$.
Consider the ordering $0<\zeta_a<\zeta_b<\zeta_c$. Set
\begin{equation}
 \zeta_c=t,\qquad\zeta_b=ty,\qquad\zeta_a=txy,
 \qquad 0<x,y<1,\quad t>0.
 \label{eq:w3-sector-variables}
\end{equation}
The change of variables gives the ratio measure
\begin{align}
 J_{abc}={}&\int_0^1dx\int_0^1dy\,
 x^{h_a-q_a-1}y^{h_c+q_c-1}
 \nonumber\\
 &\times(1-x)^{-a_{ab}}(1-y)^{-a_{bc}}(1-xy)^{-a_{ac}}.
 \label{eq:w3-sector-integral}
\end{align}
The exponent of $y$ uses the charge constraint:
$h_a-q_a+h_b-q_b-a_{ab}=h_c+q_c$.
Expanding $(1-xy)^{-a_{ac}}$ and integrating termwise yields
\begin{align}
 J_{abc}={}&\sum_{n=0}^\infty\frac{(a_{ac})_n}{n!}
 B(h_a-q_a+n,1-a_{ab})
 B(h_c+q_c+n,1-a_{bc}).
 \label{eq:w3-sector-series}
\end{align}
With $B(x,y)=\Gamma(x)\Gamma(y)/\Gamma(x+y)$ and
$B(x+n,y)=B(x,y)(x)_n/(x+y)_n$, this becomes
\begin{align}
 J_{abc}={}&B(h_a-q_a,1-a_{ab})
 B(h_c+q_c,1-a_{bc})\nonumber\\
 &\times{}_3F_2\!\left(
 \begin{matrix}
 a_{ac},\ h_a-q_a,\ h_c+q_c\\
 1+h_a-q_a-a_{ab},\ 1+h_c+q_c-a_{bc}
 \end{matrix};1\right).
 \label{eq:w3-sector-closed}
\end{align}
The excess of the lower hypergeometric parameters over the upper ones
is $2-H^{(3)}$. A sufficient common ratio-integral convergence domain is
\begin{equation}
 1<\Re H^{(3)}<2,\qquad 0<\Re a_{ij}<1,
 \qquad\Re(h_i\pm q_i)>0.
 \label{eq:w3-convergence-domain}
\end{equation}
The first inequality also ensures convergence of the ordinary hyperbolic
contact integral. Meromorphic continuation is used outside this domain.

For an ordered triple $(a,b,c)$, define the sum of exponents for differences
that become negative in that sector,
\begin{equation}
 \Theta_{abc}=\sum_{\substack{i<j\\i\ \mathrm{before}\ j\ \mathrm{in}\ (a,b,c)}}a_{ij}.
 \label{eq:w3-sector-phase}
\end{equation}
The six sectors combine into
\begin{align}
 \mathcal J_+(h_i,q_i)
 ={}&\sum_{(a,b,c)\in S_3}e^{-i\pi\Theta_{abc}}J_{abc}
 \label{eq:w3-J-sum}\\
 ={}&e^{-i\pi H^{(3)}}J_{123}
 +e^{-i\pi(a_{12}+a_{13})}J_{132}
 +e^{-i\pi(a_{13}+a_{23})}J_{213}
 \nonumber\\
 &+e^{-i\pi a_{23}}J_{231}
 +e^{-i\pi a_{12}}J_{312}+J_{321}.
 \label{eq:w3-J-explicit}
\end{align}
These phases follow from the original fixed $+i0$ prescription; keeping
only one sector would give a different amplitude transform. Using the
three source normalizations, the normalization check is
\begin{equation}
 C_{\mathrm{PSS}}(h_i)\prod_{i=1}^3N_{h_i}\,
 \mathcal J_+(h_i,q_i)
 =\mathcal C_+^{\mathrm W}(h_i,q_i;m,\epsilon),
 \label{eq:w3-normalization-check}
\end{equation}
where the two coefficients are given in
\eqref{eq:w3-PSS-coefficient} and~\eqref{eq:w3-final-coefficient}.

\subsection{Tempered distribution defined by the three-point ratio integrals}
\label{app:w3-tempered-charge}

Here we prove the distributional statement used in
\eqref{eq:w3-final-cylinder}. Fix the complex weights $h_i$ so
that \eqref{eq:w3-convergence-domain} holds, put
$q_i=i\kappa_i$ with $\kappa_i\in\mathbb R$, and restrict the
ratio coefficient to the plane
$\kappa_1+\kappa_2+\kappa_3=0$.
In each ordered sector the integral
\eqref{eq:w3-sector-integral} is absolutely convergent.
Indeed, every charge-dependent power has modulus
independent of the real $\kappa_i$; the remaining
noncharge-dependent factors have an integrable majorant
in the stated strip. The same majorant applies to each
of the six sectors. Dominated convergence therefore
implies that $\mathcal J_+(h_i,i\kappa_i)$ is continuous
and bounded on the real charge-conservation plane.

For every $\psi\in\mathscr S(\mathbb R^3)$ set
\begin{equation}
 \begin{aligned}
 \left\langle\mathcal D_3,\psi\right\rangle
 :={}&2\pi\int_{\mathbb R^2}d\kappa_1\,d\kappa_2\,
 \mathcal J_+\bigl(h_i,i(\kappa_1,\kappa_2,-\kappa_1-\kappa_2)_i\bigr)\\
 &\hspace{26mm}\times\psi(\kappa_1,\kappa_2,-\kappa_1-\kappa_2).
 \end{aligned}
 \label{eq:w3-tempered-definition}
\end{equation}
Because the ratio coefficient is bounded and the
restriction of a Schwartz function to this plane is
Schwartz, this is a continuous tempered distribution.
In familiar shorthand,
\begin{equation}
 \mathcal D_3=2\pi\delta(\kappa_1+\kappa_2+\kappa_3)
 \mathcal J_+(h_i,i\kappa_i).
 \label{eq:w3-tempered-factorization}
\end{equation}
Its scale regularization is the Fourier approximation
\eqref{eq:app-w4-charge-delta}; testing against Schwartz
functions and using the bounded ratio coefficient
proves convergence to \eqref{eq:w3-tempered-definition}.
The same result holds for any common-scale regulator
whose Fourier kernels converge to $2\pi\delta$ as an
approximate identity in this test-space topology. Indeed, the sector
formulas extend the ratio coefficient smoothly off the conservation
plane. Each charge derivative inserts powers of logarithms of the ratio
variables $x,y$. The strict endpoint and corner inequalities in
\eqref{eq:w3-convergence-domain} allow a small positive margin in
the powers at $x=0$ and $y=0$, so all finite logarithmic moments are
integrable (in particular,
$\int_0^1 x^{a-1}|\log x|^r dx=r!/a^{r+1}$ for $a>0$).
The resulting derivatives of every finite order are uniformly bounded
in the real charges. Thus the extended ratio coefficient is a smooth
Schwartz multiplier, justifying multiplication of the convergent
Fourier approximations.
This statement proves the existence and regulator-independence
of the \emph{scale-reduced three-point charge distribution}
within the initial convergence strip. Temperedness here concerns
$\mathcal D_3$, not necessarily its product with the coordinate
factor $e^{i\sum_i q_i v_i}=e^{-\sum_i\kappa_i v_i}$.
For fixed generic $v_i$ the dressed expression is well defined in
$\mathscr D'(\mathbb R^3)$ by smooth multiplication, but the factor can
grow exponentially on the charge-conservation plane. The reduced
bound proves temperedness of the dressed expression when
$\Re(v_i-v_j)=0$ for all pairs; no general temperedness claim is made
at arbitrary complex insertion coordinates. This does not prove
an unrestricted interchange with the global momentum
hyperboloid or analytical continuation to generic complex
charges, nor a physical-spectrum projection theorem.

\subsection{Four right insertion coordinates}
\label{app:w4-sectors}

At fixed constrained Mellin variables, the four-point right transform is
\begin{equation}
 \mathcal I_4(\gamma_{ij};h_i,q_i)
 =\int_{(0,\infty)^4}\prod_{i=1}^4
 (d\zeta_i\,\zeta_i^{h_i-q_i-1})
 \prod_{i<j}(\zeta_i-\zeta_j+i0)^{-\gamma_{ij}}.
 \label{eq:w4-right-integral}
\end{equation}
It factors as
$\mathcal I_4=2\pi\delta(\sum_i\kappa_i)
\mathcal J_{4,+}(\gamma_{ij};h_i,q_i)$.
For a permutation $\pi=(i_1,i_2,i_3,i_4)\in S_4$, consider
$0<\zeta_{i_1}<\zeta_{i_2}<\zeta_{i_3}<\zeta_{i_4}$ and introduce
\begin{equation}
 \zeta_{i_4}=t,\quad\zeta_{i_3}=tz,\quad
 \zeta_{i_2}=tyz,\quad\zeta_{i_1}=txyz,
 \qquad 0<x,y,z<1.
 \label{eq:w4-sector-variables}
\end{equation}
The Jacobian is $t^3yz^2$. Define
\begin{equation}
 A_\pi=h_{i_1}-q_{i_1},\quad
 B_\pi=h_{i_1}+h_{i_2}-q_{i_1}-q_{i_2}-\gamma_{i_1i_2},
 \quad C_\pi=h_{i_4}+q_{i_4}.
 \label{eq:w4-sector-parameters}
\end{equation}
The last equality follows from $\sum_iq_i=0$ and the Mellin constraints.
The remaining ratio integral is
\begin{align}
 J_\pi={}&\int_0^1dx\int_0^1dy\int_0^1dz\,
 x^{A_\pi-1}y^{B_\pi-1}z^{C_\pi-1}
 \nonumber\\
 &\times(1-x)^{-\gamma_{i_1i_2}}
 (1-y)^{-\gamma_{i_2i_3}}(1-z)^{-\gamma_{i_3i_4}}
 \nonumber\\
 &\times(1-xy)^{-\gamma_{i_1i_3}}
 (1-yz)^{-\gamma_{i_2i_4}}(1-xyz)^{-\gamma_{i_1i_4}}.
 \label{eq:w4-sector-integral}
\end{align}
Expanding the coupled factors and integrating over $x,y,z$ gives
\begin{align}
 J_\pi={}&\sum_{m,n,\ell\geq0}
 \frac{(\gamma_{i_1i_3})_m(\gamma_{i_2i_4})_n
 (\gamma_{i_1i_4})_\ell}{m!\,n!\,\ell!}
 \nonumber\\
 &\times B(A_\pi+m+\ell,1-\gamma_{i_1i_2})
 B(B_\pi+m+n+\ell,1-\gamma_{i_2i_3})
 \nonumber\\
 &\times B(C_\pi+n+\ell,1-\gamma_{i_3i_4}).
 \label{eq:w4-sector-series}
\end{align}
Equivalently, the triple hypergeometric-type series is
\begin{align}
 J_\pi={}&B(A_\pi,1-\gamma_{i_1i_2})
 B(B_\pi,1-\gamma_{i_2i_3})
 B(C_\pi,1-\gamma_{i_3i_4})\nonumber\\
 &\times\sum_{m,n,\ell\geq0}
 \frac{(\gamma_{i_1i_3})_m(\gamma_{i_2i_4})_n
 (\gamma_{i_1i_4})_\ell}{m!\,n!\,\ell!}
 \nonumber\\
 &\times\frac{(A_\pi)_{m+\ell}}
 {(A_\pi+1-\gamma_{i_1i_2})_{m+\ell}}
 \frac{(B_\pi)_{m+n+\ell}}
 {(B_\pi+1-\gamma_{i_2i_3})_{m+n+\ell}}
 \nonumber\\
 &\times\frac{(C_\pi)_{n+\ell}}
 {(C_\pi+1-\gamma_{i_3i_4})_{n+\ell}}.
 \label{eq:w4-sector-closed}
\end{align}
One sufficient domain for the hyperbolic contact integral and each ratio sector at fixed Mellin variables is
\begin{align}
 1<&\Re H^{(4)}<3,\qquad 0<\Re\gamma_{ij}<1,
 \qquad 0<\Re(H^{(4)}-2h_i)<2,\nonumber\\
 &\Re(h_i\pm q_i)>0,\qquad
 \Re(h_i+h_j-q_i-q_j-\gamma_{ij})>0\quad(i\ne j).
 \label{eq:w4-convergence-domain}
\end{align}
For example, $\Re h_i=1/2$, $q_i=i\kappa_i$, and
$\Re\gamma_{ij}=1/3$ satisfy these conditions.
They do \emph{not} imply absolute convergence of the
combined Mellin--Barnes and ratio integrations:
large imaginary Mellin directions can cancel the
Gamma-function damping against sector phases.
We therefore define only the explicitly Gaussian-regulated
Mellin--Barnes family in \eqref{eq:w4-regulated-MB}.
Within the initial strip its ratio and Mellin--Barnes
integrals have a common bound at every fixed $\delta>0$.
No regulator-free limit is taken and no unproved use of Fubini's theorem is needed. The
ratio coefficients admit their own meromorphic continuation; the Gaussian-regulated combined
integral is defined here at fixed external weights in the initial strip.

Choose vertical Mellin--Barnes contours
$\mu=\mu_0+it_\mu$, $\sigma=\sigma_0+it_\sigma$
in the common convergence strip
\eqref{eq:w4-convergence-domain}, avoiding the poles.
For $\delta>0$ insert the fixed Gaussian
\begin{equation}
 R_\delta(\gamma)
 =\exp\!\left[-\delta\sum_{i<j}(\Im\gamma_{ij})^2\right]
 \label{eq:w4-regulated-MB}
\end{equation}
into the Mellin--Barnes integral
\eqref{eq:w4-dynamical-function}. This regulator is invariant under
permutations of the six pair labels. For real external weights its
quadratic form is $2[t_\mu^2+t_\sigma^2+(t_\mu+t_\sigma)^2]$;
for complex weights only fixed shifts enter the imaginary exponents.
It is therefore coercive in the two vertical directions. Permutation
invariance of the regulator alone does not establish crossing symmetry of the full branch-
and contour-prescribed transform. The contours $(\mu_0,\sigma_0)$ and the branch
prescription are part of the finite family. No contour independence under a reset of the
damping is assumed. The explicit imaginary-part damping is not holomorphic in the Mellin
variables or the external weights. We make no claim of meromorphic dependence of this finite
family on the weights; a continuation with a holomorphic regulator would require a
separately specified contour-transport prescription.
For every fixed Mellin pair, the ordered ratio integrals
are absolutely convergent in that strip. Their absolute
values can grow at most exponentially in the vertical
Mellin parameters on the stated contours: the ratio powers
have charge-independent absolute values and branch phases
contribute factors of the form $e^{O(|t_\mu|+|t_\sigma|)}$.
The Gamma factors have at most exponential/polynomial
vertical growth away from their poles, so $R_\delta$
provides an integrable joint majorant. The resulting
$\mathcal F_{4,+,\delta}^{\mathrm{contact,iter}}(\chi)$
therefore defines a finite, cutoff-dependent integral for
fixed noncoincident insertion coordinates and fixed analytic
charges on the charge-conservation hyperplane.
The common-scale integration is the separate tempered
Fourier distribution \eqref{eq:app-w4-charge-delta}.
The displayed four-point formula makes no assertion that
$\lim_{\delta\downarrow0}\mathcal F_{4,+,\delta}^{\mathrm{contact,iter}}$
exists, is unique, or equals the unwindowed momentum-defined
analytic transform. Only the physical wave-packet functional
\eqref{eq:afs-exact-smeared-functional} is used as a
regulator-independent scattering definition.

Let $\operatorname{pos}_\pi(i)$ be the position of $i$ in the ascending
sequence $\pi$. The phase exponent is
\begin{equation}
 \Theta_\pi
 =\sum_{\substack{i<j\\\operatorname{pos}_\pi(i)<\operatorname{pos}_\pi(j)}}
 \gamma_{ij},\qquad\Theta_{1234}=H^{(4)},\quad\Theta_{4321}=0.
 \label{eq:w4-sector-phase}
\end{equation}
The complete reduced coefficient is
\begin{equation}
 \mathcal J_{4,+}(\gamma_{ij};h_i,q_i)
 =\sum_{\pi\in S_4}e^{-i\pi\Theta_\pi}J_\pi.
 \label{eq:w4-J-sum}
\end{equation}
All twenty-four ordered sectors belong to the original integration domain.
The branch prescription is therefore an essential part of the amplitude
rather than an inessential phase convention. The cylinder expression
follows by writing
$z_{ij}=e^{i(u_i+u_j)/2}S_{ij}$ and using
$\sum_{j\ne i}\gamma_{ij}=2h_i$; then
\begin{align}
 \prod_{i<j}S_{ij}^{-\gamma_{ij}}
 ={}&\frac{(S_{24}/S_{14})^{h_{12}}
 (S_{14}/S_{13})^{h_{34}}}
 {S_{12}^{h_1+h_2}S_{34}^{h_3+h_4}}
 \nonumber\\
 &\times\chi^{h_3+h_4-\sigma}
 (1-\chi)^{h_1-h_2-h_3-h_4+\mu+\sigma}.
 \label{eq:w4-cross-ratio-factorization}
\end{align}
On the ordered reference patch of Section~\ref{sec:warped-three-point}
this is an ordinary factorization with positive cross-ratio and
prefactor ratios. On a continued sheet, writing $\ell_{ij}=\log_*S_{ij}$,
the powers use
\begin{align}
 \log_*\chi&=\ell_{12}+\ell_{34}-\ell_{13}-\ell_{24},\nonumber\\
 \log_*(1-\chi)&=\ell_{14}+\ell_{23}-\ell_{13}-\ell_{24},\nonumber\\
 \log_*(S_{24}/S_{14})&=\ell_{24}-\ell_{14},\qquad
 \log_*(S_{14}/S_{13})=\ell_{14}-\ell_{13}.
 \label{eq:w4-inherited-logarithms}
\end{align}
Independent principal powers of the ratios are not used after
continuation. This is the algebraic step leading to the dynamical function
\eqref{eq:w4-dynamical-function}.

\subsection{Analytic and physical charge spectra}
\label{app:warped-physical-charges}

The common-scale Fourier integral used above defines a generating amplitude
on $q_i=i\kappa_i$. This must be distinguished from the normalized
physical modes constructed in Section~\ref{subsec:wcpw-physical-spectrum}, whose labels are
\begin{equation}
 h_i=\frac{1+ip_i}{2},\qquad
 q_i=\frac{m_i+ik_i}{2},\qquad
 p_i>0,\quad k_i\in\mathbb R,\quad m_i\in\mathbb Z.
 \label{eq:w4-physical-support}
\end{equation}
Here the integer $m_i$ labels the angular Fourier mode and should not be
confused with the daughter particle masses used in the scattering formulas.
At threshold the physical-mode dependence along the two Cartan coordinates
has the form $e^{-ik_i\tau+im_i\varphi}$. Its integration produces
\begin{equation}
 \int_{-\infty}^\infty d\tau\,e^{-i\tau\sum_i k_i}
 =2\pi\delta\!\left(\sum_i k_i\right),\qquad
 \int_0^{2\pi}d\varphi\,e^{i\varphi\sum_i m_i}
 =2\pi\delta_{\sum_i m_i,0}.
 \label{eq:w4-physical-selection}
\end{equation}
These sums use the labels of the source-normalized harmonics in the
integrand. For physical incoming and outgoing particle labels,
\eqref{eq:afs-global-mode-map} reverses every outgoing pair $(k,m)$.
For the decay channels considered here, the selection rules are therefore
\begin{equation}
 k_1-\sum_{a=2}^N k_a=0,\qquad
 m_1-\sum_{a=2}^N m_a=0.
\end{equation}
The involution does not reverse $p$, and there is no analogous additive
conservation law for the hyperbolic spectral parameter. The analytic
scale delta function is not continued by substituting complex physical
charges into its argument. One can extract angular coefficients of the initial separated analytic germ before continuing those modes, as specified in \eqref{eq:afs-coefficient-extraction}; the interchange of this extraction with an unrestricted real-hyperboloid generating integral is not established. Physical scattering is defined independently by \eqref{eq:afs-physical-contact}. The analytic generating coefficients cannot be
identified directly with normalized WCFT OPE data without the physical-mode
extraction and a compatible two-point normalization. Likewise, agreement
with the global three- and four-point structures does not determine a
Virasoro central charge or a Kac--Moody level.

\section{Comparison with global warped Ward identities}
\label{app:warped-Ward-comparison}

Here the coordinate forms derived in the main text are compared with the
independent global Ward-identity constraints. This comparison is made only
after evaluating the auxiliary homogeneous contact transforms and
is not used in their construction. Let $Q_i$ denote the insertion charge, so that
$i\partial_{v_i}G_N=Q_iG_N$. The bulk--boundary intertwining relation for
the WCPWs gives $Q_i=-q_i$. In an unflowed frame, the global left generators
on a plane primary of weight $h_i$ are
\begin{equation}
 D_{-1}^{(i)}=\partial_{z_i},\qquad
 D_0^{(i)}=z_i\partial_{z_i}+h_i,\qquad
 D_1^{(i)}=z_i^2\partial_{z_i}+2h_i z_i.
 \label{eq:w4-WCFT-left-generators}
\end{equation}
The global constraints consist of
$\sum_iD_n^{(i)}G_N=0$ for $n=-1,0,1$ and
$\sum_iQ_i=0$, with the latter interpreted in the appropriate charge
spectrum. We write $\delta_{\mathrm{ch}}$ for the selection rule appropriate to
that spectrum and its normalization.

At three points, the constraints determine the plane-coordinate powers
uniquely, yielding
\begin{equation}
 G_3^{\mathrm{WCFT}}
 =C_{123}\,\delta_{\mathrm{ch}}\!\left(\sum_iQ_i\right)
 \frac{e^{-i\sum_iQ_iv_i}}
 {z_{12}^{h_1+h_2-h_3}z_{13}^{h_1+h_3-h_2}
 z_{23}^{h_2+h_3-h_1}}.
 \label{eq:w3-WCFT-plane}
\end{equation}
This is the structure obtained in \eqref{eq:w3-final-cylinder} after the
plane-to-cylinder dressing. In particular, the selected analytic charges
produce $e^{i\sum_iq_iv_i}$ and the spectral distribution in
\eqref{eq:w3-charge-delta}. On charge-conserving support, writing $v_{ij}=v_i-v_j$, the phase may
also be written symmetrically as
\begin{equation}
 \sum_iq_iv_i=\frac13\bigl[
 (q_1-q_2)v_{12}+(q_2-q_3)v_{23}+(q_3-q_1)v_{31}\bigr].
 \label{eq:w3-symmetric-phase}
\end{equation}

For four insertions, global covariance leaves a function of the unique
chiral cross-ratio. In the prefactor convention used in the main text, the
corresponding cylinder expression is
\begin{align}
 G_4^{\mathrm{WCFT}}
 ={}&\delta_{\mathrm{ch}}\!\left(\sum_iQ_i\right)
 e^{-i\sum_iQ_iv_i}
 \frac{(S_{24}/S_{14})^{h_{12}}(S_{14}/S_{13})^{h_{34}}}
 {S_{12}^{h_1+h_2}S_{34}^{h_3+h_4}}
 \nonumber\\
 &\times F_4^{\mathrm{WCFT}}(\chi).
 \label{eq:w4-WCFT-general}
\end{align}
The cross-ratio function here is unrestricted by the global Ward identities.
The calculation in \eqref{eq:w4-dynamical-function}, by contrast,
gives a prescribed auxiliary cross-ratio function multiplied by the
leading quartic threshold prefactor. It does not determine a physical
quantum WCFT four-point function or establish equality with the
normalized physical scattering coefficient.
Different choices of prefactor merely redistribute powers of $\chi$ and
$1-\chi$ into the reduced function. The comparison establishes global
$\mathfrak{sl}(2)\oplus\mathfrak u(1)$ covariance of the calculated
analytic amplitudes; it is not a derivation of an infinite-dimensional
WCFT algebra or of its central extensions. For the standard WCFT correlator
conventions see, for example, Song and Xu.\cite{SongXu2018}

\section{Additional separated-solution details for the scalar boundary problem}\label{app:supplementary-separation}
\label{subsec:scalar-general-kg}

For completeness, we record the separated-solution details of the scalar boundary calculation. The equation following from \eqref{eq:boundary-four-action} is
$(\Box_4-M^2)\Phi=0$. In the foliation
\eqref{eq:warped-cyl-geometry},
\begin{equation}
 \Box_4=-\partial_T^2-\frac3T\partial_T
           +\frac1{T^2}\Box_{H^3}.
 \label{eq:scalar-four-laplacian}
\end{equation}
Separate the Milne and leaf variables according to
\begin{equation}
 \Phi(T,Y)=f_\nu(T)\varphi_\nu(Y),
 \qquad
 \Box_{H^3}\varphi_\nu=(\nu^2-1)\varphi_\nu.
 \label{eq:scalar-leaf-separation}
\end{equation}
The temporal equation is
\begin{equation}
 f_\nu''+\frac3T f_\nu'
 +\left(M^2+\frac{1-\nu^2}{T^2}\right)f_\nu=0.
 \label{eq:scalar-time-equation}
\end{equation}
Upon setting $f_\nu=T^{-1}b_\nu(MT)$, this becomes the
ordinary Bessel equation. At noninteger $\nu$, the two independent
temporal solutions may be taken as
$T^{-1}J_\nu(MT)$ and $T^{-1}J_{-\nu}(MT)$; at integer
order an independent $Y_\nu$ solution is used. Equivalently, a
specified Minkowski-frequency branch can be written as
\begin{equation}
 \mathcal T_\nu^\eta(T)
 =4\pi\frac{K_\nu(0^++i\eta MT)}{0^++i\eta MT},
 \qquad \eta=\pm1,
 \label{eq:scalar-time-frequency}
\end{equation}
whose large-$T$ behavior is proportional to
$T^{-3/2}e^{-i\eta MT}$. The mass $M$ is independent of
$\nu$ and $q$. For physical regular hyperbolic wave packets,
$\nu=ip$, $p>0$, and we set
\begin{equation}
 \Delta=1+\nu,\qquad h=\frac{\Delta}{2}
               =\frac{1+\nu}{2}.
 \label{eq:scalar-h-weight}
\end{equation}

The cylinder metric has Laplace--Beltrami operator
\begin{equation}
 \Box_{H^3}
 =\partial_\rho^2+(\tanh\rho+\coth\rho)\partial_\rho
  +\operatorname{sech}^2\!\rho\,\partial_\tau^2
  +\operatorname{csch}^2\!\rho\,\partial_\phi^2.
 \label{eq:scalar-cylinder-laplacian}
\end{equation}
Consider first the physical cylinder harmonics
\begin{equation}
 \varphi_\nu(\rho,\tau,\phi)
 =\sum_{m\in\mathbb Z}\int_{\mathbb R}\frac{dk}{2\pi}
 \;C_{\nu;m}(k)e^{-ik\tau+im\phi}R_{\nu;k,m}(\rho).
 \label{eq:scalar-general-harmonics}
\end{equation}
Substitution into the eigenvalue equation gives, for each
$(k,m)$,
\begin{equation}
 \begin{aligned}
 R''+(\tanh\rho+\coth\rho)R'
 +\bigl[&-k^2\operatorname{sech}^2\!\rho
       -m^2\operatorname{csch}^2\!\rho\\
       &-(\nu^2-1)\bigr]R=0.
 \end{aligned}
 \label{eq:scalar-radial-equation}
\end{equation}
The angular axis $\rho=0$ is a regular singular point. There the
indicial equation is $\alpha^2-m^2=0$; the local behaviors are
$\rho^{|m|}$ and $\rho^{-|m|}$, with a logarithmic second solution
when $m=0$. Smoothness at the axis in local Cartesian coordinates
$(\rho\cos\phi,\rho\sin\phi)$ therefore selects the first behavior.

Put $r=\tanh\rho$, $\omega=ik$, and use
$R=r^{|m|}(1-r^2)^h H(r^2)$. The radial equation becomes
\begin{equation}
 w(1-w)H''+[c-(a+b+1)w]H'-abH=0,
 \qquad w=r^2,
 \label{eq:scalar-hypergeom-equation}
\end{equation}
with parameters
\begin{equation}
 a=h+\frac{|m|-\omega}{2},\qquad
 b=h+\frac{|m|+\omega}{2},\qquad c=1+|m|.
 \label{eq:scalar-hypergeom-parameters}
\end{equation}
Here $a,b,c$ are hypergeometric parameters and are unrelated
to the metric functions denoted by the same letters in Section~\ref{subsec:boundary-css-prescription}.
The axis-regular solution is
\begin{equation}
 R^{\mathrm{reg}}_{\nu;k,m}(\rho)
 =(\tanh\rho)^{|m|}(\operatorname{sech}\rho)^{2h}
 {}_2F_1(a,b;c;\tanh^2\rho).
 \label{eq:scalar-regular-radial}
\end{equation}
A second linearly independent solution can be constructed by reduction
of order,
\begin{equation}
 R^{(2)}(\rho)=R^{\mathrm{reg}}(\rho)
 \int^\rho\frac{ds}{\sinh s\cosh s\,[R^{\mathrm{reg}}(s)]^2}.
 \label{eq:scalar-second-radial}
\end{equation}
It is singular at the axis and is excluded from the regular boundary
problem. For a formal separated mode expansion, let
$f_\nu^{(1,2)}(T)$ denote any independent pair of temporal Bessel
solutions and let $R_{\nu;k,m}^{(1,2)}$ denote the two radial solutions,
with $R^{(1)}=R^{\mathrm{reg}}$. Then
\begin{equation}
 \begin{aligned}
 \Phi(T,\rho,\tau,\phi)
 ={}&\int_{\mathcal S}d\mu(\nu)
 \sum_{m\in\mathbb Z}\int_{\mathbb R}\frac{dk}{2\pi}\,
 e^{-ik\tau+im\phi}\\
 &\times\sum_{\alpha,\beta=1}^2
 C_{\nu;k,m}^{\alpha\beta}
 f_\nu^{(\alpha)}(T)R_{\nu;k,m}^{(\beta)}(\rho).
 \end{aligned}
 \label{eq:scalar-general-four-dimensional-solution}
\end{equation}
Here $\mathcal S$ and $d\mu(\nu)$ stand for the chosen hyperbolic
spectral contour and measure. This is a formal expansion; completeness
requires a specified function space and Plancherel normalization. For physical regular wave packets one uses
the principal-series spectrum $\nu=ip$, $p>0$, with its appropriate
Plancherel normalization. Regularity at the axis removes the
$\beta=2$ term, while a selected Minkowski frequency keeps one temporal
branch. The remaining coefficients of the regular solutions are then
fixed by the prescribed boundary source. The fixed-charge condition
\eqref{eq:boundary-fixed-charge-condition} further restricts their analytically
continued Fourier labels according to \eqref{eq:boundary-physical-charge}.

All source-normalized formulae in this appendix presume
$S_{\nu;k,m}\neq0$ and noninteger $\nu$.
At a source zero the regular branch is nonzero but its
prescribed leading coefficient vanishes, so $V/S$ and
the unit-source reconstruction have a pole and do not
solve a finite nonzero-source Dirichlet problem.
At integer $\nu$ the two indicial expansions overlap,
with logarithmic descendants; the finite part and
renormalization scale must then be fixed as separate
boundary data. We do not use these values as ordinary
unique Dirichlet solutions.

\section{Comparison with the \texorpdfstring{$H_3^+$}{H3+} Cartan harmonics}
\label{app:wzw-cartan-dictionary}

For clarity, we record the explicit identification between the physical radial coefficients of Section~\ref{subsec:wcpw-physical-spectrum} and the $H_3^+$ minisuperspace $m$-basis of Ref.~\cite{RibaultMini}. Let $n\in\mathbb Z$ denote the angular number in this appendix; we write $\mathfrak m,\bar{\mathfrak m}$ for the WZW Cartan weights. The physical spectral support and the dictionary are
\begin{equation}
 \begin{aligned}
 h&=\frac{1+ip}{2},\qquad q=\frac{n+ik}{2},\qquad j=-h,\qquad p_R=ik,\\
 \mathfrak m&=q,\qquad\bar{\mathfrak m}=q-n,\qquad p>0,\qquad k\in\mathbb R.
 \end{aligned}
 \label{eq:wzw-physical-dictionary}
\end{equation}
The associated $H_3^+$ spectral conditions are $\mathfrak m-\bar{\mathfrak m}=n\in\mathbb Z$ and $\mathfrak m+\bar{\mathfrak m}=ik\in i\mathbb R$.

Set
\begin{equation}
 a=h+\frac{|n|-ik}{2},\qquad
 b=h+\frac{|n|+ik}{2},\qquad c=1+|n|.
\end{equation}
In our radial source normalization, the regular physical harmonic is
\begin{equation}
 \begin{aligned}
 e^{-ik\tau+in\phi}\mathcal R_{h,q;n}(\rho)
 ={}&\frac{\Gamma(a)\Gamma(b)}{\Gamma(c)\Gamma(2h-1)}
 e^{-ik\tau+in\phi}(\tanh\rho)^{|n|}\\
 &\times(\sech\rho)^{2h}{}_2F_1(a,b;c;\tanh^2\rho).
 \end{aligned}
 \label{eq:wzw-our-physical-harmonic}
\end{equation}
The standard $H_3^+$ Cartan harmonic in the conventions of Ref.~\cite{RibaultMini} can be written
\begin{align}
 \Phi^{j}_{\mathfrak m,\bar{\mathfrak m}}(Y)
 ={}&-4\frac{\Gamma(a)\Gamma(b)}{\Gamma(c)\Gamma(2h-1)}
 e^{-ik\tau+in\phi}
 \sinh^{|n|}\rho\cosh^{ik}\rho\nonumber\\
 &\times{}_2F_1\left(b,1-h+\frac{|n|+ik}{2};c;-\sinh^2\rho\right),
 \label{eq:wzw-ribault-harmonic}
\end{align}
where $j=-h$ and the reflected principal-series representative $j\sim-j-1$ may be used equivalently.

The Pfaff transformation with $z=-\sinh^2\rho$ gives
\begin{equation}
 {}_2F_1(b,B;c;z)=(1-z)^{-b}{}_2F_1\left(b,c-B;c;\frac{z}{z-1}\right),
 \qquad B=1-h+\frac{|n|+ik}{2},
\end{equation}
for which $c-B=a$ and $z/(z-1)=\tanh^2\rho$. Moreover,
\begin{equation}
 \sinh^{|n|}\rho\,\cosh^{ik-2b}\rho
 = (\tanh\rho)^{|n|}(\sech\rho)^{2h}.
\end{equation}
Thus, with the displayed conventions,
\begin{equation}
 \begin{aligned}
 e^{-ik\tau+in\phi}\mathcal R_{h,q;n}(\rho)
 &=-\frac14\Phi^{-h}_{q,q-n}(Y),\\
 E^\eta_{h,q;n}(TY)&=-\frac14\mathcal T^\eta_{2h-1}(T)\Phi^{-h}_{q,q-n}(Y).
 \end{aligned}
 \label{eq:wzw-exact-mode-comparison}
\end{equation}
The numerical coefficient depends on the convention for the WZW harmonic and on the boundary source normalization. The physical mode space and the representation-theoretic content, however, coincide. The four-dimensional temporal factor and Klein--Gordon norm remain separate ingredients of our construction%
\footnote{The author used AI-assisted tools during the preparation
of this manuscript. The author reviewed and revised the resulting
content and takes full responsibility for the final manuscript.}.

\bibliographystyle{JHEP}
\bibliography{bibliography}

\end{document}